%% file: DU434SBMULTI.tex
\documentclass{aa}

\input{macros.tex}

\begin{document}

   \title{\gdr{4}: Single-lined spectroscopic binaries and multiple systems}

   \author{Y.\,Damerdji\orcit{0000-0002-3107-4024}\inst{\ref{inst:craag},\ref{inst:uliege},\ref{inst:crma}}
          \and
          E.\,Gosset\orcit{0000-0002-5536-5993}\inst{\ref{inst:uliege}}
          \and
          L.\,Delchambre\orcit{0000-0003-2559-408X}\inst{\ref{inst:uliege}}
          \and
          P.\,Gavras\orcit{0000-0002-4383-4836}\inst{\ref{inst:rhea}}
          \and 
          C.\,Babusiaux\orcit{0000-0002-7631-348X}\inst{\ref{inst:ipag}} 
          \and 
          G.\,Sadowski\orcit{0000-0002-3411-1003}\inst{\ref{inst:ulb}}
          \and
          D.\,Teyssier\orcit{0000-0002-6261-5292}\inst{\ref{inst:esac},\ref{inst:telespazio}}
          \and
          F.\,Arenou\orcit{0000-0003-2837-3899}\inst{\ref{inst:unidia},\ref{inst:lira}}
          \and
          N.~Leclerc\orcit{0009-0001-5569-6098}\inst{\ref{inst:unidia},\ref{inst:lira}}
          \and
          P.~Panuzzo\orcit{0000-0002-0016-8271}\inst{\ref{inst:unidia},\ref{inst:lira}}
          \and
          W.~Roux\orcit{0000-0002-7816-1950}\inst{\ref{inst:cnes}}
          \and
          L.~Mahy\orcit{0000-0003-0688-7987}\inst{\ref{inst:orb}}
          \and A.~Barbier\orcit{0009-0004-0983-931X}\inst{\ref{inst:cnes}}
          \and D.~Mohamed\inst{\ref{inst:cnes}}
          \and A.~Polidoro\inst{\ref{inst:cnes}}
 }
    \institute{CRAAG - Centre de Recherche en Astronomie, Astrophysique et G\'eophysique, Route de l'Observatoire BP 63,
    Bouzareah 16340, Algiers, Algeria\label{inst:craag}
    \and
    Institut d'Astrophysique et de G\'{e}ophysique, Universit\'{e} de Li\`{e}ge, 19c, All\'{e}e du 6 Ao\^{u}t, B-4000 Li\`{e}ge, Belgium\label{inst:uliege}
    \and
    Research Center in Applied Mathematics, CRMA, Sidi Abdellah Scientific and Technological Hub, Algiers, Algeria\label{inst:crma}
    \and
    Starion for European Space Agency (ESA), European Space Astronomy Centre (ESAC), Camino bajo del Castillo, s/n, 28692
    Villanueva de la Ca$\tilde{\mathrm{n}}$ada, 28692 Madrid, Spain\label{inst:rhea}
    \and
    Univ. Grenoble Alpes, CNRS, IPAG, 38000 Grenoble, France\label{inst:ipag}
    \and
    Institut d’Astronomie et d’Astrophysique, Université Libre de Bruxelles CP 226, Avenue Franklin Roosevelt 50, 
    B-1050 Brussels, Belgium\label{inst:ulb}
    \and
    European Space Agency (ESA), European Space Astronomy Centre (ESAC), Camino bajo del Castillo, s/n, 28692 Villanueva de la Ca\~nada, 28692 Madrid, Spain\label{inst:esac}
    \and
    Telespazio UK S.L. for European Space Agency (ESA), Camino bajo del Castillo, s/n, Urbanizaci\'on Villafranca del Castillo, 
    Villanueva de la Ca$\tilde{\mathrm{n}}$ada, 28692 Madrid, Spain\label{inst:telespazio}
    \and
    UNIDIA, Observatoire de Paris, Université PSL, CNRS, 5 Place Jules Janssen, 92190, Meudon, France\label{inst:unidia}
    \and
    LIRA, Observatoire de Paris, Université PSL, Sorbonne Université, Université Paris Cité, CY Cergy Paris Université, CNRS,
    92190 Meudon, France\label{inst:lira}
    \and
    CNES Centre Spatial de Toulouse, 18 avenue Edouard Belin, 31401 Toulouse Cedex 9, France\label{inst:cnes}
    \and
    Royal Observatory of Belgium, Avenue Circulaire/Ringlaan 3, B-1180 Brussels, Belgium\label{inst:orb}}

   \date{Received XXX; accepted XXX+1 day}

  \abstract
  {The Gaia Data Release 4 (DR4) expands radial velocity (RV) time series 
  coverage to around 40 million sources. Many of these targets display RV 
  periodic variations arising not only from orbital motion, but also from 
  stellar pulsation and rotation. } 
  {We aim to identify and reliably isolate true Keplerian signals using 
  a sophisticated periodogram analysis for each RV time series. 
  Furthermore, we analyse the RV residuals to uncover higher-order (tertiary) signals.}
  {In this work, we detail the input data provenance, the analytical 
  structure of our simple and composite models, the processing workflow, 
  and the rigorous filtering. For the newly introduced periodogram, 
  we detail the computational algorithm and the empirical false-alarm 
  probability distribution employed. Additionally, a jackknife resampling 
  procedure is implemented to evaluate the reliability and stability of the 
  derived periods. 
  The applied stringent filtering aims to reject spurious solutions induced 
  by stellar variability.}
  {This updated release expands the inventory of single-lined spectroscopic 
  solutions to 350\,915 SB1 and 77\,586 TrendSB1 solutions. 
  It also elevates the count of combined astrometric-spectroscopic binary 
  solutions from 33\,467 to 263\,193. The main results include the identification 
  of 1\,028 triple-star systems (SB1SB1) and 256 spectroscopic binaries featuring 
  pulsating stars.}
  {}
\authorrunning{Damerdji et al.}
\titlerunning{Gaia DR4: spectroscopic mutiple stars}
   \maketitle
%
%
\section{Introduction}\label{sec:intro}
The {\sl{Gaia}} satellite was launched on December 19$^{\mathrm{th}}$, 2013 and 
entered in science operation mid-2024 \citep{2016A&A...595A...1G}.
Since then, it has achieved recognition mainly through several Data Releases:
DR1 \citep{2016A&A...595A...2G},
DR2 \citep{2018A&A...616A...1G},
Early DR3 \citep{2021A&A...649A...1G, 2021A&A...650C...3G},
and DR3 \citep{2023A&A...674A...1G}.
The present paper is part of the {\sl{Gaia}} DR4 \citep{DR4-DPACP-297}.
{\sl{Gaia}} is an European Space Agency (ESA) experiment that collected an unprecedented
data set including astrometry, photometry, spectro-photometry of about 
2.8 billion objects (of which about 2 billion are consolidated), 
and medium-resolution spectroscopy of more than 250 million objects.
About 40 million sources have a measured radial velocity (RV).
This spectroscopy is provided by the on-board Radial Velocity Spectrometer 
\citep[RVS;][]{2018A&A...616A...5C} which is a slitless spectrograph acquiring
spectra in the near-infrared wavelength range 846-872\,nm, thus in the region of the
\ion{Ca}{ii} triplet.
The spectra are primarily used to provide radial velocities (RVs) 
complementing information from the astrometric channel with data along the line of sight,
giving access to the full six-dimensional phase-space information for a substantial fraction
of the observed stars. These spectra also contribute to the measurements
of the line broadening as well as to the determination of some physical
parameters, at least for the brightest stars. The satellite scans the whole sky and
at each passage or transit of an object, it acquires various measurements, providing
what we refer to as epoch data.

The {\sl{Gaia}} Data Processing and Analysis Consortium has 
been in charge of the reduction of the raw data up to the publication of the catalogue
\citep[DPAC][]{DR4-DPACP-213}. The Coordination Unit 6 (CU6) is responsible for the
spectroscopic processing of the RVS data and for the determination of the RVs. 
The overview of the CU6 processing for DR4 is detailed in \citet{DR4-DPACP-241} 
and the description of the epoch RVs entering the catalogue is given 
in \citet{DR4-DPACP-240}. The set of epoch RVs for each object constitutes 
a time series. The properties of the time series are scrutinised in 
\citet{DR4-DPACP-243}.

These time series can be more deeply investigated to find variations
related to a possible orbital motion in a binary 
(including single-lined spectroscopic binary)  or multiple systems.
Similarly to what happened in DR3 \citep[see][]{2025A&A...693A.124G}, the RVs
for the single-lined spectra provided by CU6 are transmitted to the 
Coordination Unit 4 (CU4, also named Object Processing) and more particularly
to the Non-Single-Star (NSS) processing. The NSS spectroscopic channel
operates in parallel and essentially, in a first step, independently of the 
NSS astrometric channel and of the NSS photometric channel. 
The present paper describes the DR4 NSS spectroscopic channel processing
and the related NSS-SB1 pipeline. The double-lined spectra are treated
in a different channel \citep[see][]{DR4-DPACP-269}. 
The output of the NSS-SB1 channel
can be further treated and possibly combined with the results
of the CU4-NSS astrometric channel or of the photometric one.

Section\,\ref{sec:sb1_input} describes the input data for the NSS-SB1 pipeline
and the necessary sanity checks. Section\,\ref{sec:compuational} details
the computational tools operating in this channel, while Sect.\,\ref{sec:underlyingmodel}
outlines the output models and their analytical expressions. The processing steps and 
the filtering of spurious solutions are detailed in Sect.\,\ref{sec:cu4nss_spectroSB1_processing}. 
Section\,\ref{ssec:cu4nss_spectroSB1_qa_verification_sb1} presents internal and external validation
results. Finally, Sect.\,\ref{sb1_conclusion} provides concluding remarks.
\section{The input data}\label{sec:sb1_input}
In the context of DR4, the data treated are those acquired between
25 July 2014 and 20 January 2020, thus spanning the first 66 months
of the extended mission of the satellite. 
We analysed the time series produced
by CU6 containing the single-line (univariate) RVs measured by the 
Single Transit Analysis (STA) modulus
\citep[see Appendix A.6 of][]{DR4-DPACP-241}.
In contrast to what was done in DR3, no selection has been done a 
priori based on the variability of the RVs (notably {\tt{rv\_chisq\_pvalue}}
or {\tt{rv\_renormalised\_gof}}). 
The majority of the time series considered here were computed as part
of the CU6 run in Bright mode \citep[see Appendix A.6,][]{DR4-DPACP-241}.
Another contribution is from the CU6 run in NSS mode
\citep[see Appendix A.6,][]{DR4-DPACP-241} that treated a list of
astrometric binary candidates and corrected the spectra position 
for the wavelength shift induced by their orbital motion.
This list of astrometric binary candidates is limited and preliminary
(i.e.\ before the final astrometric run and filtering);
its construction is described in Appendix A of
\citet{2024A&A...686L...2G}.
These objects can be recognised through the 
{\tt{astrometric\_motion\_corrected}} flag
set to True in table {\tt{all\_source\_rvs}}.

The ingested data set roughly amounts to
40 million objects \citep{DR4-DPACP-240}.
The time series consist of three main quantities: the observation time, the epoch RV;
and its associated uncertainty. Other constituents are essentially
various quality factors of the epoch data.
After the ingestion of the data and the final science run of the
NSS-SB1 pipeline, the CU6 processing proceeded to an additional post-processing,
essentially concerning the validation/invalidation of the epoch RVs. As a 
consequence, the time series processed by NSS-SB1 deliver results that are not
identically similar to what would have been expected on the basis of the
published time series. The imposed schedule did not permit to properly apply the 
necessary post-processing to the input NSS-SB1 data to remove this oddity. 

The NSS-SB1 treatment also required the inclusion of auxiliary tables
of pulsating-star periods: mainly for Cepheids, RR Lyrae and Long Period Variables.
In addition to the RV time series, modelling scan-angle related effects requires
the corresponding scan-angle positions to be available. They are extracted
from the {\tt{epoch\_astrometry}} table.
\subsection{Characteristics of the input data}
Our entry list includes all the bright star (single-lined) 
processed by CU6/STA. The effective temperatures of these stars extend 
the 3875–8125 K range adopted in DR3 to all values cooler than or equal to 14500 K.
In their treatment, the CU6/STA measures the RVs for all stars
brighter than $G_{\mathrm{RVS}} = 14$\,mag. For fainters stars,
CU6/STA delivers correlation functions without deriving the associated RVs.
In any case, these faint stars fail to qualify for processing under
our work package.
All stars, up to $G_{\mathrm{RVS}} = 14$\,mag, were processed 
to assess the capability of the NSS-SB1 pipeline to detect 
small variations but also to better
define the thresholds that delimit the zone of safe treatment.
Following this, stringent filtering criteria were deduced and applied 
to achieve high-quality final results (they are described below).
For a time series to be accepted into the NSS-SB1 processing chain,
it must have a strict minimum of 12 epoch RVs.
This restriction is necessary to ensure a fair and consistent
treatment of all models introduced during this DR4 cycle.

The NSS input builder ingests observation times and RVs
(and their uncertainties) from the 
{\tt{rvs\_epoch\_pa\-rame\-ters\_single}} table. The observing dates
(from column {\tt{obs\_time\_rv}}) are in fact expressed
in the solar-system barycentric reference frame. 
The observation dates
were stored relative to the reference epoch J2010.0 and are transformed
at the time of input to the reference epoch J2017.5.
The RVs are also in the barycentric reference frame and drawn from
{\tt{radial\_velocity}} column in the same table. The uncertainties
on the RVs are extracted from the {\tt{radial\_velocity\_error}} column.
The RVs considered were those validated by the CU6/STA processing
({\tt{rv\_invalid\_reason}}\,=\,0). The uncertainties on the RVs
are then inflated by the astrometric excess noise to account for the
wavelength zero-point fluctuations arising from the astrometry and slitless nature of the RVS instrument.
\subsection{Cleaning time series before processing}
\label{ssec:cu4nss_spectroSB1_cleaning}
Several sanity checks and filtering are performed on the time series before
the processing. Some CU6 valid transits are excluded at the input due to the 
absence of astrometric or photometric data.
The observing date, the RV and its uncertainty must be finite numbers.
The RV must be in the range [--1000,1000]\,km\,s$^{-1}$.
The RV uncertainty must be strictly positive, with a lower bound
of 0.001\,km\,s$^{-1}$.
We drop the CU6/STA measurements that have been flagged as outliers
either for its RV, its $G_{\mathrm{RVS}}$ magnitude, its line-broadening
velocity ({\tt{vbroad}}) or the height of the selected peak in the cross-correlation
function {\tt{ccfmax}} \citep{DR4-DPACP-243}. The final {\tt{ccfmax}} filtering
has been observed as overly aggressive in several situations.
For stars fainter than $G_{\mathrm{RVS}}$\,=\,12, transits that were
deblended or reblended  \citep{DR3-DPACP-154} by CU6 processing are
filtered out. RVs are split into 30 bins of uniform widths.
Then, we tally the number of consecutive empty bins. If this count is over 20,
the lot of measurements located on the side of the gap with the least count
are filtered out. This is, for example, useful for Mira stars that often
tend to have a bimodal set of velocities separated by a large
gap due to a CU6 processing problem. The number of observations dropped by this
filter is written in {\tt{n\_edge\_observations}}. The number of successive empty
bins is reported in {\tt{n\_sucessive\_empty\_bins}}.

A subset of the targets exhibit double-lined spectra across a limited number
of transit observations. However, the double-lined star processing pipeline
requires a minimum threshold of 10 double-lined RV measurements to operate
effectively \citep{DR4-DPACP-269}. When targets fail to meet this criterion, their
two-dimensional RVs are replaced with one-dimensional
velocities derived by the CU6/STA module, routing them to the 
single-lined processing channel instead. These sources are flagged by a non-zero
{\tt{fraction\_double\_lined}} parameter within the {\tt{all\_source\_rvs}} table.
In such cases, the substituted single-lined RV and its associated 
uncertainty are recorded, respectively,  in the {\tt{radial\_velocity\_single}} and 
in the {\tt{radial\_velocity\_single\_error}} attributes of the
{\tt{rvs\_epoch\_parameters\_double}} table.

If the final cleaned RV time series contains fewer than 12 measurements,
the source is excluded from further processing  and an empty solution  is returned.
Depending  on whether the rejection occurred prior to or following the
cleaning procedure, either flag 8 (i.e.\,$2^8$) of flag 9 is assigned
(see \tabref{table:flag}). 

To minimise the impact of data model alterations, the final cleaned data are
copied into arrays of primitive types for the remainder of the processing 
\section{Computational tools}
\label{sec:compuational}
Even with numerous significant upgrades, our {\sl{Gaia}} DR4 processing
maintained the same philosophy as for DR3. Thus, we will focus on the changes
introduced in {\sl{Gaia}} DR4 and recommend the reader to consult
\citet{2025A&A...693A.124G}, as it provides a detailed explanation
of the DR3  pipeline.\\
As in DR3, the Bayesian approach was not employed due to computational time 
constraints and the large volume of input time series.
\subsection{Linear algebra tools}
Our work package provides multiple approaches when dealing 
with linear algebraic systems.
We briefly describe them in the following.
1.- Normal equations are used to solve $\mathrm{\left(2 \times 2\right)}$ 
and $\mathrm{\left(4 \times 4\right)}$ algebraic systems in the periodogram 
(see \secref{ssec:periodogram}).
2.- Eigenvalue decomposition and pseudo-inverse matrices are computed when refining 
non-linear models. This decomposition is preferred over other, faster 
methods because of its robustness. 
The eigenvalues of systems smaller or equal to $\mathrm{\left(4 \times 4\right)}$ 
are computed by Cardano-Ferrari methods.
3.- We use a separable variable technique when refining non-linear 
models \citep[see Appendix C of ][for more details]{2025A&A...693A.124G}.
4.- The Cholesky decomposition is favoured in trend solutions (see below) since 
it naturally allows the system to be updated  when the trend polynomial degree is 
incremented \citep[see Section\,6.3.5 of ][]{2025A&A...693A.124G}.
5.- Semi-definite positive matrices are preconditioned with a Jacobi method prior 
to eigenvalue or Cholesky decomposition. With this, observation dates do not 
need to be standardised to small numbers as the preconditioning implicitly 
manages them in models with trends. 
This technique also allows stabilising the gradient descent for 
short-period solutions.
\subsection{The periodogram}
\label{ssec:periodogram}
The least-squares periodogram
(\citealt{1985A&AS...59...63H}, \citealt{2009A&A...496..577Z}) 
used in DR3 tends to favour solutions with low eccentricities, potentially 
overlooking those with moderate eccentricities, given that its implicit linear 
model is a pure sine function. 
This is due to the fact that the power of a general signal is 
distributed over several frequencies
and thus have a decreased power into the fundamental frequency. 
To enhance our periodogram
performance relative to moderate-eccentricity RV curves, 
we updated the linear model of the periodogram 
(along the lines of the multi-frequency Fourier technique,
see e.g.\ \citet{2001MNRAS.327..435G}).

\subsubsection{Global methodology}\label{ssec:cu4nss_spectro_peridogram_methodology}
We start by extending the Fourier series expansion to include the first 
harmonic of the trial frequency $f$ :
\begin{equation}
\begin{split}
    \mathrm{RV}(t) = a_0 ~ &+ ~ a_1 ~ \cos(2~\pi~f~t) + ~ b_1 ~ \sin(2~\pi~f~t) \\
     &+ ~ a_2 ~ \cos(4~\pi~f~t) + ~ b_2 ~ \sin(4~\pi~f~t) \,\,\, .
\end{split}
    \label{eq:cu4nss_spectro_FOURIER2HAR}
\end{equation}
The extended Fourier series expansion is an adaptable model capable of 
fine-tuning non-Keplerian patterns. This would lead to an enhanced detection 
of stellar intrinsic variability at the cost of genuine Keplerian signals. 
To make this model better suited to Keplerian curves, we construct the 
true anomaly using the following approximations :
\begin{eqnarray}
    e &\approx& \sqrt{\dfrac{a_2^2 + b_2^2}{a_1^2 + b_1^2}} \label{eq:cu4nss_spectro_APPROACHEDE} \\
    T_{\mathrm{0}} &\approx& \dfrac{\mathrm{atan2}(-b_1, a_1) - \mathrm{atan2}(-b_2, a_2)} {2 ~ \pi ~ f}
    \label{eq:cu4nss_spectro_APPROACHEDT0}
\end{eqnarray}
where $\mathrm{atan2}$ is the four-quadrant inverse tangent function.\\
Using the approached values of the eccentricity $e$ and of the time of 
periastron passage $T_{\mathrm{0}}$, we can compute the associated true 
anomaly $v(t)$ through the well-known equations :
\begin{eqnarray}
    M(t) &=& 2 ~ \pi ~ f ~ \left(t - T_{\mathrm{0}}\right) \\
    E(t) &=& M(t) + e ~ \sin E(t) \\
    \cos{v(t)} &=& \frac{\cos E(t) - e}{1 - e \, \cos{E(t)}} \\
    \sin{v(t)} &=& \frac{\sqrt{1-e^2} \, \sin E(t)}{1 - e \, \cos{E(t)}} \,\,\, ,
    \label{eq:cu4nss_spectro_COSVSINV}
\end{eqnarray}
$M(t)$ and $E(t)$ being the mean and eccentric anomalies respectively.
The final model becomes :
\begin{equation}
    \mathrm{RV}(t) = \gamma + A ~ \left[\cos v(t) + e\right] + B ~ \sin v(t)
\label{eq:cu4nss_spectro_LINEARIZED_RV}
\end{equation}
which can be considered as linear in $\gamma$, $A$ and $B$ 
assuming $e$ and $T_{\mathrm{0}}$.
The parameters $A$ and $B$ correspond respectively to 
$A = K \cos \omega$ and $B = -K \sin \omega$
\footnote{The Eq.\,10 in \citet{2025A&A...693A.124G} contains 
a mistake. The minus sign
in front of the sine in the expression of $\beta$ has been omitted. 
This is a typographical error
since the mathematical formula used in the code is correct.}. 
$K$ and $\omega$ are the semi-amplitude and the argument of 
periastron of the orbit, respectively.

For every trial frequency $f$, we compute the ratio of the independent quadratic 
sums $\chi^2_0 - \chi^2$ and $\chi^2$. $\chi^2_0$ and $\chi^2$ are the quadratic 
sums of the residuals with respect to a constant $\mathrm{RV}(t)$ and with respect
to the model defined in \equref{eq:cu4nss_spectro_LINEARIZED_RV}, respectively :
\begin{equation}
    \chi^2_0 = \sum_{i=1}^N {\left(\dfrac{\mathrm{RV}(t_i) - a_0}{\sigma_i}\right)^2}
    \label{eq:cu4nss_spectro_CHI20}
\end{equation}

\begin{equation}
    \chi^2 = \sum_{i=1}^N {\left(\dfrac{\mathrm{RV}(t_i) - \gamma - A ~ \left[\cos v(t_i) + e\right] - B ~ \sin v(t_i)}{\sigma_i}\right)^2}
    \label{eq:cu4nss_spectro_CHI2}
\end{equation}
where $N$ and $\sigma_i$ refer to the number of observations and 
the individual RV uncertainties.\\
The periodogram $\mathcal{P}(f) = \dfrac{\chi^2_0 - \chi^2}{\chi^2}\dfrac{N - 5}{4}$ 
roughly follows an $F$-distribution with $(4, N - 5)$ degrees of freedom under the 
null-hypothesis of white noise. Actually, this only rigorously holds
for the model given by \equref{eq:cu4nss_spectro_FOURIER2HAR}.

\subsubsection{Computational Details}
\label{ssec:cu4nss_spectro_peridogram_computation}
We begin by estimating, in the least-squares sense, the linear parameters 
$a_0, a_1, a_2, b_1, b_2$ of the model (\ref{eq:cu4nss_spectro_FOURIER2HAR}). 
This implies solving the $\mathrm{\left(4 \times 4\right)}$ algebraic system :
\begin{equation}
    \mathbf{C} \left( \begin{array}{c} 
    a_1 \\ b_1 \\ a_2 \\ b_2 
   \end{array} \right) = 
   \left[ \begin{array}{c} 
    \mathrm{cov}(C_1,\mathrm{RV}) \\ \mathrm{cov}(S_1,\mathrm{RV}) \\ \mathrm{cov}(C_2,\mathrm{RV}) \\ \mathrm{cov}(S_2,\mathrm{RV})
    \end{array} \right]
    \label{eq:cu4nss_spectro_SYSTEMFOURIER2}
\end{equation}
where $\mathrm{cov}(x,y)$ refers to the covariance operator given by
$$\mathrm{cov}(x,y) = \langle x ~ y\rangle - \langle x\rangle ~ \langle y\rangle ,$$ 
$\langle~\rangle$ being the weighted mean operator. $C_1$, $S_1$, $C_2$ and $S_2$ 
are $\cos(2 \pi f t)$, $\sin(2 \pi f t)$, $\cos(4 \pi f t)$ and $\sin(4 \pi f t)$ 
respectively. The $\mathrm{\left(4 \times 4\right)}$ 
curvature matrix $\mathbf{C}$ is: 
$$\mathbf{C} = \left[ \begin{array}{llll} 
    \mathrm{cov}(C_1,C_1) & \mathrm{cov}(C_1,S_1) & \mathrm{cov}(C_1,C_2) & \mathrm{cov}(C_1,S_2)\\
    \mathrm{cov}(C_1,S_1) & \mathrm{cov}(S_1,S_1) & \mathrm{cov}(S_1,C_2) & \mathrm{cov}(S_1,S_2)\\
    \mathrm{cov}(C_1,C_2) & \mathrm{cov}(S_1,C_2) & \mathrm{cov}(C_2,C_2) & \mathrm{cov}(C_2,S_2)\\
    \mathrm{cov}(C_1,S_2) & \mathrm{cov}(S_1,S_2) & \mathrm{cov}(C_2,S_2) & \mathrm{cov}(S_2,S_2)\\
    \end{array} \right]\,.$$  
The system (\ref{eq:cu4nss_spectro_SYSTEMFOURIER2}) is solved by normal equations. 
Calculating the system's condition number can be skipped since it includes 
small numerical values.  Controlling the determinant is therefore sufficient.
$a_0$ is then deduced through: $$a_0~=~\langle\mathrm{RV}\rangle~-~a_1~\langle C_1\rangle~-~b_1~\langle S_1\rangle~-~a_2~\langle C_2\rangle~-~b_2~\langle S_2\rangle .$$
The approached eccentricity as defined in \equref{eq:cu4nss_spectro_APPROACHEDE} 
may diverge. We set $\mathcal{P}(f) = \mathrm{NaN}$ when $e > 0.95$.

Calculating the cosine and sine values for the true anomaly is speeded up 
through interpolation to the nearest neighbour within a precomputed grid of 
1000 eccentricities by 8192 phases.

Lastly, we resolve system (\ref{eq:cu4nss_spectro_LINEARIZED_RV}) 
by addressing the $\mathrm{\left(2 \times 2\right)}$ algebraic system :
\begin{equation}
    \left[ \begin{array}{ll} 
    \mathrm{cov}(C_v,C_v) & \mathrm{cov}(C_v,S_v) \\
    \mathrm{cov}(C_v,S_v) & \mathrm{cov}(S_v,S_v)\\
    \end{array} \right]
    \left( \begin{array}{c} 
    A \\ B
   \end{array} \right) =
   \left[ \begin{array}{c} 
    \mathrm{cov}(C_v,\mathrm{RV}) \\ \mathrm{cov}(S_v,\mathrm{RV})
    \end{array} \right]
    \label{eq:cu4nss_spectro_SYSTEM_CosSinV}
\end{equation}
$C_v$ and $S_v$ are $\left[\cos v(t) + e\right]$ and $\sin v(t)$ respectively.
Similarly to system (\ref{eq:cu4nss_spectro_SYSTEMFOURIER2}), the system
(\ref{eq:cu4nss_spectro_SYSTEM_CosSinV}) is also solved by the normal equations.
$\gamma$ is then deduced through:
$$\gamma~=~\langle\mathrm{RV}\rangle~-~A~\langle\left[\cos v(t) + e\right]\rangle~-~B~\langle\sin v(t)\rangle .$$

The periodogram is evaluated on a regular frequency grid spanning from 
$\frac{1}{1.5 \, \Delta T}$ to $4\text{ d}^{-1}$, with a step size of 
$\frac{1}{100 \, \Delta T}$, where $\Delta T$ denotes the temporal baseline. 
Exploring periods exceeding $\Delta T$ enables the detection 
of long-term trend signals.
\subsubsection{The False Alarm Probability}
\label{ssec:cu4nss_spectro_false_alarm}
The peaks observed in the periodogram may arise from interactions between 
the noise in the signal and the irregular temporal sampling. The false alarm 
probability (based on the determination of the largest peak) was determined 
to evaluate the statistical significance of the periodogram peaks and 
rule out artifacts caused by noise-sampling interactions.
The peaks at different frequencies exhibit strong correlation, and an 
analytical formulation for the distribution of their maximum remains unavailable.

We employed an approximate formulation derived from the offline computation 
of thousands of empirical cumulative distribution functions (hereafter {ECDFs}), 
modelling the maximum periodogram, $\Theta = \max(\mathcal{P}(f))$, of Gaussian 
white noise sampled at the observation dates of the RVS standard stars. 
Subsequently, each ECDF was fitted, using a Nelder-Mead minimisation :
\begin{equation}
\mathrm{ECDF} = I_x^c(a / 2, b / 2)
\label{eq:du434_ecdf_approxi_form}
\end{equation}
$I_x$ being the regularised incomplete Beta function and 
$x = (a ~ \Theta) ~ / ~ (a ~ \Theta ~ + ~ b)$. 
This functional form was adopted because it corresponds 
to the theoretical distribution of the maximum of uncorrelated 
\textit{F}-statistic variables. \\ 
Finally, the derived coefficients were interpolated using 
combinations of the sample size $N$ and $\Delta T$ expressed in days. We obtained : 
\begin{equation}
    \begin{array}{lll}
    a &=& 4.2557803840 \\
    b &=& 1.0221381344 \times N ~ - ~ 5.1081082594 \\
    c &=& \exp(10.3067558848 ~ - ~ 30.8890662135 ~ / ~ N \\
    &&~~~~~~~~+0.9835185721 \times \Delta T ~ / ~ 2000).
    \end{array}
    \label{eq:du434_ecdf_approxi_coefs}
\end{equation}

\begin{figure}
    \begin{center}
    \includegraphics[width=0.99\linewidth]{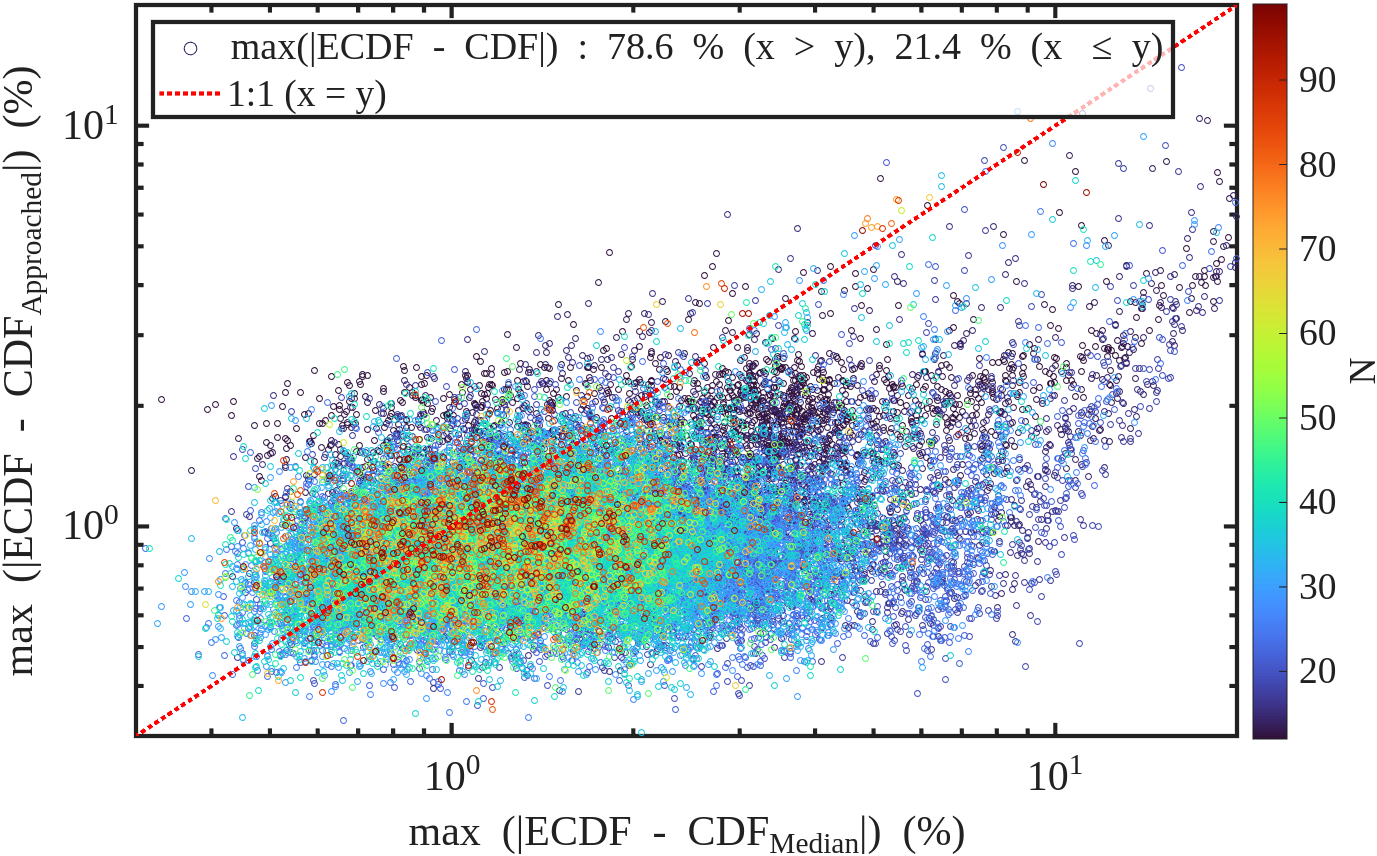}
    \caption[Comparison between approximate and empirical ECDFs]{\label{fig:cu4nss_du434_ecdf_approx} 
    Comparison of the maximum 
    distance between offline-computed ECDFs and the approximate analytical 
    formula versus the distance to median ECDFs (relative to the 
    DR3 methodology), for various lengths $N$ of the input time series. 
    The proposed approximation improves probability estimation 
    for 78\% of the ECDFs.}
    \end{center}
\end{figure}

To evaluate the performance of this approximation relative 
to the approach adopted in DR3 — which relied on the median 
ECDFs for each $N$ — \figref{fig:cu4nss_du434_ecdf_approx} 
compares the maximum distance between the offline-computed 
ECDFs and the approximate formula against the maximum distance 
between those ECDFs and the median ECDF. The proposed methodology 
improves the probability estimation for 78\% of the cases.

Processing was conducted using a false alarm probability 
threshold of 5\% (a confidence limit of 95\%), defining an 
acceptable false positive rate of 5\%. The peak-height threshold 
is determined from the number of observations ($N$) and the 
time span ($\Delta T$) of the input RV time series, 
applying the coefficients specified in 
 \equref{eq:du434_ecdf_approxi_coefs}. 
Up to 100 peaks exceeding this threshold are retained, 
with the confidence level (\texttt{conf\_spectro\_period}) 
for each peak evaluated via  \equref{eq:du434_ecdf_approxi_form}. 
The total number of peaks exceeding the detection limit is 
recorded in \texttt{n\_significant\_periods}. When multiple 
significant peaks are identified, the amplitude ratio between 
the primary and secondary highest peaks is stored in 
\texttt{highest\_peaks\_ratio}. Flag 10 is assigned if 
no significant peak can be found 
(see \tabref{table:flag}).
\subsubsection{The Bootstrap Probability}\label{ssec:cu4nss_spectro_bootstrap}
To enhance the reliability of the derived period, the 
bootstrap probability of the primary candidate was evaluated. 
Following the selection of the final period 
(\secref{ssec:cu4nss_spectro_sb1}), an iterative jackknife 
sampling procedure was performed on the RV time 
series, omitting a single observation per iteration. For each 
of the $N$ shortened datasets,  \equref{eq:cu4nss_spectro_LINEARIZED_RV}
was fitted, and the persistence of the spectral peak above the 
95\% confidence level was evaluated using \equref{eq:du434_ecdf_approxi_form}. 
The proportion of iterations in which the peak remained significant 
defines the \texttt{bootstrap\_probability} of the best period. 
Notably, this metric is strongly dependent on the chosen 
confidence threshold and will vary accordingly if a different 
threshold is applied.
\section{Underlying orbital models}
\label{sec:underlyingmodel}
For DR3, the only models considered by the NSS-SB1 pipeline
were {\tt{SB1}}, {\tt{TrendSB1}}, and the unpublished {\tt{StochasticSB1}}.
For DR4, the list of models has been substantially 
increased.
\subsection{Definition of the solutions}
\label{ssec:cu4nss_spectro_solution_definition}
The single-lined channel yields five primary types of solutions, 
three of which are reported in the published catalogue:
\begin{itemize}
    \item \texttt{SB1} ({\tt{nss\_two\_body\_orbit}} table): 
    RVs are modelled using a single-lined Keplerian orbital solution.
    \item \texttt{TrendSB1} ({\tt{nss\_non\_linear\_spectro}} table): 
    Radial velocities are modelled via polynomial expansion when the 
    observational baseline does not fully cover the orbital period.
    \item \texttt{Pulsation} ({\tt{nss\_two\_body\_orbit}} table): 
    RV variations induced by stellar pulsations are approximated 
    by a single-lined Keplerian model with a fixed period.
\end{itemize}
The two remaining solution categories excluded from publication are:
\begin{itemize}
    \item \texttt{StochasticSB1}: No deterministic model provides 
    an acceptable fit to the observations.
    \item \texttt{ScanAngleK$_{1,12}$}: The velocity signal is modelled as a 
    sinusoidal function of the observational scan angle in \texttt{ScanAngleK$_1$}, or 
    as an extended sinusoidal function including an additional 
    harmonic in \texttt{ScanAngleK$_{12}$}.
\end{itemize}

In addition to these three primary solution types, the pipeline 
generates seven composite models:
\begin{itemize}
    \item \texttt{SB1SB1} ({\tt{nss\_multiple\_orbits}} table): 
    RVs are modelled using two superimposed single-lined 
    Keplerian orbital solutions for an inner and an outer orbit.
    \item \texttt{SB1TrendSB1} ({\tt{nss\_multiple\_orbits}} table): 
    RVs are modelled by combining a periodic single-lined 
    Keplerian full solution with a polynomial expansion potentially 
    representing a long-period outer orbit.
    \item \texttt{SB1ScanAngleK$_{1,12}$} ({\tt{nss\_two\_body\_orbit}} table): 
    RVs are represented as the sum of a Keplerian 
    orbital solution and a 
    sinusoidal (or extended) function of the observational scan angle.
    \item \texttt{TrendSB1ScanAngleK$_{1,12}$} 
    ({\tt{nss\_non\_linear\_spectro}} table): 
    RVs are modelled using a combination of a polynomial trend and a 
    sinusoidal (or augmented) modulation dependent on the observational scan angle.
    \item \texttt{PulsationSB1} ({\tt{nss\_multiple\_orbits}} table): 
    RVs account for both a stellar-pulsation signal and an additional 
    Keplerian orbital solution corresponding to an undetected companion.
    \item \texttt{PulsationTrendSB1} ({\tt{nss\_multiple\_orbits}} table): 
    RVs incorporate both a stellar pulsation component and a polynomial 
    trend associated with a possible long-period companion. 
    \item \texttt{PulsationScanAngleK$_{1,12}$} ({\tt{nss\_two\_body\_orbit}} table): 
    RVs are modelled as the linear superposition of a Keplerian 
    pulsation component and a sinusoidal (or extended) modulation dependent 
    on the observational scan angle.
\end{itemize}
\subsection{\texttt{SB1} solutions}
\label{ssec:cu4nss_spectro_sb1}
The \texttt{SB1} Keplerian orbital fitting is carried out following the identification of 
significant candidate frequencies via periodogram analysis at a specified 95\,\% 
confidence level. For each significant frequency, the target $\chi^2$ function, 
similar to the one defined in \equref{eq:cu4nss_spectro_CHI2}, is minimised over 
a reduced three-dimensional parameter space consisting of frequency ($f$), 
eccentricity ($e$), and periastron passage time ($T_0$). 
This optimization employs a separable non-linear least-squares approach integrated 
within the Levenberg-Marquardt algorithm \citep[as described in 
Appendix C.2 of ][]{2025A&A...693A.124G}. To avoid local minima, nine 
independent optimisations are conducted per candidate frequency using a set 
of initial parameter estimates. The primary initial condition is directly 
derived from the periodogram peak solution 
(Equations\,\ref{eq:cu4nss_spectro_APPROACHEDE} and 
\ref{eq:cu4nss_spectro_APPROACHEDT0}), whereas the remaining eight starting 
points are systematically distributed on a regular grid defined by 
$e \in \{0, 0.5\}$ and $T_0 \in \{0, 0.25, 0.5, 0.75\} / f$. 
The use of the primary initial condition is a new \gdr{4} 
feature compared to \gdr{3}.\\
The resulting ($3 \times 3$) linear systems during this minimisation procedure are 
solved via the Moore-Penrose pseudo-inverse, mitigating numerical instabilities 
and singularities associated with circular orbits ($e = 0$), where the gradient 
of the velocity function with respect to eccentricity vanishes.

When a processed star is classified as an eclipsing binary by Coordination Unit 7 
\citep[CU7, also named Variability Processing][]{2023A&A...674A..16M}, 
the input CU7 orbital frequency is evaluated via our periodogram working on RV.
If found to be statistically significant, this frequency is incorporated 
into the set of candidate frequencies.

Following the determination of the optimal solution $\{f, e, T_0\}_{\mathrm{Best}}$, 
the parameter covariance matrix is evaluated via the classic formulation of partial 
derivatives given by \citet{1910PAllO...1...33S} using the non-linearised model:
\begin{equation}
    \mathrm{RV}(t) = \gamma + K ~ \left[\cos(v(t) + \omega) + e \cos\omega\right] \,\,\,.
\label{eq:cu4nss_spectro_NONLINEARIZED_RV}
\end{equation}
If the resulting covariance matrix is ill-conditioned, the orbit is constrained to 
be circular ($e = 0$). In such cases, the fitting procedure begins by optimising 
the linearised circular model:
\begin{equation}
    \mathrm{RV}(t) = \gamma + a ~ \cos(2~\pi~f~t) + b ~ \sin(2~\pi~f~t)
    \label{eq:cu4nss_spectro_circular_linear}
\end{equation}
from which we deduce the non-linear circular model:
\begin{equation}
    \mathrm{RV}(t) = \gamma + K ~ \cos M
    \label{eq:cu4nss_spectro_circular_nonlinear}
\end{equation}
such that $K = \sqrt{a^2 + b^2}$ and $T_0 = \frac{\mathrm{atan2}(-b / a)}{2 \pi f}$
{\bf{(implicitly present in $M$)}}. 
The argument of periastron $\omega$ in circular orbits is fixed to zero. 
To test the null-hypothesis of a circular orbit ($e = 0$) against the alternative 
of a non-zero eccentricity ($e > 0$), we employ an $F$-test for nested models 
\citep[equivalent to the Lucy-Sweeney test;][]{1971AJ.....76..544L}.

The system issues flags 13, 14, and 16 for a singular elliptical-solution 
covariance matrix, the execution of the Lucy-Sweeney test, and a singular 
circular-solution covariance matrix, respectively 
(see \tabref{table:flag}).

For each successfully validated $\texttt{SB1}$, the corresponding \gmag-band 
light curve, where available, is phase-folded using the orbital solution, and 
its string length is calculated following Equation~4 of \citet{1996PASP..108..851S}. 
The statistical significance of the string length against a 
white-noise null-hypothesis 
is retrieved from a pre-computed auxiliary lookup table. 
Flag 28 is activated when the 
\gmag-band photometry is significantly ordered by the orbital solution. 
This indicator serves as a diagnostic warning that the derived orbital period 
may stem from stellar intrinsic variability, while simultaneously facilitating 
the identification of eclipsing and ellipsoidal variable systems.

Flag 29 is triggered when the derived semi-amplitude satisfies $K \leq 2$\,\kms, 
alongside template parameters of $\fieldName{rv_template_teff} \leq 5000\,\mathrm{K}$ 
and $\fieldName{rv_template_logg} \leq 3\,\mathrm{dex}$ 
(see \tabref{table:flag}). 
This flag cautions that the inferred solution may originate from stellar oscillations 
rather than true orbital motion.
\subsection{\texttt{TrendSB1} solutions}
\label{ssec:cu4nss_spectro_trendsb1}
Unlike the \gdr{3} pipeline, the current architecture automates the identification 
of trend solutions directly from the periodogram analysis. 
When the primary significant 
periodogram peak coincides with the lower bound of the sampled frequency grid, 
the system automatically transitions to a polynomial 
representation of the velocity variations.

Once initiated, the trend fitting pipeline adopts the exact methodology implemented 
in \gdr{3} \citep[see][]{2025A&A...693A.124G}. 
The RV observations are fitted 
iteratively using polynomial functions of increasing order up 
to a maximum trial degree of 4. 
The model expansion terminates at the lowest degree that yields a statistically 
significant improvement, evaluated via a $F$-test at a 
99.865$\%$ confidence threshold. 
Additionally, polynomial solutions are constrained to exhibit at most two single 
local extrema within the observational interval.

In \gdr{3}, third- and fourth-degree polynomial fits 
suffered from numerical instability 
and divergence due to unstandardised time coordinates. 
By incorporating Jacobi preconditioning 
alongside Cholesky decomposition, stable convergence is 
successfully achieved for these 
higher-order polynomials without numerical divergence.

For consistency with standardised catalogue parameters, 
the derived polynomial is 
expressed in terms of the \hip formalism 
\citep[see Section 2.3.3 of ][] {1997yCat.1239....0E}.

Flag 17 is issued if the covariance matrix of the trend 
solution is 
singular (see \tabref{table:flag}).
\subsection{\texttt{Pulsation} solutions}
\label{ssec:cu4nss_spectro_pulsation}
To support the processing pipeline, an auxiliary sample of 
\num{659665} sources was selected, 
incorporating \gdr{3} Cepheid and RR Lyrae variable stars   
\citep{2023A&A...674A..17R, 2023A&A...674A..18C} alongside 
long-period variables (LPVs) drawn from the 
\gaia Focused Product Release \citep{2023A&A...680A..36G}.\\
The periodogram power at the candidate pulsation frequency is computed, and the 
statistical confidence of the resulting peak is evaluated. If the confidence level 
falls below the 95$\%$ threshold, processing terminates, and flag~11 is assigned
(\tabref{table:flag}).\\
Conversely, if the periodogram peak is statistically significant, the optimization of 
the \texttt{Pulsation} model proceeds following the identical framework established 
for the \texttt{SB1} solutions (see \secref{ssec:cu4nss_spectro_sb1}), with the 
sole exception that the CU7 period is held fixed throughout the parameter fitting.

Approximating pulsations with a standard Keplerian model may prove inadequate for 
non-radial pulsations or radial pulsations exhibiting prominent overtones. 
Nonetheless, this approach was preferred over a Fourier series expansion owing 
to its superior robustness when handling sparse RV curves.

Flags 19 and 21 are assigned if the covariance matrix of the eccentric or 
circular \texttt{Pulsation} solution is singular, respectively 
(see \tabref{table:flag}).

It is worth noting that a circularised pulsation model is strictly linear and 
therefore does not require an iterative minimisation procedure.
\subsection{\texttt{ScanAngleK$_1$} and \texttt{ScanAngleK$_{12}$} solutions}
\label{ssec:cu4nss_spectro_scanangle}
In this model, we first fit the sinusoidal relation:
\begin{equation}
\mathrm{RV}(t) = \gamma~+~a~\cos(\psi)~+~b~\sin(\psi)
\label{eq:cu4nss_spectro_scan_angle_k1}
\end{equation}
where $\psi$ denotes \fieldName{scan_pos_angle}.
We then test this fit against the null-hypothesis of a constant RV using 
a nested $F$-test with a significance threshold of $99.865\,\%$. 
If this relation is accepted, we proceed to compare it with the extended model:
\begin{equation}
\begin{split}
\mathrm{RV}(t) = \gamma~&+~a_1~\cos(\psi)~+~b_1~\sin(\psi)\\
&+~a_2~\cos(2 \psi)~+~b_2~\sin(2 \psi)~.
\end{split}
\label{eq:cu4nss_spectro_scan_angle_k12}
\end{equation}
The two models are subsequently compared using a second nested $F$-test 
at the same 99.865$\%$ significance threshold. Finally, the \fieldName{solution_type} 
is designated as either \texttt{ScanAngleK$_1$} or \texttt{ScanAngleK$_{12}$}, depending on 
which model is statistically favoured.
\subsection{Seeking for a second model in the residuals 
and composite models}
\label{ssec:cu4nss_spectro_residual}
Following the fit of each model, the corresponding best-fit curve is subtracted 
from the data, and the resulting residuals are inspected to determine whether a 
composite model is required. If all residual values fall below the observational 
uncertainties, subsequent analysis is halted.\\
The three possible models for the residuals are \texttt{SB1}, \texttt{TrendSB1}, 
and \texttt{ScanAngleK$_{1,12}$}, with the latter being tentatively applied 
only if it was not already used as a first model. If no premier model can be fitted, 
a \texttt{StochasticSB1} solution is returned.

The second model can only be derived if the premier model is not a 
\texttt{StochasticSB1} solution, does not raise Flag 29 (cautioning against 
stellar oscillations masquerading as orbital motion), and -- when classified 
as an \texttt{SB1} -- exhibits a significance exceeding 5.

The minimisation procedure remains unchanged: the parameter space is reduced 
via the separable-variable technique, followed by the computation of the covariance 
matrix using the non-linear model over the complete set of parameters. 
Flag 25 is assigned if the covariance matrix is singular 
(see \tabref{table:flag}). Furthermore, a composite solution 
may be rejected in favour of the premier model if its significance -- evaluated 
according to model-specific criteria -- falls below 5, or if the efficiency of the 
total covariance matrix is not in the range $\left]0,1\right]$
\citep{1989BAICz..40..394E}.\\

When the premier model is a \texttt{Pulsation} and the 
second model is an \texttt{SB1} 
with a period equal to a fractional harmonic 
(1$/$2 or 1$/$3) of the \texttt{Pulsation} 
period, calculation of the composite model is omitted. 
Furthermore, this process is also 
halted if both the premier and second models are \texttt{TrendSB1}. In such cases, 
flag 23 is raised (see \tabref{table:flag}).

The orbital circularization is evaluated if the initial fit converges to zero 
eccentricity, resulting in a singular covariance matrix.
\subsection{\texttt{SB1SB1} solutions}
\label{ssec:cu4nss_spectro_sb1sb1}
When the premier model is \texttt{SB1}, the periodogram of 
the residuals is constrained 
by the primary solution period, ensuring that the outer period remains larger than 
the inner one.

If the second model is also of type \texttt{SB1}, 
the composite model \texttt{SB1SB1} 
is applied and subsequently linearised as follows:
\begin{equation}
\begin{split}
    \mathrm{RV}(t) = \gamma~+~A_1~\left[\cos v_1(t)~+~e_1\right]~+~B_1~\sin v_1(t)\\+~A_2~\left[\cos v_2(t)~+~e_2\right]~+~B_2~\sin v_2(t)
\end{split}
\label{eq:cu4nss_spectro_LINEARIZED_RV_SB1SB1}
\end{equation}
The parameters $A_1$, $B_1$, $A_2$, $B_2$ correspond to $K_1\cos\omega_1$, 
$-K_1\sin\omega_1$, $K_2\cos\omega_2$ and $-K_2\sin\omega_2$ respectively.\\
The system is solved in a reduced six-parameter space
($P_1,e_1,T_{01},P_2,e_2,T_{02}$) 
using the technique of separation of variables. Upon convergence, the covariance matrix 
is computed for the complete set of 11 parameters using the non-linearised model:
\begin{equation}
\begin{split}
    \mathrm{RV}(t) = \gamma~+~K_1~\left[\cos (v_1(t) + \omega_1) + e_1\cos\omega_1\right]\\+~K_2~\left[\cos (v_2(t) + \omega_2) + e_2\cos\omega_2\right]
\end{split}
\label{eq:cu4nss_spectro_NONLINEARIZED_RV_SB1SB1}
\end{equation}
\subsection{\texttt{SB1TrendSB1} solutions}
\label{ssec:cu4nss_spectro_sb1trendsb1}
True to its designation, this model combines the SB1 solution with a trend component, 
which may function as either the primary or secondary solution.\\
The system is solved using the technique of separation of variables in a reduced 
three-parameter space ($P, e, T_0$). Upon convergence, the covariance matrix 
of the full set of six orbital and trend-degree parameters is calculated 
using the non-linearised model:
\begin{equation}
    \mathrm{RV}(t) = \gamma + K \left[\cos (v(t) + \omega) + e\cos\omega\right] + \sum_{i = 1}^d{a_i t^i}
\label{eq:cu4nss_spectro_NONLINEARIZED_RV_SB1TrendSB1}
\end{equation}
$d$ being the degree of the trend function, and $t$ the 
time relative to the reference epoch.
\subsection{\texttt{SB1ScanAngleK$_{1,12}$} solutions}
\label{ssec:cu4nss_spectro_sb1scanangle}
Depending on the \texttt{ScanAngleK$_{1,12}$} solution, 
the composite model adopts one of the following forms:
\begin{equation}
\begin{split}
    \mathrm{RV}(t) = \gamma &+ K \left[\cos (v(t) + \omega) + e\cos\omega\right] \\
    &+ a ~ \cos(\psi) + b ~ \sin(\psi)
\end{split}
\label{eq:cu4nss_spectro_NONLINEARIZED_RV_SB1ScanAngleK1}
\end{equation}
or
\begin{equation}
\begin{split}
    \mathrm{RV}(t) = \gamma~&+~K~\left[\cos (v(t) + \omega) + e\cos\omega\right] \\
    &+~a_1 ~ \cos(\psi) + b_1 ~ \sin(\psi) \\
    &+~a_2 ~ \cos(2\psi)~+~b_2 ~ \sin(2\psi) \,\,\, .
\end{split}
\label{eq:cu4nss_spectro_NONLINEARIZED_RV_SB1ScanAngleK12}
\end{equation}
Both models are minimised over the three-dimensional 
parameter space {$P, e, T_0$}.
\subsection{\texttt{TrendSB1ScanAngleK$_{1,12}$} solutions}
\label{ssec:cu4nss_spectro_trendsb1scanangle}
Similarly to \equref{ssec:cu4nss_spectro_sb1scanangle}, the strictly linear model 
takes one of the following forms:
\begin{equation}
    \mathrm{RV}(t) = \sum_{i = 0}^d{c_i t^i} + a ~ \cos(\psi) + b ~ \sin(\psi)
\label{eq:cu4nss_spectro_RV_TrendSB1ScanAngleK1}
\end{equation}
or
\begin{equation}
\begin{split}
    \mathrm{RV}(t) = \sum_{i = 0}^d{c_i t^i} &+ a_1 ~ \cos(\psi) + b_1 ~ \sin(\psi) \\
    &+ a_2 ~ \cos(2\psi) + b_2 ~ \sin(2\psi) \,\,\, .
\end{split}
\label{eq:cu4nss_spectro_RV_TrendSB1ScanAngleK12}
\end{equation}
\subsection{\texttt{PulsationSB1}, \texttt{PulsationTrendSB1} 
and \texttt{PulsationScanAngleK$_{1,12}$} solutions}
\label{ssec:cu4nss_spectro_pulsationcomposite}
Because the \texttt{Pulsation} component is represented by a standard 
Keplerian model, the \texttt{PulsationSB1}, 
\texttt{PulsationTrendSB1}, and \texttt{PulsationScanAngleK$_{1,12}$} 
models are structurally equivalent to \texttt{SB1SB1}
(\secref{ssec:cu4nss_spectro_sb1sb1}), 
\texttt{SB1TrendSB1} (\secref{ssec:cu4nss_spectro_sb1trendsb1}), and 
\texttt{SB1ScanAngleK$_{1,12}$} 
(\secref{ssec:cu4nss_spectro_sb1scanangle}), respectively. 
The sole distinction is that the first period, $P_1$, represents the 
pulsation period and is held fixed throughout 
the minimisation process. \\
Furthermore, the \texttt{PulsationTrendSB1} 
and \texttt{Pulsation\-ScanAngleK$_{1,12}$} 
models reduce to a strictly linear form when 
the \texttt{Pulsation} model is circularised.
\section{Processing steps}
\label{sec:cu4nss_spectroSB1_processing}
\subsection{Processing workflows}
\label{ssec:cu4nss_spectroSB1_processing_workflows}
\begin{figure}
    \begin{center}
    \includegraphics[width=0.47\textwidth]{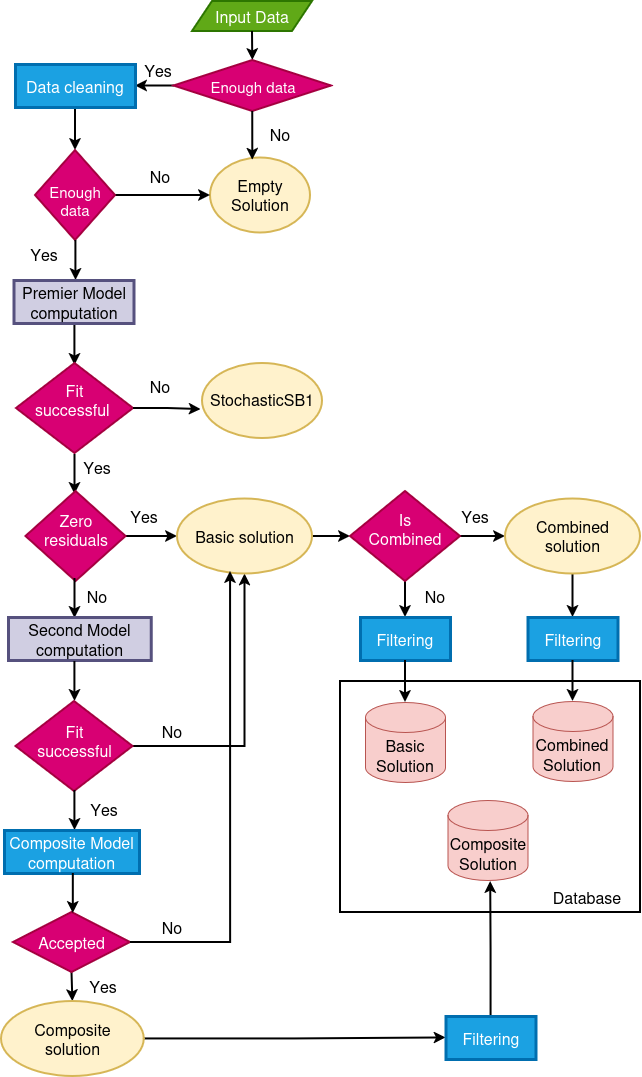}   
    \caption[Simplified flowchart for single-lined spectroscopic-binary processing]{\label{fig:cu4nss_du434_single_lined_flow}Simplified single-lined flowchart. 
    The premier (first) and second model workflows, represented by purple rectangles, 
    are detailed in Figs.\,\ref{fig:cu4nss_du434_single_lined_flow_primary} and \ref{fig:cu4nss_du434_single_lined_flow_secondary} respectively. }
    \end{center}
\end{figure}

\begin{figure}
    \begin{center}
    \includegraphics[width=0.45\textwidth]{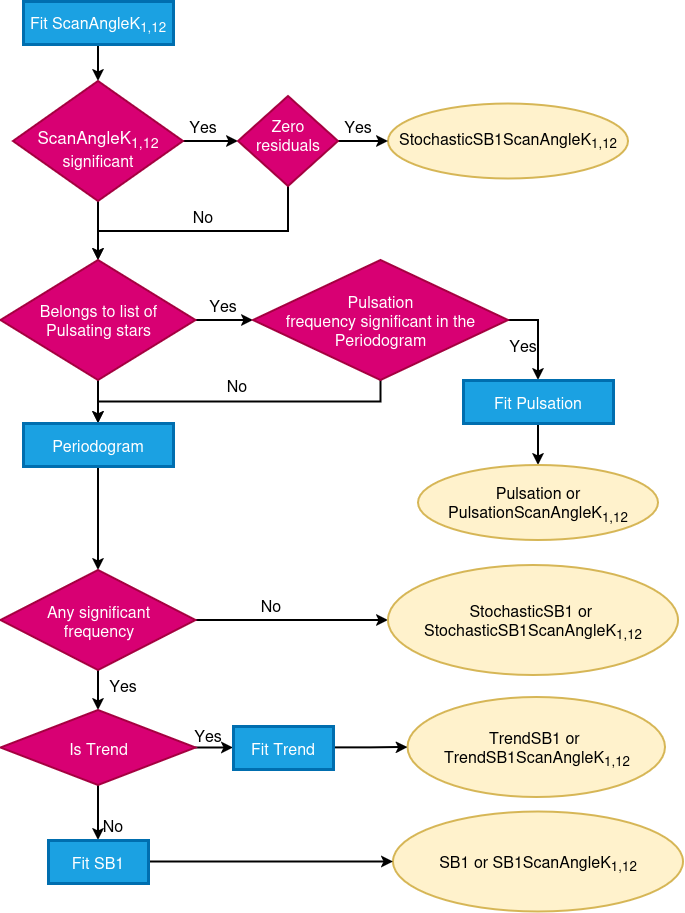}   
     \caption[Flowchart for the first solution in single-lined spectroscopic-binary processing]{\label{fig:cu4nss_du434_single_lined_flow_primary}The first solution flowchart.}
    \end{center}
\end{figure}

\begin{figure}
    \begin{center}
    \includegraphics[width=0.40\textwidth]{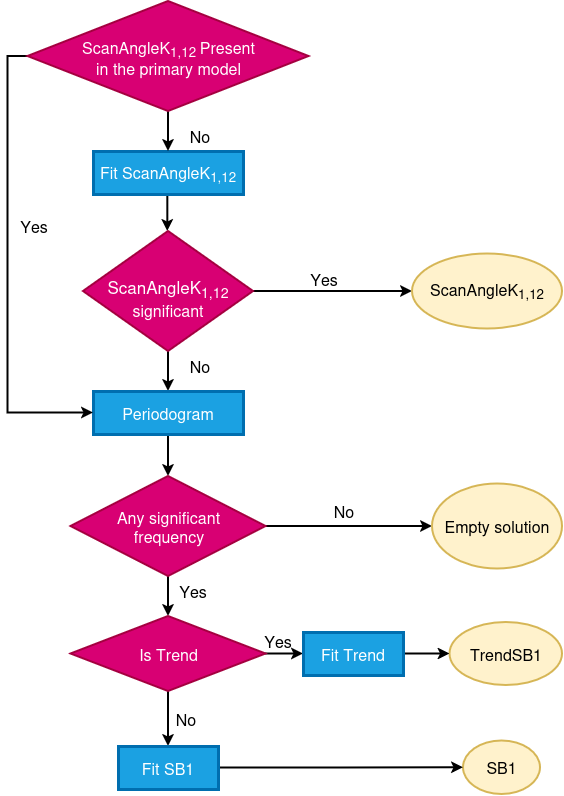}   
    \caption[Flowchart for the second solution in single-lined spectroscopic-binary processing]{\label{fig:cu4nss_du434_single_lined_flow_secondary}The second solution flowchart.}
    \end{center}
\end{figure}

\figref{fig:cu4nss_du434_single_lined_flow}
outlines the methodological flowchart for 
the single-lined channel\footnote{Flowcharts created with https://app.diagrams.net/}, which comprises three distinct stages: 
(i) the basic (premier) model fitting, 
as illustrated in
\figref{fig:cu4nss_du434_single_lined_flow_primary}; 
(ii) the secondary basic model fitting applied to the 
residuals (where applicable), 
as depicted in 
\figref{fig:cu4nss_du434_single_lined_flow_secondary}; and 
(iii) the construction of the global composite model.
\subsection{Auxiliary quantities produced by the 
single-lined pipeline}
\label{ssec:cu4nss_spectroSB1_auxquantities}
Beyond the core solution parameters, and the usual quality 
indicators associated to the solution ({\tt{goodness\_of\_fit}}, {\tt{significance}},
{\tt{efficiency}}, see \citet{2025A&A...693A.124G}),
the single-lined pipeline generates several auxiliary quantities:
\begin{itemize}
    \item \fieldName{n_sucessive_empty_bins} and 
    \fieldName{n_edge_observations} associated with the 
    bimodal RV filtering described in
    \secref{ssec:cu4nss_spectroSB1_cleaning}.
    \item \fieldName{conf_spectro_period}, 
    \fieldName{n_significant_periods}, 
    \fieldName{high\-est_peaks_ratio} and 
    \texttt{bootstrap\_pro\-bability} pertain to the 
    periodogram computation (see \secref{ssec:periodogram}). 
    Specifically, they represent the confidence of the best period, 
    the number of significant periods, the height ratio of the 
    two highest peaks in the periodogram, and the bootstrap probability 
    (described in \secref{ssec:cu4nss_spectro_bootstrap}) respectively. 
    For \texttt{SB1SB1} and \texttt{SB1TrendSB1} solutions, 
    these quantities are structured as two-component arrays.
    \item \fieldName{largest_gap_in_phase} represents the maximum 
    phase gap evaluated relative to either the orbital or pulsation 
    period. For \texttt{TrendSB1} solutions, this period is 
    replaced by the total time baseline $\Delta T$. 
    In composite solutions, the quantity is computed using the 
    first period specified in the parameter array.
    \item \fieldName{f_statistics} denotes the confidence derived 
    from an $F$-test, evaluating the null-hypothesis of constant 
    RVs against the alternative hypothesis that 
    the data follow the fitted model.
    \item \fieldName{mass_function} denotes the lower mass limit 
    of the hidden companion. It is also calculated for 
    \texttt{TrendSB1} solutions assuming zero eccentricity and 
    a period of $\Delta T$, while appearing as a two-component 
    array in \texttt{SB1SB1} and \texttt{SB1TrendSB1} solutions.
\end{itemize}
\subsection{Covariance matrix rescaling}
\label{ssec:cu4nss_spectroSB1_rescalingCov}
Each computed covariance matrix is rescaled to a zero \texttt{goodness\_of\_fit} 
(GoF) \citep[see Equation~2 in][]{2023A&A...674A...9H}. 
Although standard, this adjustment can inadvertently inflate 
the solution's \texttt{significance} when the initial GoF 
is negative. Nevertheless, users can recover the original 
significance using the \texttt{goodness\_of\_fit} value and the degrees of freedom, 
which are derived from \fieldName{rv_n_good_obs_primary} and 
the number of solution parameters.

Note that for \texttt{PulsationSB1} and \texttt{SB1SB1} models, 
the \texttt{significance} specifically corresponds to the secondary orbit.
\subsection{Combination}
\label{ssec:combination}
As we did in DR3
\citep[see Sect.\,7.2 of ][]{2025A&A...693A.124G}, all the solutions 
going out of the NSS spectroscopic pipeline (NSS-SB1) are 
delivered to the combiner
{\bf{(including the {\tt{StochasticSB1}} ones}}.
Indeed, single-lined processing solutions may be integrated 
with astrometric or photometric results. 
The combiner investigates the possibility to fit simultaneously
the spectroscopic solution along with the astrometric or the 
photometric solutions from the other NSS channels. 
The combination pipeline is described in \citet[][Section 11.4]{2026gdr4.reptE..11A}.
If the combination is successfully performed, the pure 
spectroscopic solution disappears from the list of the NSS-SB1 
solutions and the object enters the catalogue with
a combined solution. 
To fix ideas, an {\tt{SB1}} solution might be merged with an 
{\tt{Orbital}} or an {\tt{OrbitalPoorlyConstrained}} solution and 
then, if successful, enters the {\tt{AstroSpectroSB1}} class. 
A successful merge of an {\tt{SB1}} solution
and of an {\tt{EclipsingBinary}} one enters the 
{\tt{EclipsingSpectroSB1}} class.
The final tallies of the combined solutions concerned by the 
NSS-SB1 pipeline are given in \tabref{table:countscomb}, 
which also details all the possibilities.
\subsection{Post-processing filtering}
\label{ssec:cu4nss_spectroSB1_filtering}
Solutions that are not combined are then further processed
in a post-processing procedure. They undergo a series of rigorous 
filtering procedures to eliminate spurious entries.
The post-processing filters of the various 
single-lined pipeline solutions are listed in 
\tabref{table:cu4nss_du434_sb1_filter_list}.
The final filter in the list addresses the use of 
outdated CU6 data by removing sources with fewer than 
12 valid measurements in the final CU6 dataset. 
Consequently, certain solutions -- including combined models -- 
may still contain invalid RVs when evaluated 
against the latest CU6 standards.
\tabref{table:cu4nss_du434_sb1_filter} details the sequence
of the applied filters as a function of the class of the solution.
The tallies of the uncombined solutions as a function of the class are
given in \tabref{table:countssolutions}
\section{Quality assessment and verification}
\label{sec:cu4nss_spectroSB1_quality_ver}
\subsection{Verification of \texttt{SB1} solutions}
\label{ssec:cu4nss_spectroSB1_qa_verification_sb1}
The complete \texttt{SB1} sample comprises 
\num{350915} uncombined \texttt{SB1} systems, 
\num{232881} combined into \texttt{AstroSpectroSB1}, 
\num{5749} combined into \texttt{EclipsingSpectroSB1}, 
\num{5654} uncombined \texttt{SB1ScanAngleK$_{1,12}$}, 
and \num{5560} \texttt{SB1ScanAngleK$_{1,12}$} 
combined into \texttt{AstroSpectroSB1}. 
In this section, we examine several of their properties, 
focusing specifically on the solutions obtained 
\textbf{prior} to combination. It is worth noticing
that the combined solutions have been selected on the basis
of a different filtering than the uncombined pure {\tt{SB1}}
solutions; this could explain some different behaviour
as unveiled in the following.

\begin{figure}
    \begin{center}
    \includegraphics[width=\hsize]{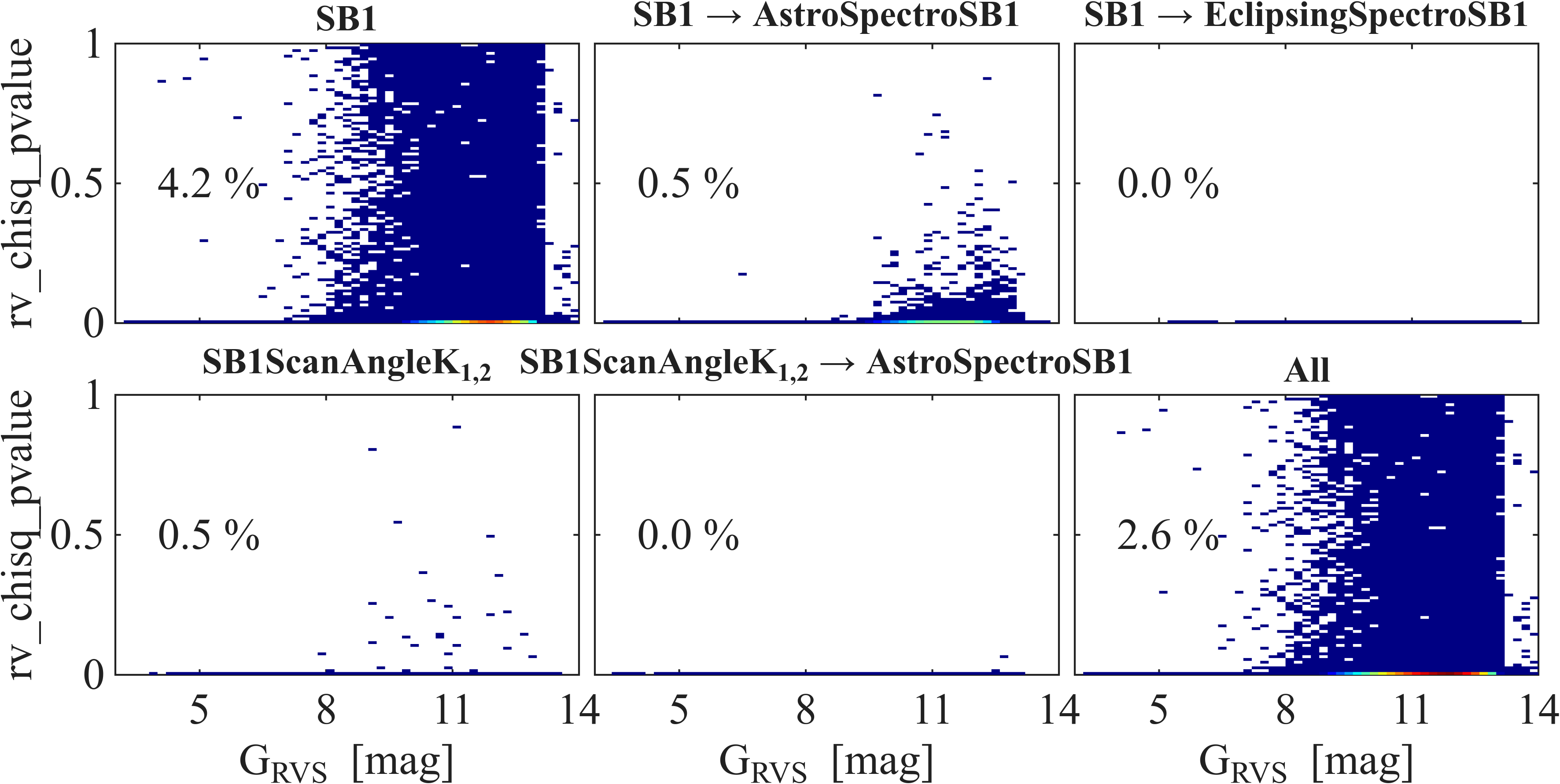}   
    \caption[The Grvs distribution across different \texttt{SB1} solution subclasses]{\label{fig:cu4nss_RvConstancyProbability_Grvs}Distribution of $\texttt{rv\_chisq\_pvalue}$ as a function of $G_{\mathrm{RVS}}$ magnitude across different $\mathrm{SB1}$ solution subclasses. The full set of solutions is shown in the bottom right panel. In each panel, the annotated fraction represents the proportion of solutions exceeding our DR3 processing threshold of $\texttt{rv\_chisq\_pvalue} < 0.01$. }
    \end{center}
\end{figure}

\begin{figure}
    \begin{center}
    \includegraphics[width=\hsize]{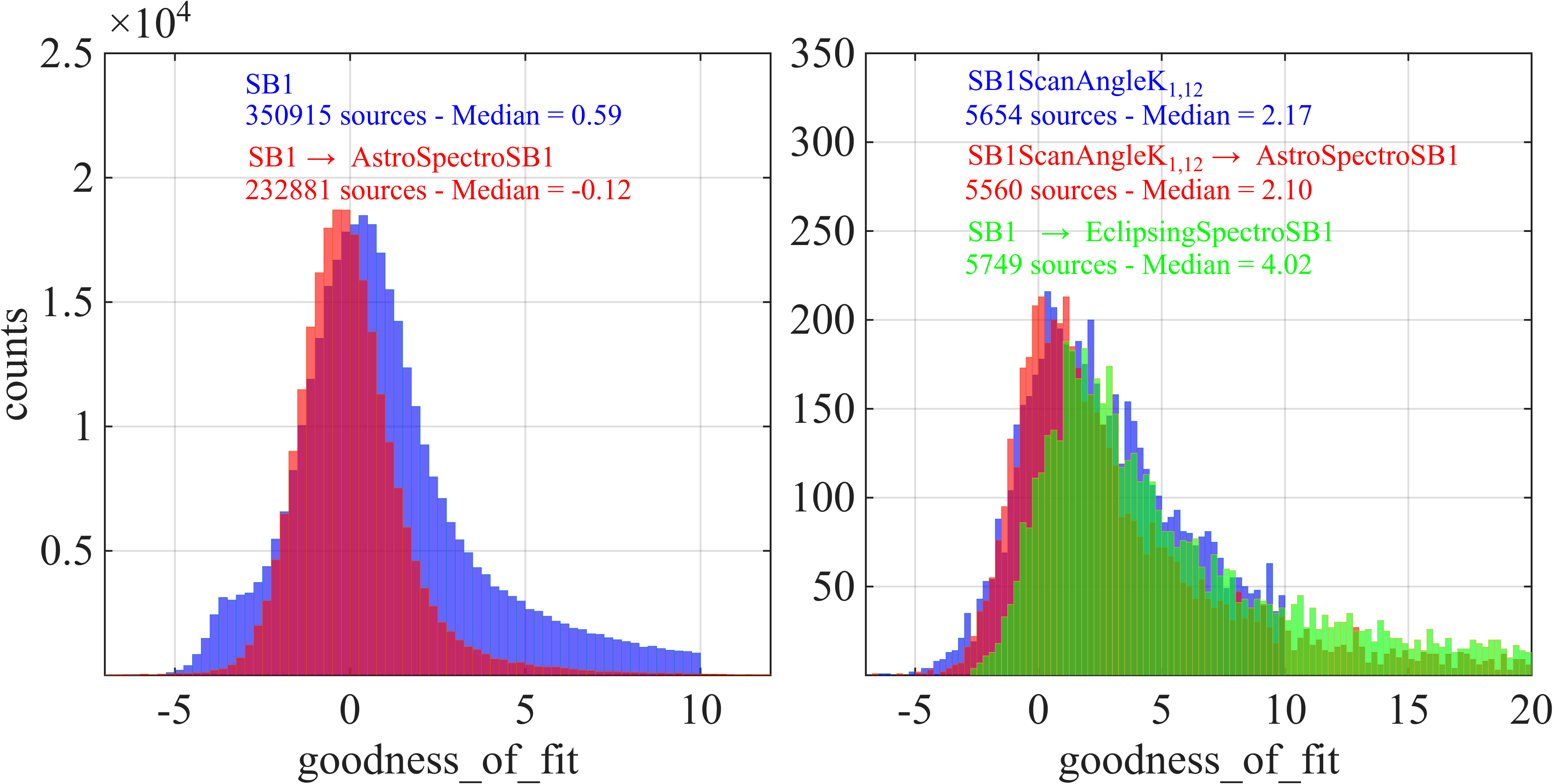}   
    \caption[The \texttt{goodness\_of\_fit} distribution across different \texttt{SB1} solution subclasses]{\label{fig:cu4nss_du434_sb1_f2}The \texttt{goodness\_of\_fit} distribution across different \texttt{SB1} solution subclasses. The discontinuity at \texttt{goodness\_of\_fit} arises from filter 4 detailed in \tabref{table:cu4nss_du434_sb1_filter}. Among all subclasses, the \texttt{SB1} combined into \texttt{EclipsingSpectroSB1} exhibit the highest distribution median.}
    \end{center}
\end{figure}

\begin{figure}
    \begin{center}
    \includegraphics[width=\hsize]{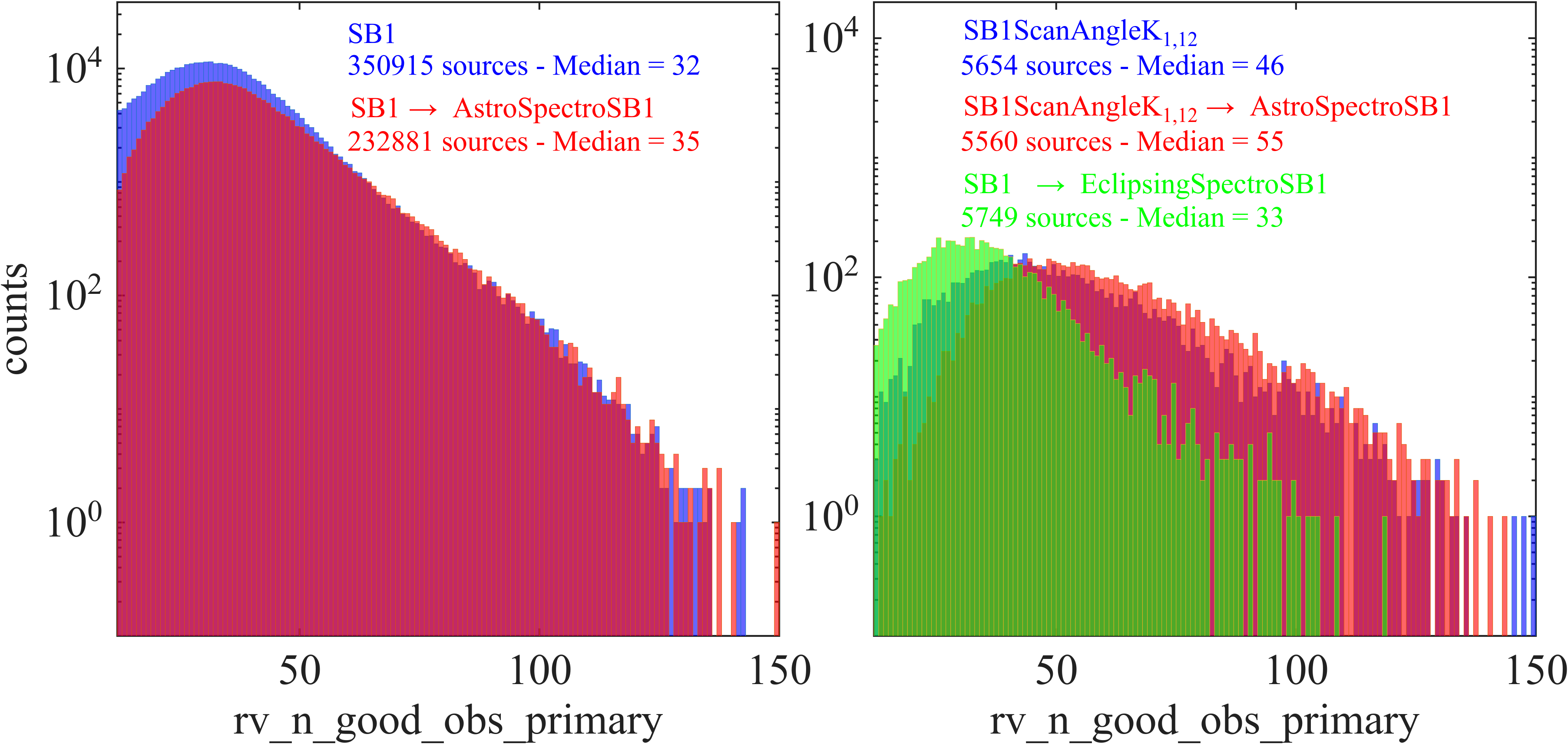}   
    \caption[The \texttt{rv\_n\_good\_obs\_primary} distribution across different \texttt{SB1} solution subclasses]{\label{fig:cu4nss_du434_sb1_n}The \texttt{rv\_n\_good\_obs\_primary} distribution across different \texttt{SB1} solution subclasses. The solutions with scan angle effect (right panel) exhibit larger \texttt{rv\_n\_good\_obs\_primary}.}
    \end{center}
\end{figure}

\begin{figure}
    \begin{center}
    \includegraphics[width=\hsize]{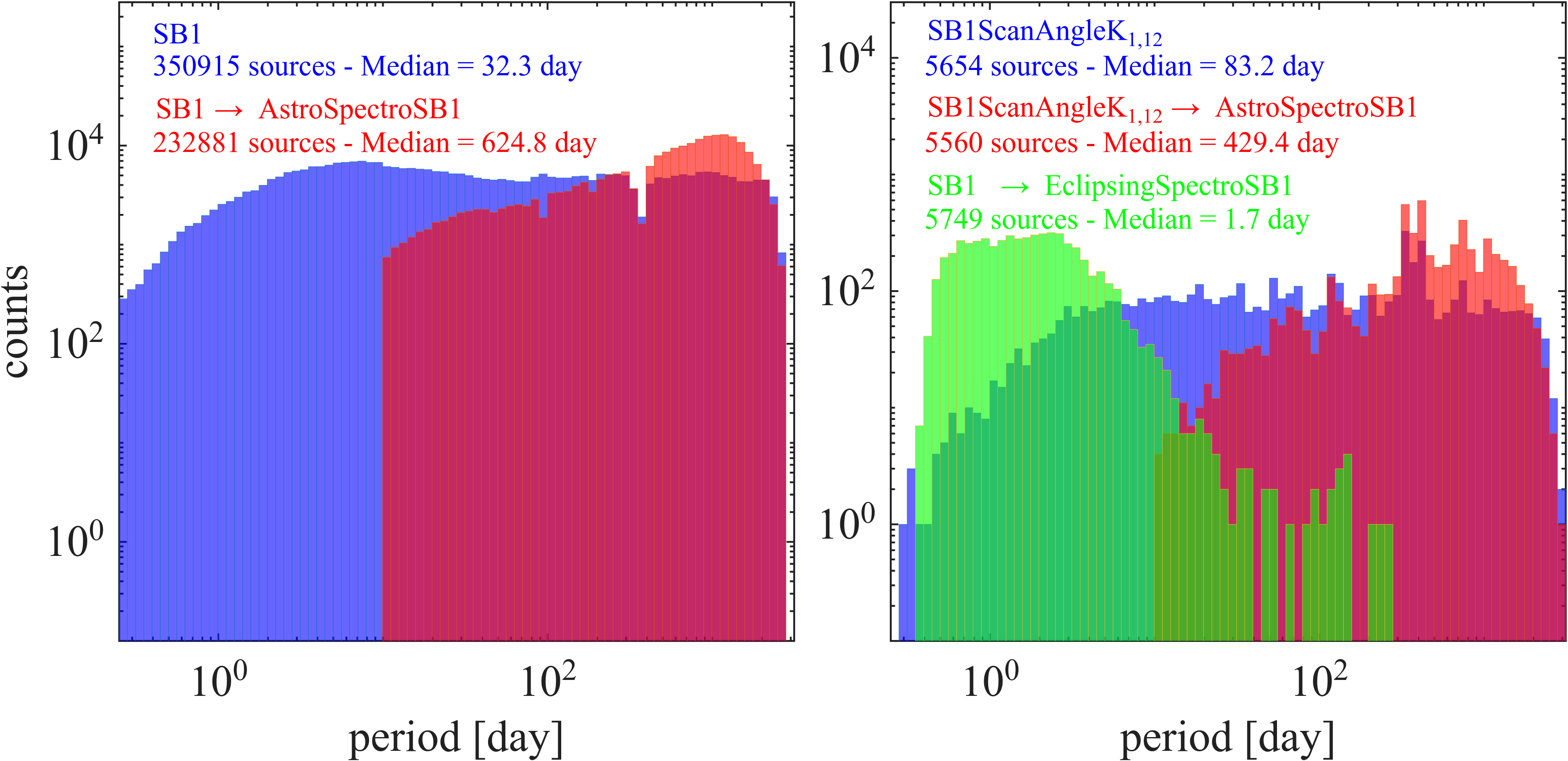}   
    \caption[Period distribution across the various \texttt{SB1} solution subclasses]{\label{fig:cu4nss_du434_sb1_period}Period distribution across the various \texttt{SB1} solution subclasses. As anticipated, solutions combined into \texttt{AstroSpectroSB1} exhibit the longest periods, whereas those combined into \texttt{EclipsingSpectroSB1} show the shortest.}
    \end{center}
\end{figure}

\begin{figure}
    \begin{center}
    \includegraphics[width=\hsize]{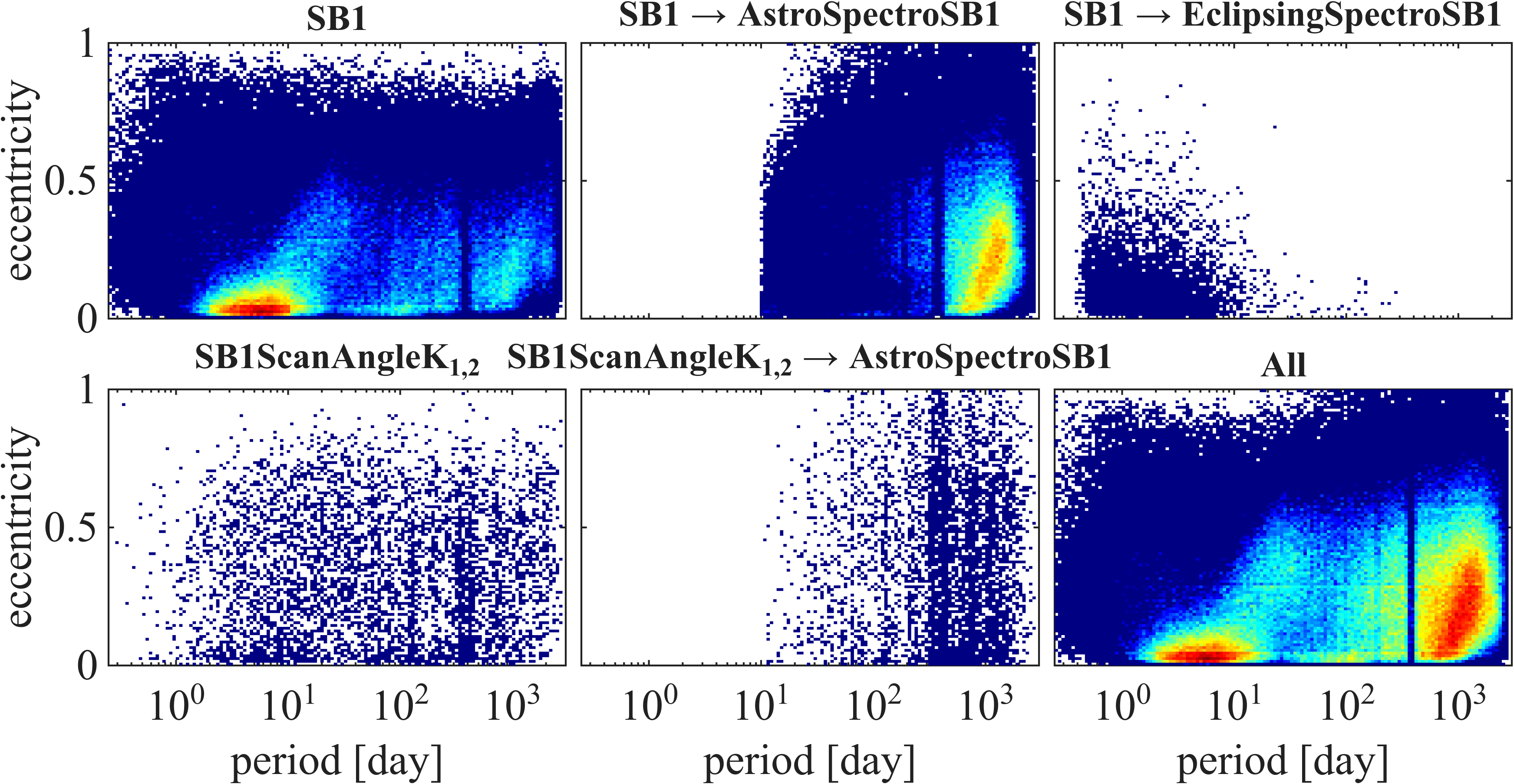}   
    \caption[$e$-$\log P$ diagram for the various \texttt{SB1} solution subclasses]{\label{fig:cu4nss_du434_sb1_period_e}$e$-$\log P$ diagram for the various \texttt{SB1} solution subclasses. The panels for uncombined \texttt{SB1} and \texttt{SB1} combined into \texttt{AstroSpectroSB1} exhibit a deficit of solutions at the 1-year period, whereas solutions incorporating the scan angle effect display an excess of solutions around the 1-year mark.}
    \end{center}
\end{figure}

\figref{fig:cu4nss_RvConstancyProbability_Grvs} shows the distribution 
of $\texttt{rv\_chisq\_pvalue}$ versus $G_{\mathrm{RVS}}$. 
4.2\% of \texttt{SB1} solutions lie above the DR3 $\texttt{rv\_chisq\_pvalue}$ 
threshold of 0.01. This fraction decreases to 0.5\%
in \texttt{AstroSpectroSB1} and 0\% in \texttt{Eclip\-singSpectroSB1}.
\figref{fig:cu4nss_du434_sb1_f2} illustrates the 
\texttt{goodness\_of\_fit} distribution across various solution 
subclasses, with the \texttt{SB1} combined into 
\texttt{Eclip- singSpectroSB1} exhibiting the highest 
median value.
\figref{fig:cu4nss_du434_sb1_n} shows the distribution 
of \texttt{rv\_n\_good\_obs\_primary}. 
Solutions incorporating the scan angle effect (right panel) 
exhibit systematically larger values for
\texttt{rv\_n\_good\_obs\_primary}. 
\figref{fig:cu4nss_du434_sb1_period} shows the period 
distribution across the different \texttt{SB1} solution 
subclasses. As expected, solutions combined into
\texttt{AstroSpectroSB1} exhibit the longest periods, 
whereas those combined into \texttt{EclipsingSpectroSB1} 
display the shortest.
The $e$-$\log P$ diagram for different \texttt{SB1} 
solution subclasses is shown in
\figref{fig:cu4nss_du434_sb1_period_e}. 
While uncombined \texttt{SB1} and \texttt{AstroSpectroSB1} 
solutions reveal a gap at a 1-year period, solutions 
accounting for the scan angle effect show an excess of 
systems around the same interval.

\begin{figure}
    \begin{center}
    \includegraphics[width=\hsize]{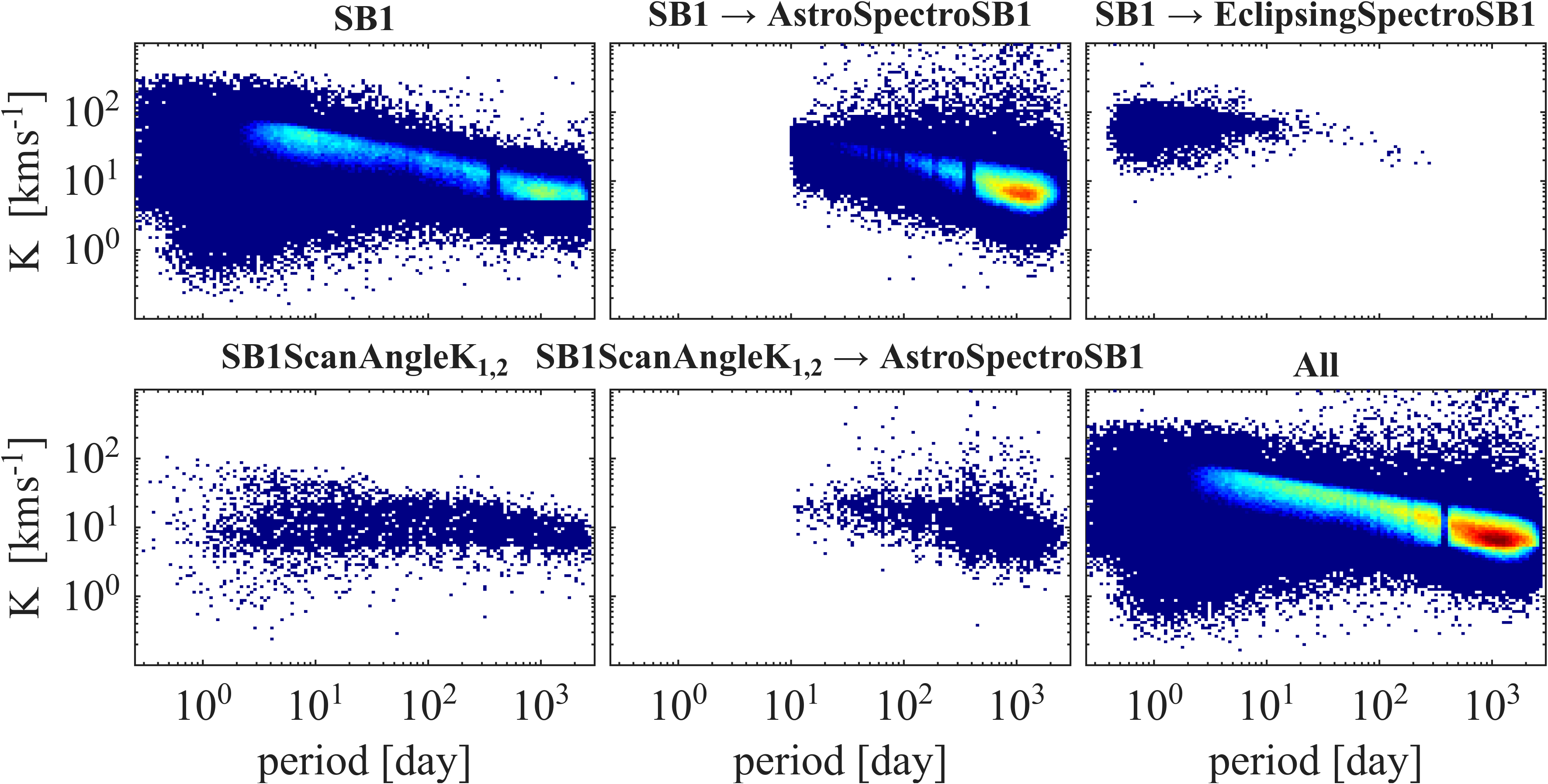}   
    \caption[$K$-$\log P$ diagram for the various \texttt{SB1} solution subclasses]{\label{fig:cu4nss_du434_sb1_period_K}$K$-$\log P$ diagram for the various \texttt{SB1} solution subclasses. The discontinuity at $K = 5~\mathrm{km~s^{-1}}$ for uncombined \texttt{SB1} systems arises from filter 23 detailed in \tabref{table:cu4nss_du434_sb1_filter}. A significant number of spurious solutions persist at short periods and small amplitudes.}
    \end{center}
\end{figure}

\begin{figure}
    \begin{center}
    \includegraphics[width=\hsize]{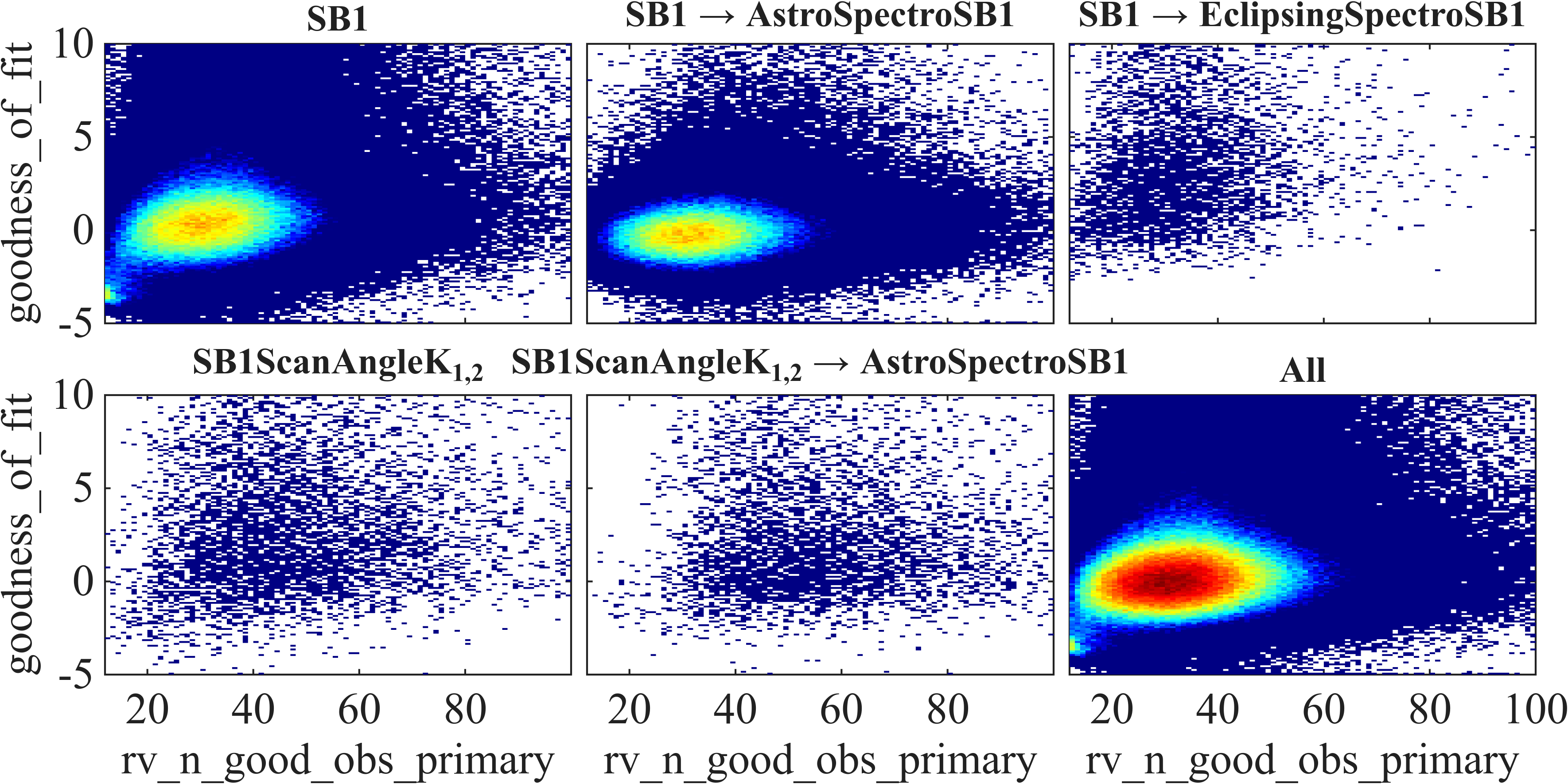}   
    \caption[Distribution of \texttt{goodness\_of\_fit} as a function of \texttt{rv\_n\_good\_obs\_primary} for \texttt{SB1} solution subclasses]{\label{fig:cu4nss_du434_sb1_f2_n} Distribution of \texttt{goodness\_of\_fit} as a function of \texttt{rv\_n\_good\_obs\_primary} (denoted as $N$). Overfitted solutions are clearly visible at low values of $N$ in the non-combined \texttt{SB1} despite the application of filter 11 (see \tabref{table:cu4nss_du434_sb1_filter}).}
    \end{center}
\end{figure}

\begin{figure}
    \begin{center}
    \includegraphics[width=\hsize]{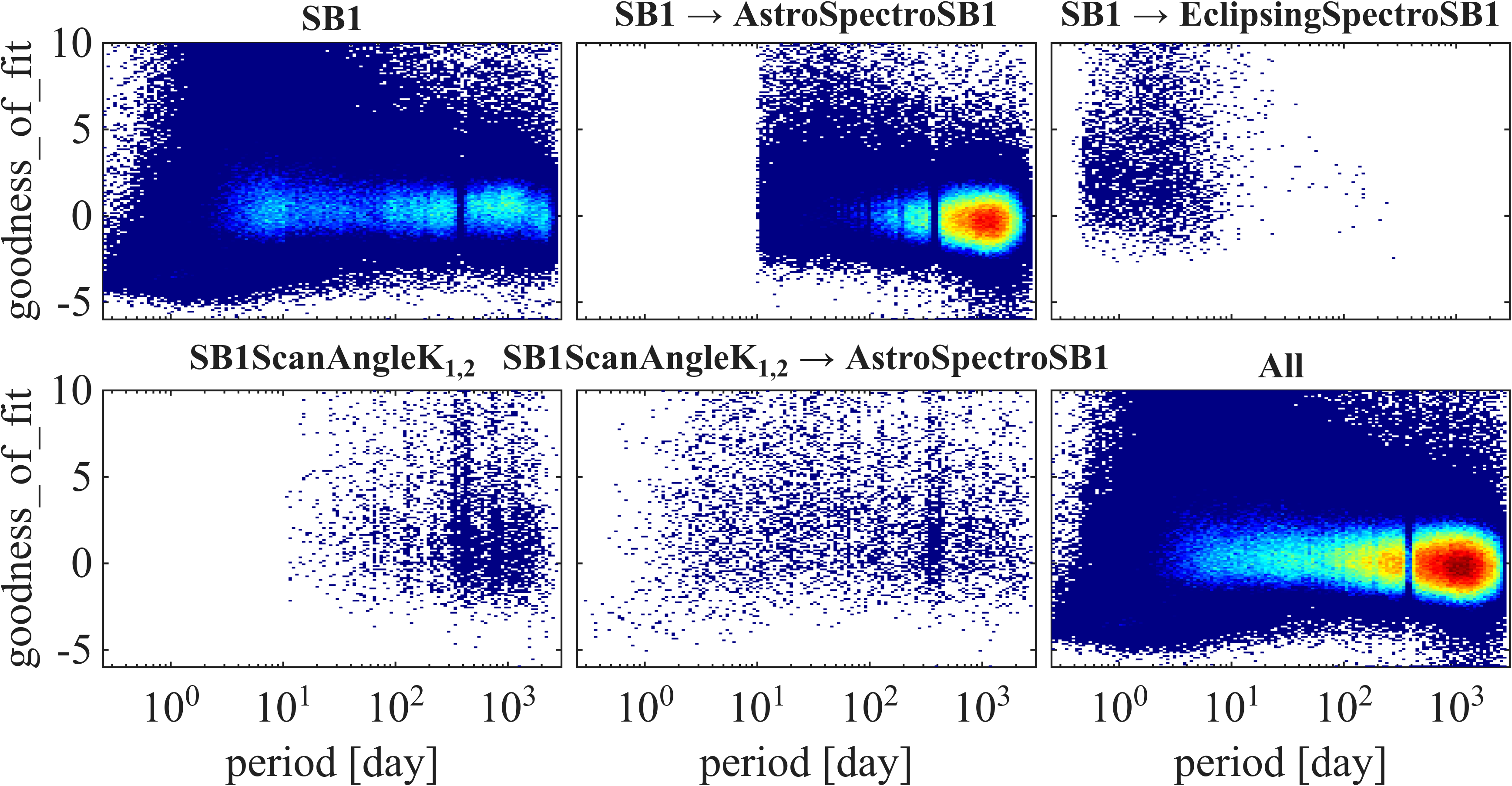}   
    \caption[Distribution of \texttt{goodness\_of\_fit} as a function of  period for \texttt{SB1} solutions]{\label{fig:cu4nss_du434_sb1_f2_period} Distribution of \texttt{goodness\_of\_fit} as a function of the period. Overfitted solutions are clearly visible at short periods in the non-combined \texttt{SB1} despite the application of filter 11 (see  \tabref{table:cu4nss_du434_sb1_filter}).}
    \end{center}
\end{figure}

\begin{figure}
    \begin{center}
    \includegraphics[width=\hsize]{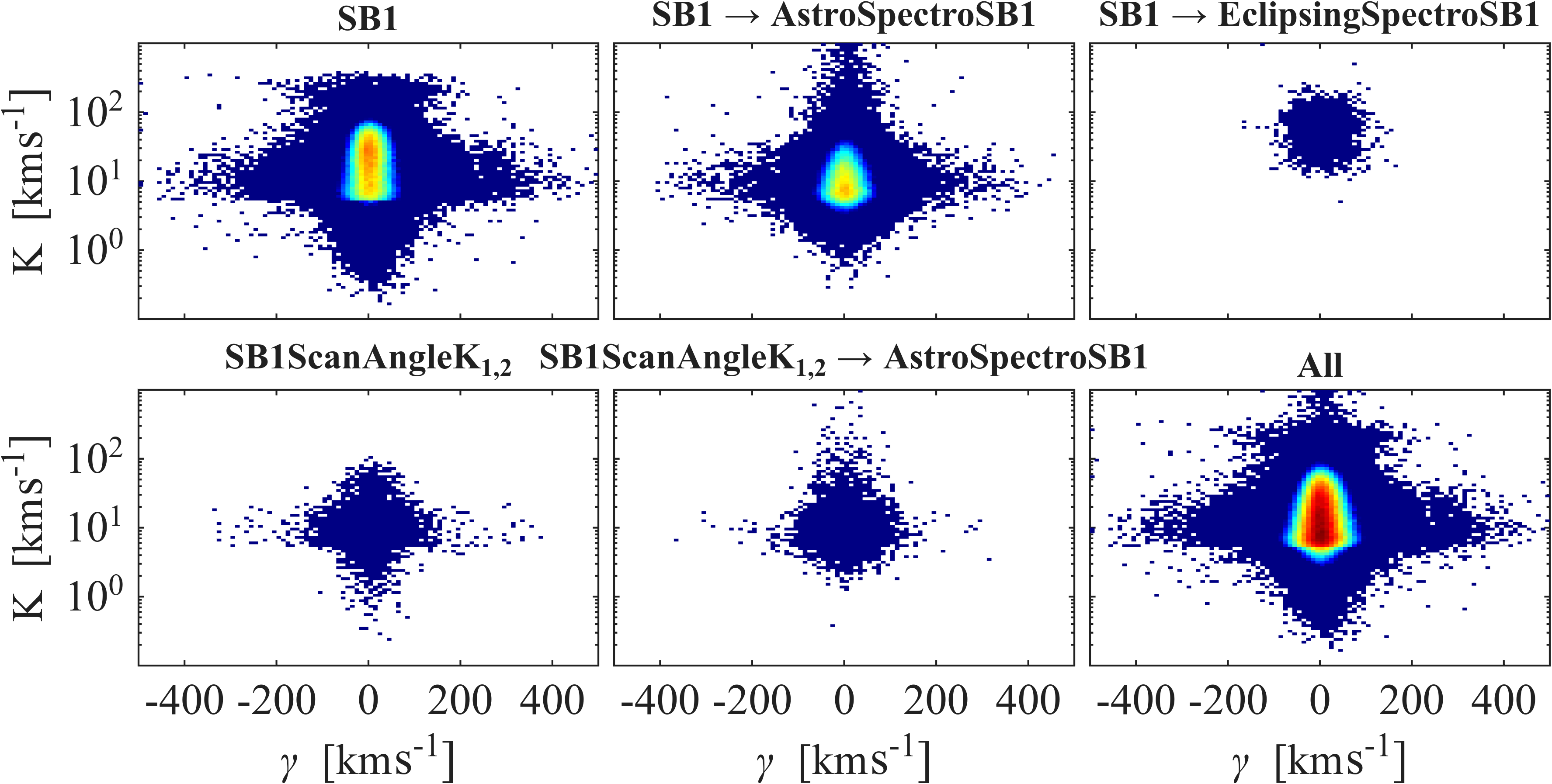}   
    \caption[Distribution of the velocity semi-amplitude $K$ as a function of $\gamma$ for \protect\texttt{SB1} solutions]{\label{fig:cu4nss_du434_sb1_gamma_K} Distribution of the velocity semi-amplitude $K$ as a function of $\gamma$. The overall behaviour aligns with expectations, except for the discontinuity at $K = 5~\mathrm{km~s^{-1}}$ in uncombined \texttt{SB1} systems, which arises from filter 23 detailed in  \tabref{table:cu4nss_du434_sb1_filter}.}
    \end{center}
\end{figure}

\begin{figure}
    \begin{center}
    \includegraphics[width=\hsize]{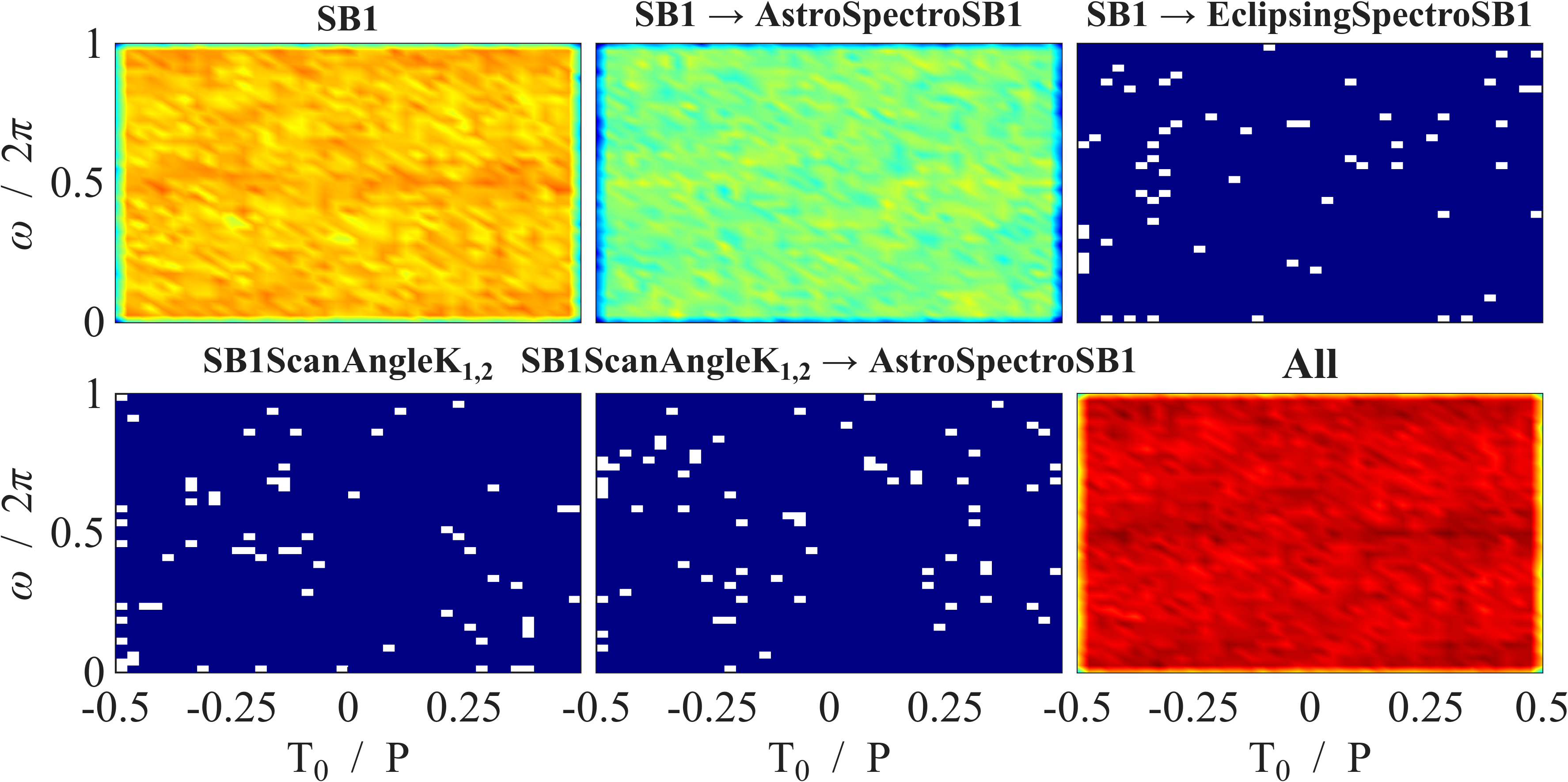}   
    \caption[Distribution of the argument of periastron $\omega$ vs $T_0$ for  \protect\texttt{SB1} solutions]{ Distribution of the argument of periastron $\omega$ as a function of the time of periastron passage $T_0$ normalised by the orbital period. The overall uniform distribution aligns with expectations.}\label{fig:cu4nss_du434_sb1_omega_T0}
    \end{center}
\end{figure}

The $K$-$\log P$ diagram for different \texttt{SB1} solution
subclasses is displayed in \figref{fig:cu4nss_du434_sb1_period_K}.
Numerous spurious solutions remain evident at short orbital 
periods and small velocity amplitudes.
\figref{fig:cu4nss_du434_sb1_f2_n} demonstrates that despite 
the application of filter 8 
(see \tabref{table:cu4nss_du434_sb1_filter}), 
numerous overfitted solutions persist at low values 
of \texttt{rv\_n\_good\_obs\_primary}. 
As illustrated in \figref{fig:cu4nss_du434_sb1_f2_period}, 
these spurious solutions predominantly manifest at short 
periods. These solutions are responsible for the shoulder
visible at very negative $\tt{goodness\_of\_fit}$ for the uncombined {\tt{SB1}}
(see \figref{fig:cu4nss_du434_sb1_f2}).
\figref{fig:cu4nss_du434_sb1_gamma_K} and 
\figref{fig:cu4nss_du434_sb1_omega_T0} present the 
distribution of the semi-amplitude $K$ as a function 
of the systemic velocity $\gamma$, and the argument of 
periastron $\omega$ versus the time of periastron 
passage $T_0$ normalised by the orbital period, respectively. 
Both distributions align with expectations.

\begin{figure}
    \begin{center}
    \includegraphics[width=\hsize]{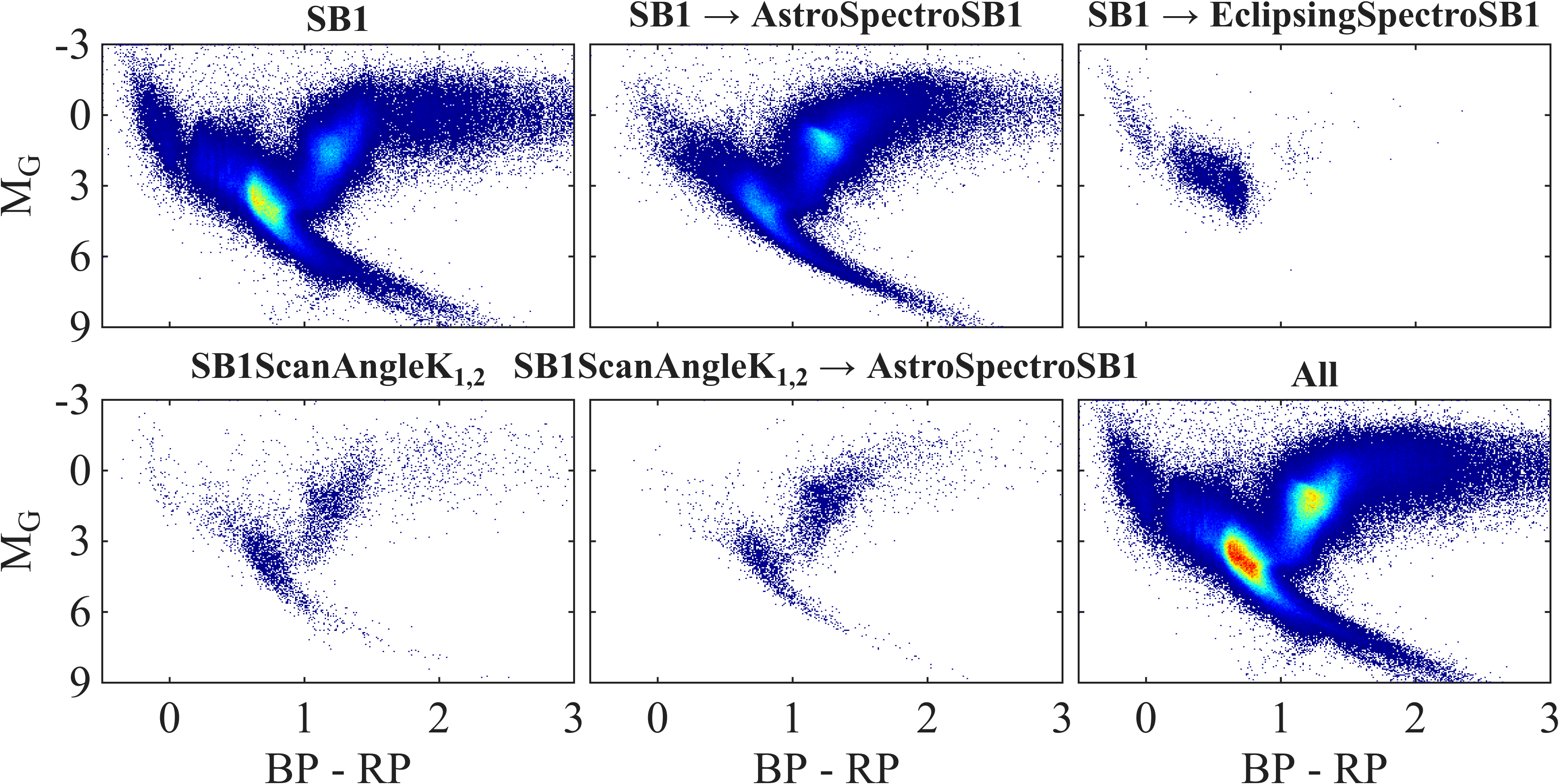}   
    \caption[Colour-magnitude diagram for the various \protect\texttt{SB1} solution subclasses]{\label{fig:cu4nss_du434_sb1_color_mag} Colour-magnitude diagram for the various \texttt{SB1} solution subclasses. The absence of giant stars among the uncombined \texttt{SB1} may be attributable to filter 14 detailed in \tabref{table:cu4nss_du434_sb1_filter}. Furthermore, the \texttt{SB1} systems combined into \texttt{EclipsingSpectroSB1} consist of hot, luminous stars—a trend explained by the fact that eclipses are more readily detected in stars with larger physical radii. For details regarding the $\mathrm{BP-RP}$ colour correction and the derivation of the absolute magnitude $M_{G}$, we direct the reader to the online documentation
    \citep[][Sect. 11.9.2]{2026gdr4.reptE..11A}.}
    \end{center}
\end{figure}

\begin{figure}
    \begin{center}
    \includegraphics[width=\hsize]{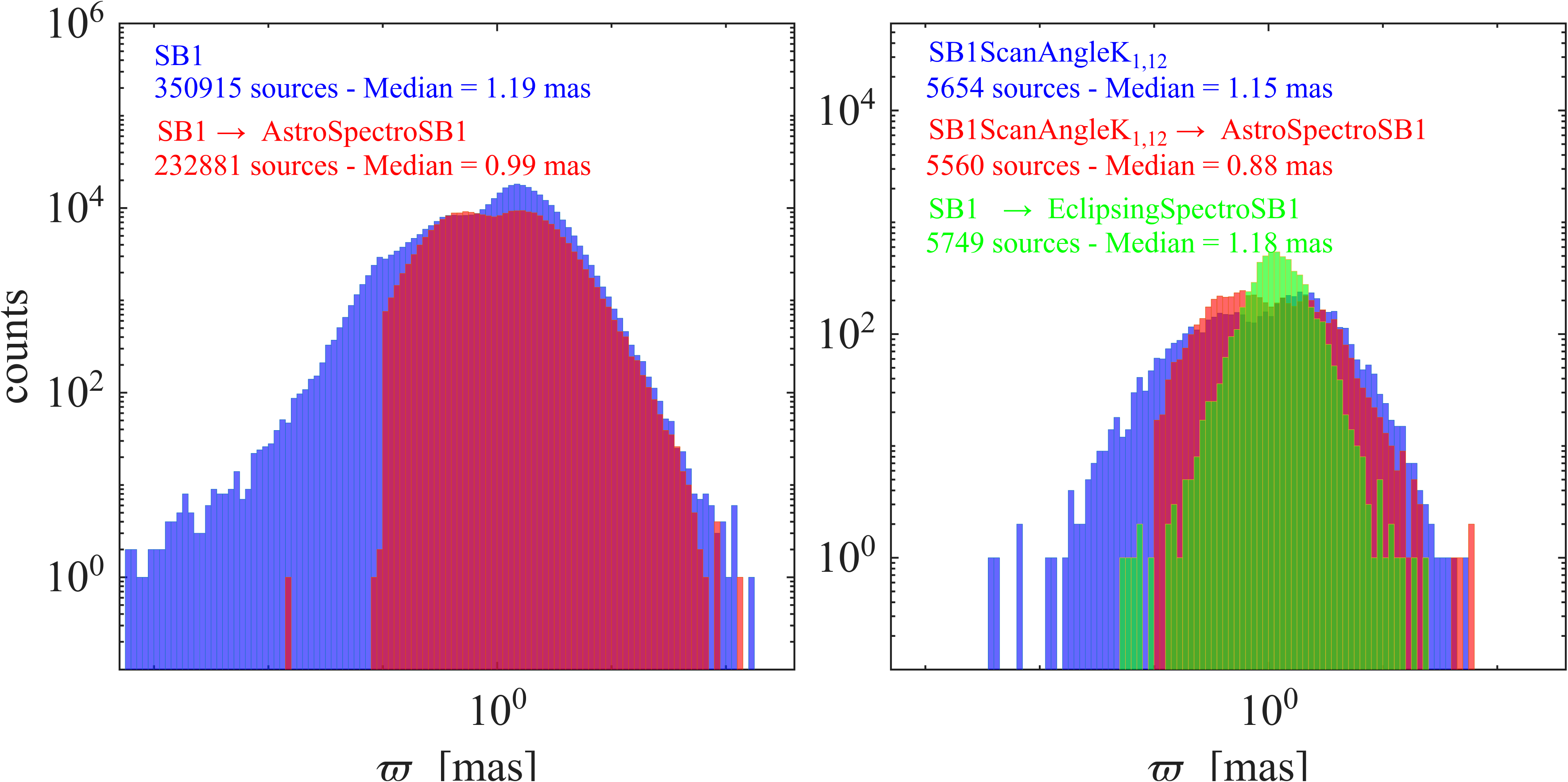}   
    \caption[Parallax distribution for the various \texttt{SB1} solution subclasses]{\label{fig:cu4nss_du434_sb1_varpi}Parallax distribution for the various \texttt{SB1} solution subclasses. The uncombined \texttt{SB1} systems extend to very large distances (corresponding to small parallaxes). Negative parallaxes arising from extremely distant sources lie beyond the plotting limits of the x-axis.}
    \end{center}
\end{figure}

The colour-magnitude diagram across different \texttt{SB1} 
solution subclasses is illustrated in
\figref{fig:cu4nss_du434_sb1_color_mag}. While filter 
23
(\tabref{table:cu4nss_du434_sb1_filter}) likely accounts 
for the lack of giant stars in uncombined \texttt{SB1}, 
those integrated into \texttt{EclipsingSpec\-troSB1} occupy 
the hot and luminous regime—a consequence of eclipses 
being easier to detect in larger stars.
\figref{fig:cu4nss_du434_sb1_varpi} illustrates the 
parallax distribution for the various 
\texttt{SB1} solution subclasses. 
The uncombined \texttt{SB1} systems extend to very 
large distances (corresponding to small parallaxes).


\subsection{Verification of \texttt{TrendSB1} solutions}\label{sssec:cu4nss_spectroSB1_qa_verification_trendsb1}
The complete \texttt{TrendSB1} sample comprises \num{77586} uncombined \texttt{TrendSB1} systems, \num{19555} combined into \texttt{Astro\-Spec\-tro\-SB1}, \num{1217} uncombined \texttt{TrendSB1ScanAngleK$_{1,12}$}, and 481 \texttt{TrendSB1ScanAngleK$_{1,12}$} combined into \texttt{Astro\-Spec\-tro\-SB1}.

\begin{figure}
    \begin{center}
    \includegraphics[width=\hsize]{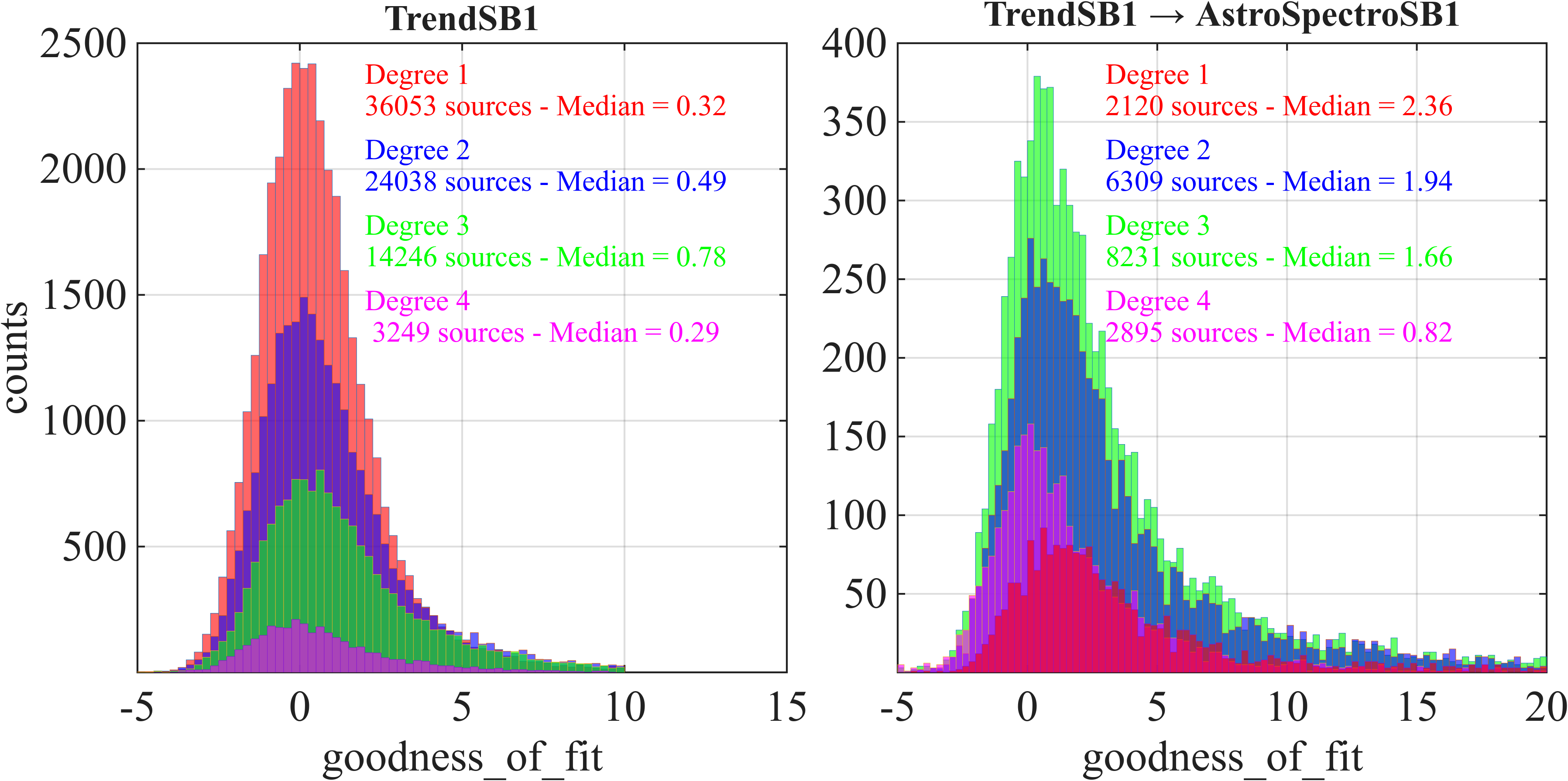}       
    \caption[$F_2$ distribution for the \protect\texttt{TrendSB1} solution subclasses]{\label{fig:cu4nss_du434_trendsb1_f2}$\texttt{goodness\_of\_fit}$ distribution for the \texttt{TrendSB1} solution subclasses. The left panel displays the uncombined \texttt{TrendSB1} systems, whereas the right panel shows those combined into \texttt{AstroSpectroSB1}. For a given degree, $\texttt{goodness\_of\_fit}$ values are systematically larger in the combined solutions than in the uncombined ones, which is expected given their shorter orbital periods.}
    \end{center}
\end{figure}

\figref{fig:cu4nss_du434_trendsb1_f2} presents the $\texttt{goodness\_of\_fit}$ distribution for the \texttt{TrendSB1} subclasses, with the left panel showing uncombined systems and the right panel displaying those combined into \texttt{AstroSpectroSB1}. At any given degree, $\texttt{goodness\_of\_fit}$ values are systematically larger in the combined solutions than in the uncombined ones, as expected given their shorter orbital periods relative to the observation time span. Consequently, the proportion of higher-order trends is also larger in the combined solutions for the same underlying reasons.
\subsection{Verification of \texttt{Pulsation} solutions}
\label{sssec:cu4nss_spectroSB1_qa_verification_pulsation}
\begin{figure}
    \begin{center}
    \includegraphics[width=0.98\linewidth]{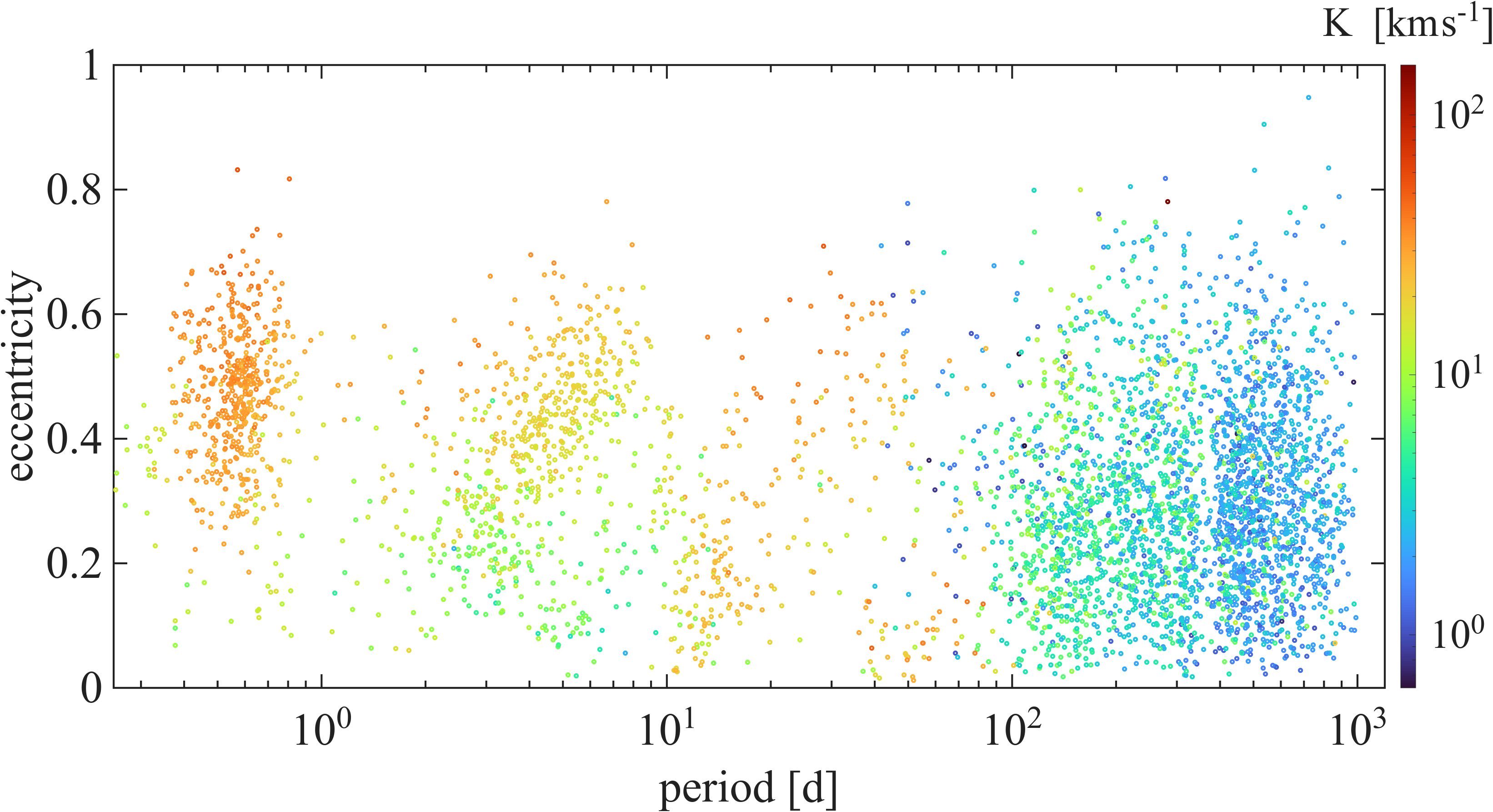}       
    \caption[$e$-$\log P$ diagram for the \protect\texttt{Pulsation} solutions]{\label{fig:cu4nss_du434_pulsation_elogP}The $e$-$\log P$ diagram for the \texttt{Pulsation} solutions, colour-coded by semi-amplitude. The diagram clearly delineates three distinct pulsation families: RR Lyrae stars at short periods, Cepheids at moderate periods, and long-period variables (LPVs) at long periods.}
    \end{center}
\end{figure}

\figref{fig:cu4nss_du434_pulsation_elogP} illustrates the 
$e$-$\log P$ diagram for the \texttt{Pulsation} solutions, 
colour-coded by semi-amplitude. 
The distribution successfully isolates three distinct 
pulsation families: RR Lyrae stars at short periods, 
classical Cepheids at intermediate periods, and long-period 
variables (LPVs) at long periods. However, the final yield of
validated \texttt{Pulsation} solutions is notably limited 
compared to the initial input auxiliary library, comprising 
only \num{4355} accepted solutions out of \num{659665} candidates.
This disparity indicates that modelling pulsations via Keplerian
orbits has limited efficacy for this dataset, a methodological
limitation that must be addressed prior to Data Release 5 (DR5).\\
Another factor contributing to the low count of \texttt{Pulsation} 
solutions is that many pulsating stars are detected as double-lined by CU6 and 
are consequently excluded from the single-lined channel \citep{DR4-DPACP-241}.
\subsubsection{Validation against CU7 photometric variables}
\label{sssec:cu4nss_spectroSB1_qa_validation_cu7}
\begin{figure}
    \begin{center}
    \includegraphics[width=\hsize]{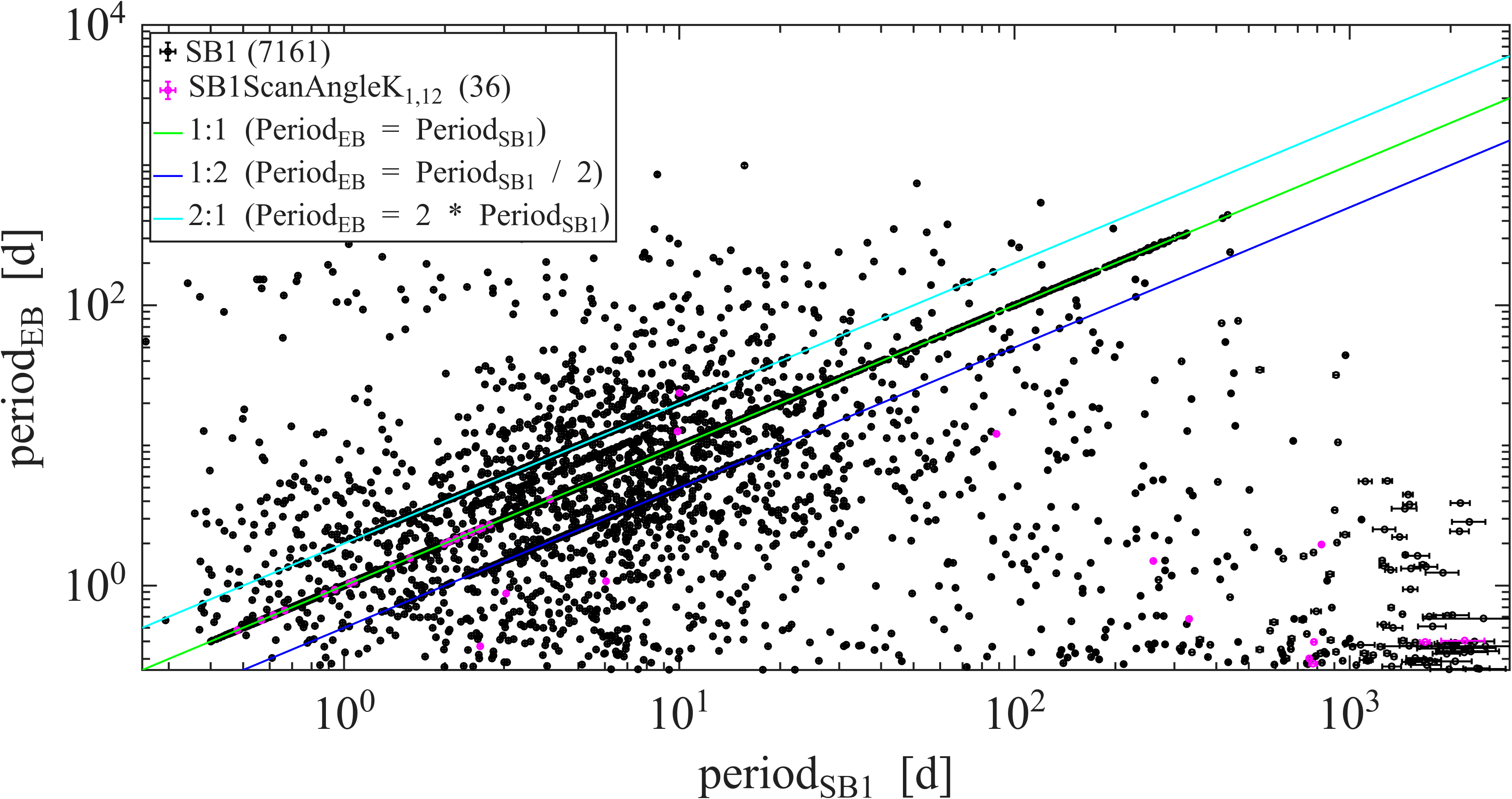}       
    \caption[Recovery rates of \protect\texttt{vari\_eclipsing\_binary} periods for eclipsing - \protect\texttt{SB1} systems]{\label{fig:cu4nss_du434_SB1_CU7_EB}Recovery rates of \protect\texttt{vari\_eclipsing\_binary} periods for the \protect\num{7176} \protect\texttt{SB1} and 36 \protect\texttt{SB1ScanAngleK$_{1,12}$} solutions. For \protect\texttt{SB1}, the recovery rates for the true eclipsing period, its half, and its double are 61.6\%, 4\%, and 4.2\%, respectively, while the \protect\texttt{SB1ScanAngleK$_{1,12}$} solutions achieve an overall recovery rate of 58.33\%.}
    \end{center}
\end{figure}

Period recovery rates are reported at the 5-$\sigma$ level in the following comparisons.
\figref{fig:cu4nss_du434_SB1_CU7_EB} illustrates the period 
recovery performance for \texttt{vari\_eclipsing\_binary} 
systems using the \texttt{SB1} and 
\texttt{SB1ScanAngleK$_{1,12}$} solutions. 
For the \texttt{SB1} model, the recovery rates for the true 
eclipsing period, its first subharmonic (double), and its 
harmonic (half) are 61.6\%, 4.0\%, and 4.2\%, respectively. 
In comparison, the \texttt{SB1ScanAngleK$_{1,12}$} 
configuration yields an overall recovery rate of 58.3\%.

\begin{figure}
    \begin{center}
    \includegraphics[width=\hsize]{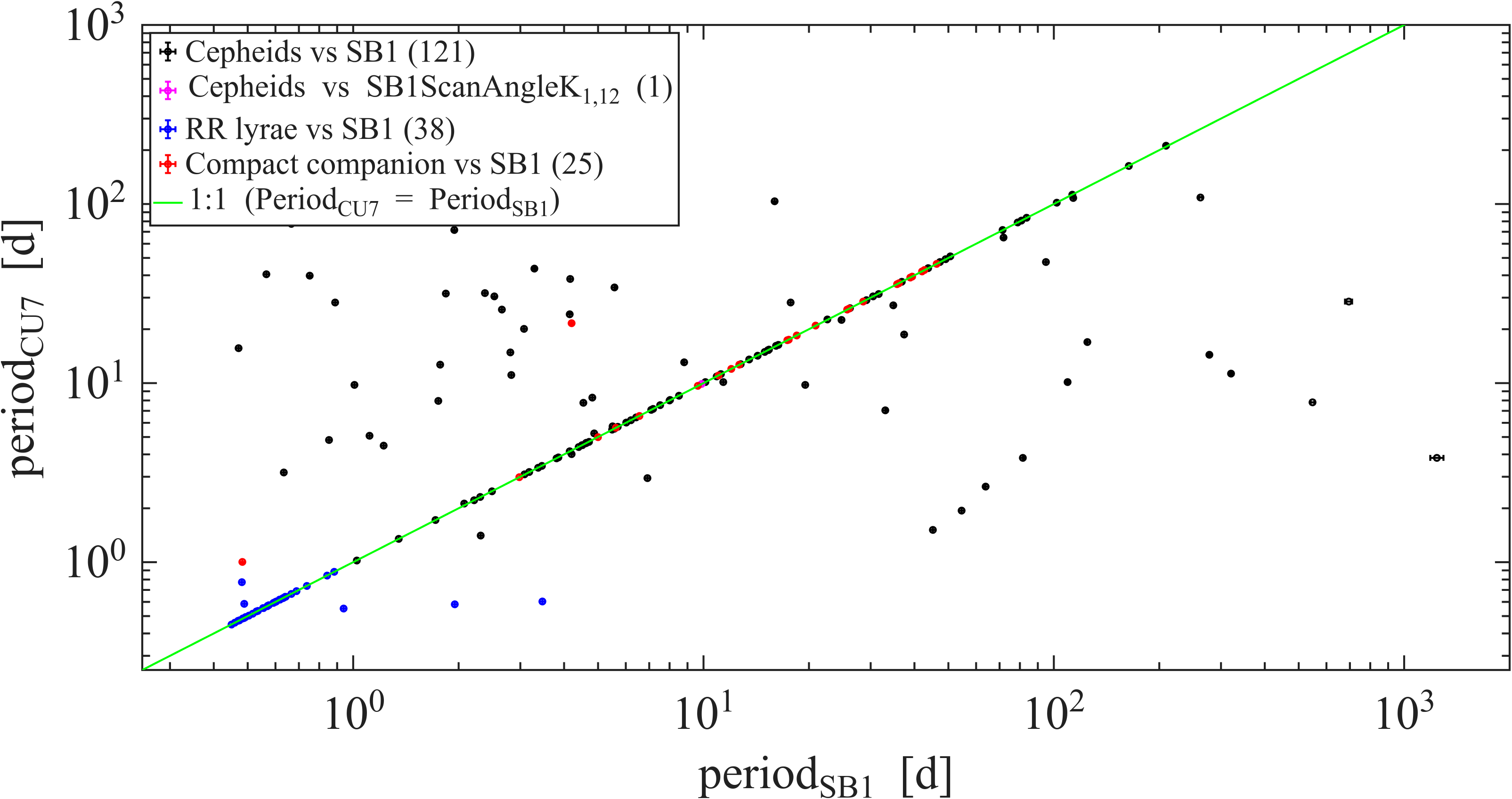}       
    \caption[Recovery rates of the periods of RR Lyr, Cepheid and compact objects processed as \protect\texttt{SB1} solutions]{\label{fig:cu4nss_du434_SB1_CU7_Others}Recovery rates of 122 \texttt{vari\_cepheid}, 38 \texttt{vari\_rrlyrae}, and 25 \texttt{vari\_compact\_companion} periods for the \texttt{SB1} and \texttt{SB1ScanAngleK$_{1,12}$} solutions. For \texttt{SB1}, the recovery rates for the true period are 53.7\% (\texttt{vari\_cepheid}), 86.8\% (\texttt{vari\_rrlyrae}), and 92.0\% (\texttt{vari\_compact\_companion}), respectively, whereas the only \texttt{SB1ScanAngleK$_{1,12}$} solution successfully recovers the \texttt{vari\_cepheid} true period.}
    \end{center}
\end{figure}

\figref{fig:cu4nss_du434_SB1_CU7_Others} presents the period 
recovery rates of \texttt{vari\_cepheid}, \texttt{vari\_rrlyrae}, 
and \texttt{vari\_compact\_companion} sources under the 
\texttt{SB1} and \texttt{SB1ScanAngleK$_{1,12}$} solutions. 
For \texttt{SB1} solutions, the recovery rates for the true 
period are 53.7\%, 86.8\%, and 92.0\% for cepheids, RR Lyrae, 
and compact companions, respectively. The difficulty for the
recovery of period for cepheids was already noticed in DR3
\citep[see Sect.\,9.3 of][]{2025A&A...693A.124G}.
The \texttt{SB1ScanAngleK$_{1,12}$} unique solution successfully 
recovers the \texttt{vari\_cepheid} true period.

\begin{figure}
    \begin{center}
    \includegraphics[width=\hsize]{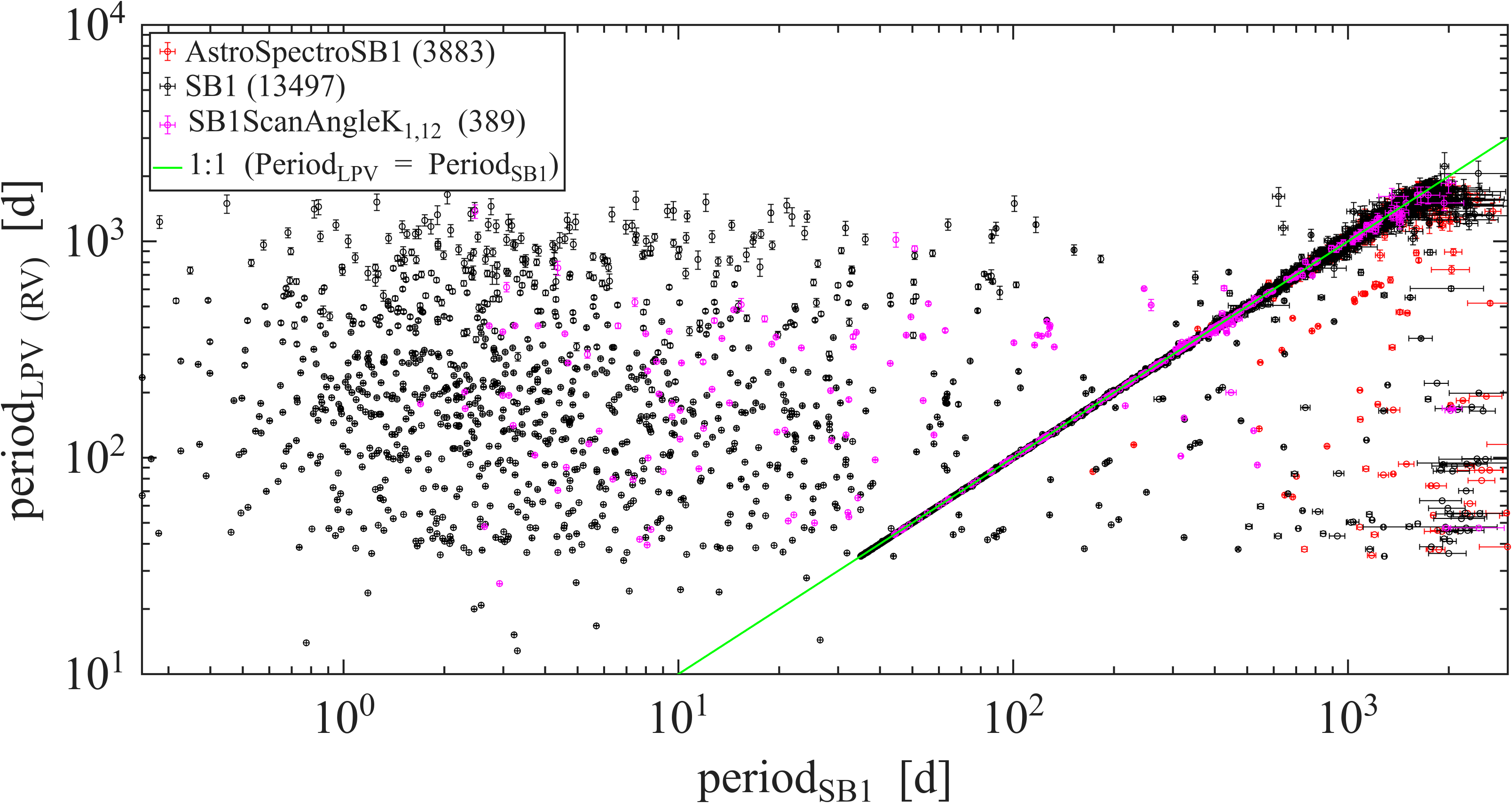}       
    \caption[Recovery rates of the period of LPVs processed as \protect\texttt{SB1} solutions]{\label{fig:cu4nss_du434_SB1_CU7_LPV}Period recovery rates for \protect\texttt{vari\_long\_period\_variable} (LPV) solutions based on RV time series. Of the \protect\num{17769} total LPV solutions evaluated, the \protect\num{3883} \texttt{AstroSpectroSB1} and \protect\num{13497} \texttt{SB1} subsets achieve high period match rates of 98.2\% and 91.9\%, respectively. In contrast, the \protect\num{389} \texttt{SB1ScanAngleK$_{1,12}$} solutions exhibit the lowest recovery rate at 71.7\%. Comparisons against photometric LPV periods reveal a significantly lower recovery performance, remaining at approximately 12\%.}
    \end{center}
\end{figure}

The \texttt{vari\_long\_period\_variable} (LPVs) frequently 
exhibit multiple candidate frequencies 
(\texttt{model\_rv\_fre\-quency}) for a single source. 
To resolve this ambiguity during cross-matching, we selected 
the frequency whose inverse—representing the corresponding 
photometric period—lay closest to the orbital period. 
\figref{fig:cu4nss_du434_SB1_CU7_LPV} illustrates the period 
recovery rates across \num{17806} 
\texttt{vari\_long\_period\_variable} solutions. 
Among these, the \texttt{AstroSpectroSB1} ($N =$~3~883) and 
\texttt{SB1} ($N =$~13~497) solutions achieve period match 
rates of 98.2\% and 91.9\%, respectively. In contrast, 
the \texttt{SB1ScanAngleK$_{1,12}$} solutions ($N =426$) 
yield the lowest recovery rate at 71.7\%.

\begin{figure}
    \begin{center}
    \includegraphics[width=\hsize]{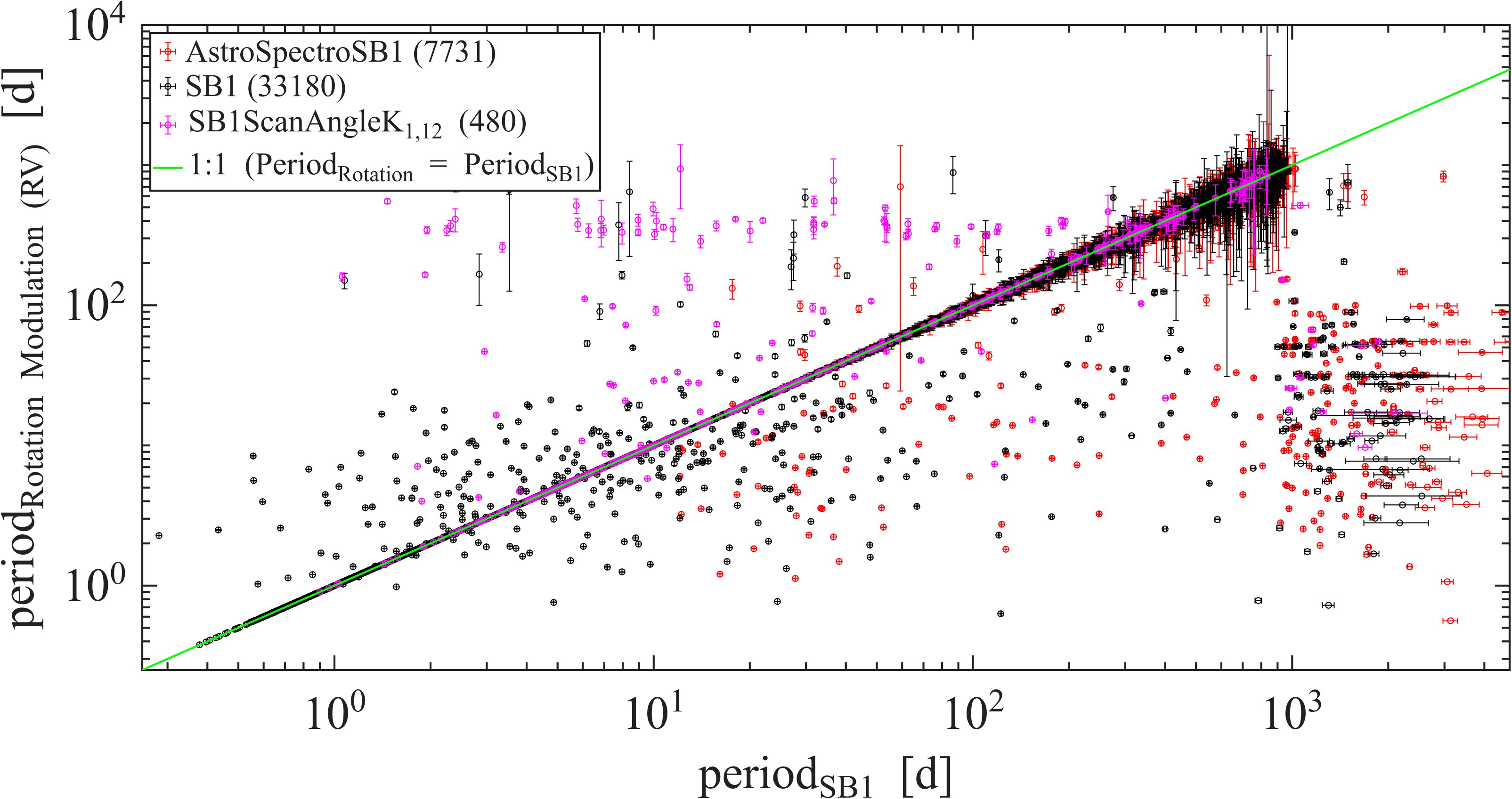}       
    \caption[Recovery rates of the period of RotationVariables processed as \protect\texttt{SB1} solutions]{\label{fig:cu4nss_du434_SB1_CU7_Rotation}Period recovery rates for \protect\texttt{vari\_rotation\_modulation} solutions based on RV time series. Of the \protect\num{41391} total solutions evaluated, the \protect\num{7731} \texttt{AstroSpectroSB1} and \protect\num{33180} \texttt{SB1} subsets achieve high period match rates of 96.2\% and 98.7\%, respectively. In contrast, the \protect\num{480} \texttt{SB1ScanAngleK$_{1,12}$} solutions exhibit the lowest recovery rate at 77.7\%. Comparisons against photometric periods reveal a significantly lower recovery performance, remaining at approximately 12\%.}
    \end{center}
\end{figure}

\figref{fig:cu4nss_du434_SB1_CU7_Rotation} presents the 
cross-match results using \texttt{vari\_rotation\_modulation} 
RV periods. The period recovery performance is
comparable to that observed for the LPV sample.

\subsection{Validation of \texttt{SB1SB1} and \texttt{PulsationSB1} 
against \texttt{nss\_two\_body\_orbit}}
\label{sssec:cu4nss_spectroSB1_qa_validation_tbo}
Comparisons between the \texttt{SB1} solutions and astrometric 
orbits were presented in Section 3.6 of \citet{DR4-DPACP-216}, and in particular in Figures 11 
and 12.

To identify astrometric orbits compatible with either 
the inner or outer periods of the \texttt{SB1SB1} and 
\texttt{PulsationSB1} solutions, we cross-matched these 
datasets with the \texttt{nss\_two\_body\_orbit} and
\texttt{nss\_two\_body\_orbit\_supp} tables. 

\begin{figure}
    \begin{center}
    \includegraphics[width=\hsize]{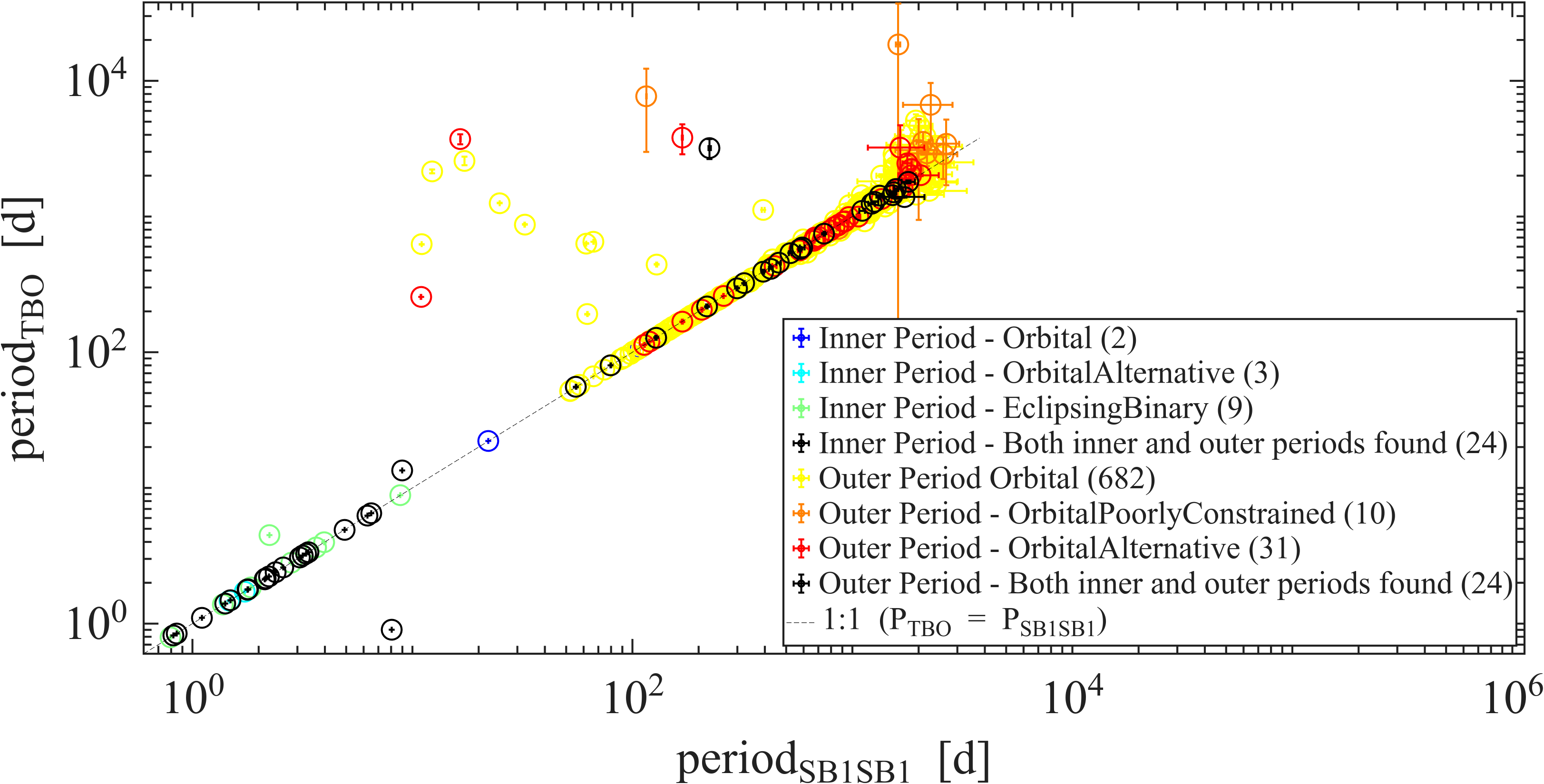}       
    \caption[Recovery performance for  \texttt{SB1SB1} systems featuring \texttt{nss\_two\_body\_orbit} solutions]{\label{fig:cu4nss_du434_SB1SB1_TBO}Recovery performance for the 761 unique \texttt{SB1SB1} systems featuring \texttt{nss\_two\_body\_orbit} solutions. Of these, 24 entries possess both an inner and outer period solution. Specifically, 38 inner periods are recovered at a rate of 86.8\%, whereas the 747 outer periods achieve a higher recovery rate of 96.5\%.}
    \end{center}
\end{figure}

Cross-matching \texttt{SB1SB1} yields 761 unique 
\texttt{source\_id} entries out of a total of 816 solutions. 
Of these, 24 systems have both an \texttt{EclipsingBinary} 
and an astrometric solution, 22 of them have perfect matching periods. The recovery rate for the \num{38}
\texttt{SB1SB1} inner period is 86.8\%, whereas a higher 
rate of 96.5\% is observed for the \num{747} outer periods. 
\figref{fig:cu4nss_du434_SB1SB1_TBO} illustrates the total recovery.

\begin{figure}
    \begin{center}
    \includegraphics[width=\hsize]{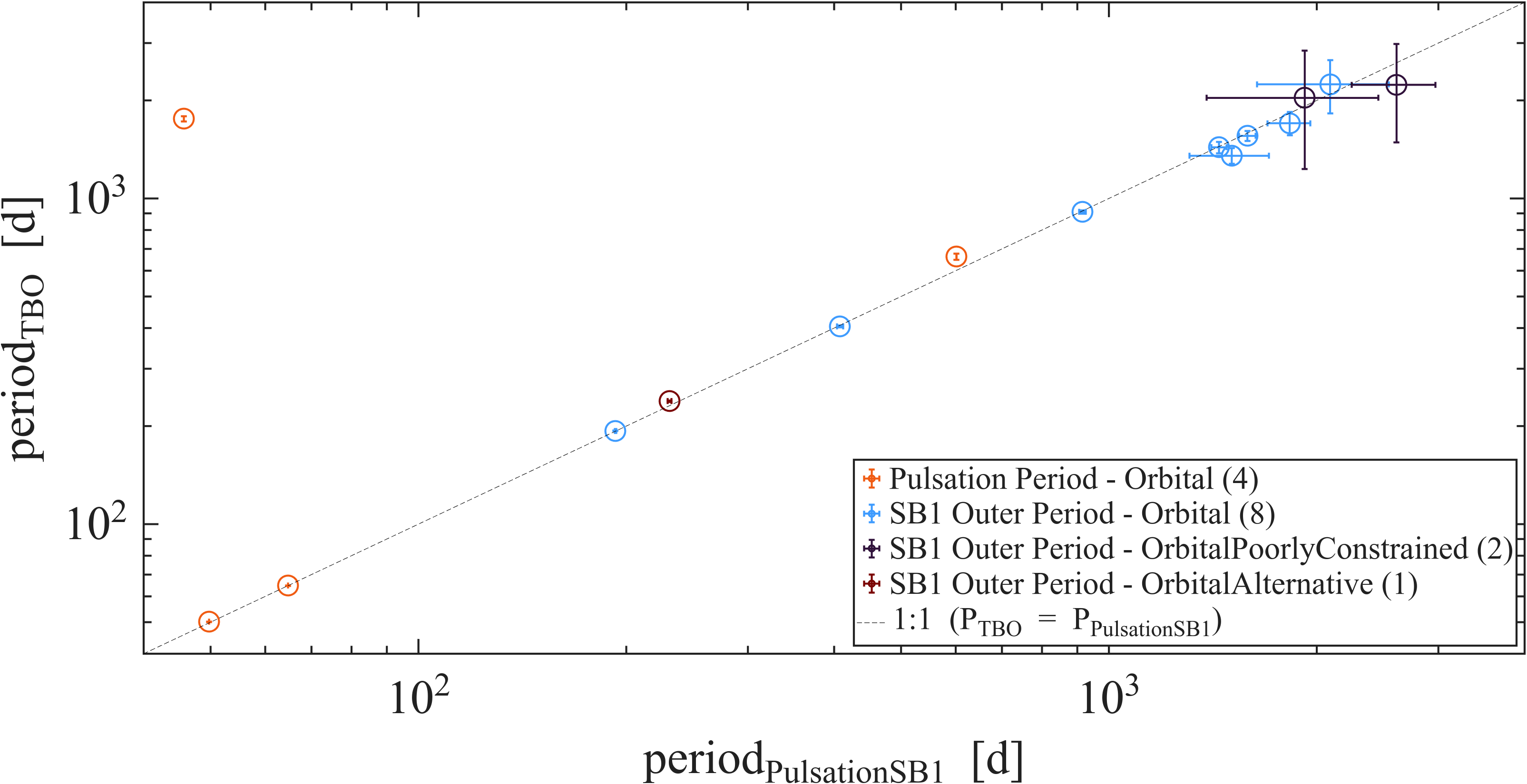}       
    \caption[Recovery performance for  \texttt{PulsationSB1} systems with \texttt{nss\_two\_body\_orbit} solutions]{\label{fig:cu4nss_du434_PulsationSB1_TBO}Recovery performance for the 15 unique \texttt{PulsationSB1} systems with \texttt{nss\_two\_body\_orbit} solutions. Four of these entries exhibit pulsation periods that match the \texttt{Orbital} periods, indicating they are spurious \texttt{PulsationSB1} solutions (likely misclassified ellipsoidal variables). Excluding these, the remaining 11 solutions achieve a 100\% recovery rate, yielding an overall recovery rate of 73.3\%.}
    \end{center}
\end{figure}

The cross-match yields 15 unique \texttt{PulsationSB1} sources, 
four of which exhibit a pulsation period matching the
\texttt{Orbital} period. These cases likely represent 
ellipsoidal variables misclassified as pulsating LPVs, rendering 
them spurious \texttt{PulsationSB1} solutions. The outer 
period achieves a 100\% recovery rate, resulting in an 
overall recovery rate of 73.3\%. 
\figref{fig:cu4nss_du434_PulsationSB1_TBO} 
illustrates the total recovery.
\subsection{External validation against the S$_{\mathrm{B^{\mathrm{X}}}}$ catalogue}
\label{sssec:cu4nss_spectroSB1_qa_validation_sbx}
\begin{figure}
    \begin{center}
    \includegraphics[width=\hsize]{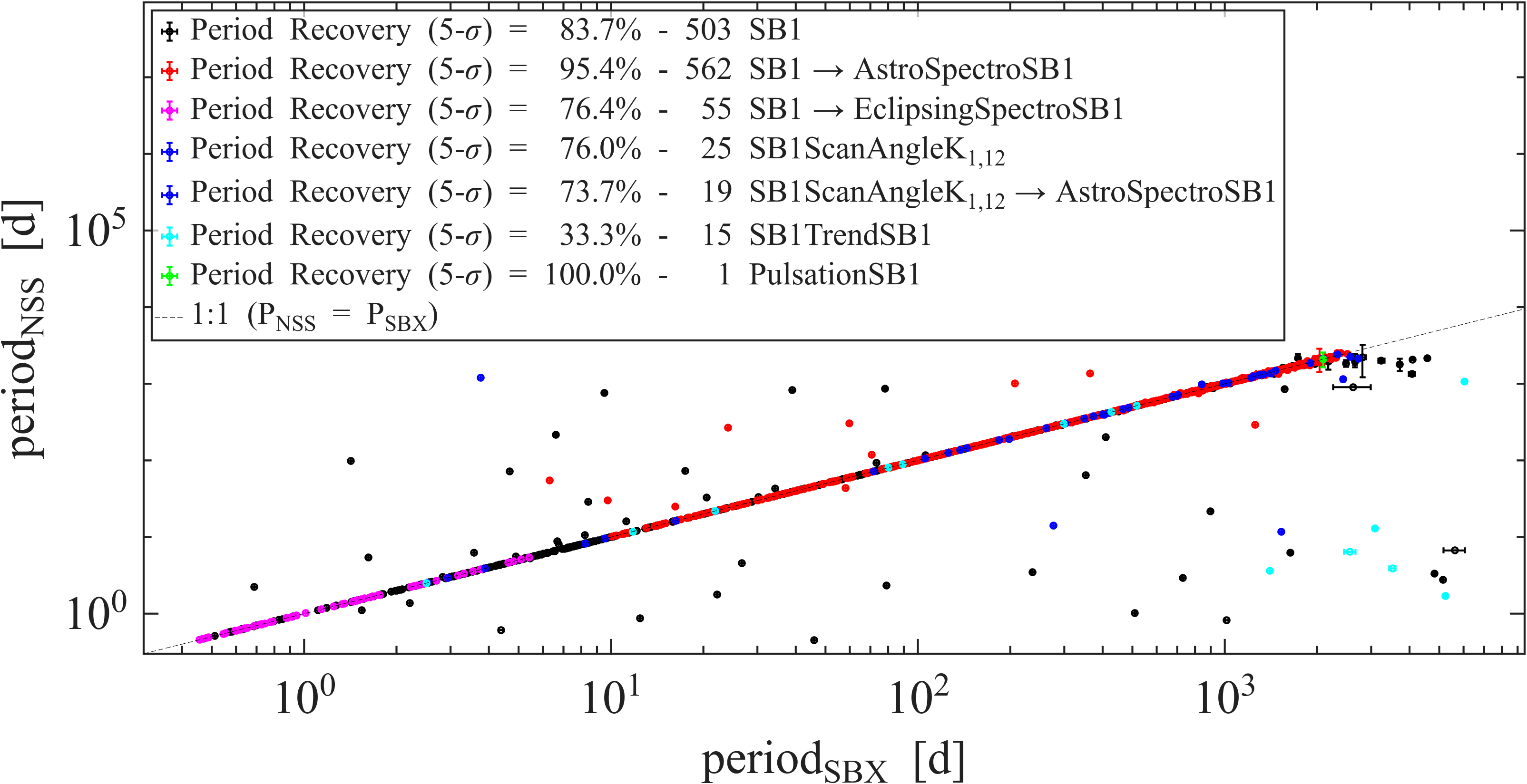}       
    \caption[Recovery rates of single-lined solutions]{\label{fig:cu4nss_du434_SB1_SBX}Recovery rates of single-lined solutions from the S$_{\mathrm{B^{\mathrm{X}}}}$ catalogue, illustrating the poorest performance for \texttt{SB1TrendSB1} alongside an overall recovery rate of roughly 75\%.}
    \end{center}
\end{figure}

\begin{figure}
    \begin{center}
    \includegraphics[width=\hsize]{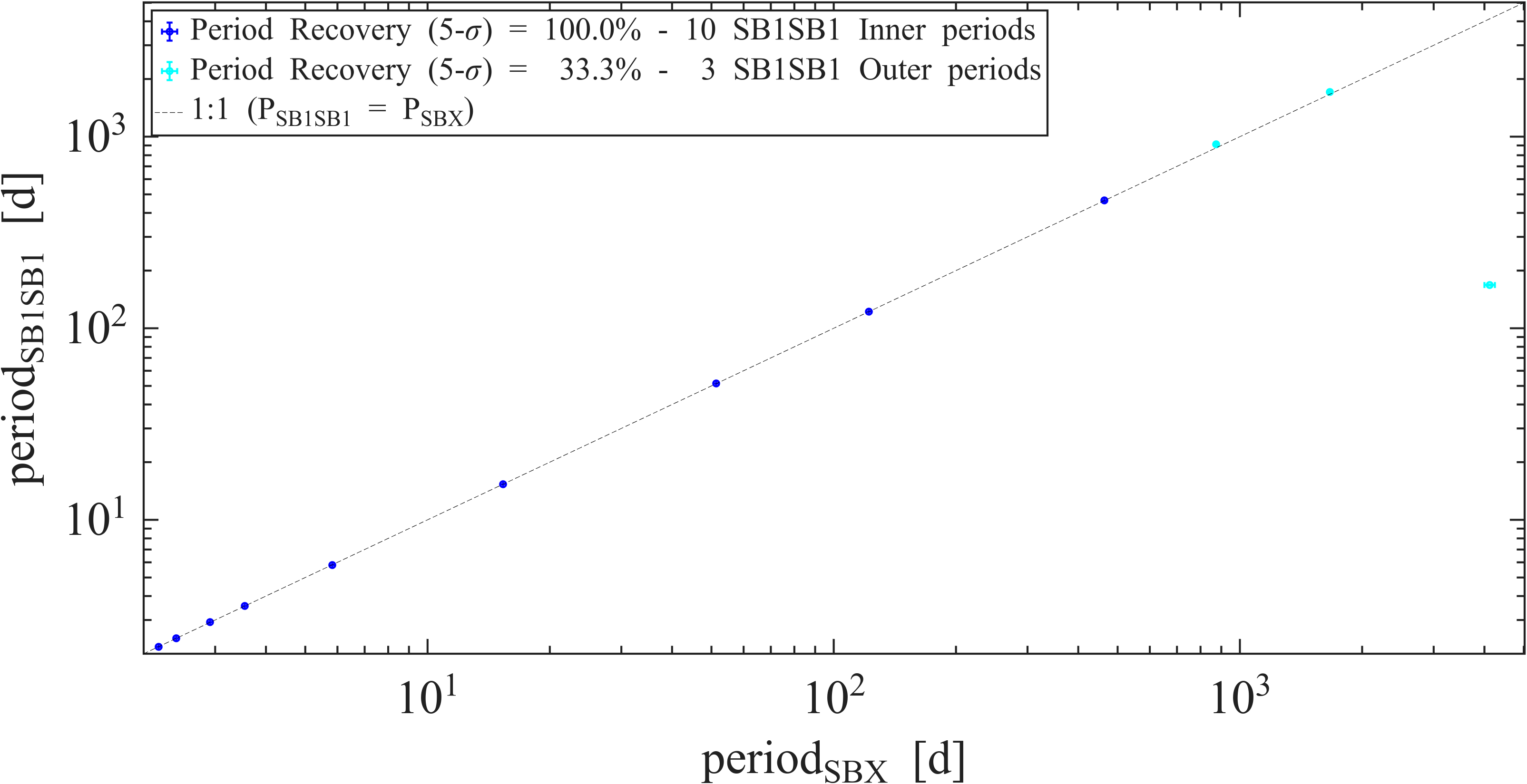}       
    \caption[Period recovery rates for \texttt{SB1SB1} solutions]{\label{fig:cu4nss_du434_SB1SB1_SBX}Period recovery rates for \texttt{SB1SB1} solutions identified in the S$_{\mathrm{B^{\mathrm{X}}}}$ catalogue. A 100\% success rate is achieved for the inner periods, whereas one outer period deviates significantly from the 1:1 relation.}
    \end{center}
\end{figure}

We cross-matched our single-lined solutions with the new 
S$_{\mathrm{B^{\mathrm{X}}}}$ catalogue \citep{2026MNRAS.547ag351M}
using the DR3 \texttt{source\_id}. First, we mapped our DR4
\texttt{source\_id} entries to their DR3 equivalents utilizing 
the \texttt{dr3\_neigh- bourhood} table. This cross-match 
yielded \num{503} \texttt{SB1}, \num{562} \texttt{SB1} 
combined into \texttt{AstroSpectroSB1}, \num{55} 
\texttt{SB1} combined into \texttt{EclipsingSpectroSB1}, 
\num{25} \texttt{SB1ScanAngleK$_{1,12}$}, \num{19}
\texttt{SB1ScanAngleK$_{1,12}$} combined into 
\texttt{AstroSpectroSB1}, \num{15} \texttt{SB1TrendSB1}, 
\num{1} \texttt{PulsationSB1}, and \num{13} \texttt{SB1SB1} 
systems. The corresponding period recovery rates are 
presented in Figs.\,\ref{fig:cu4nss_du434_SB1_SBX} and 
\ref{fig:cu4nss_du434_SB1SB1_SBX}. The lowest recovery rate
is observed for \texttt{SB1TrendSB1}, whereas the overall 
recovery rate reaches approximately 75\%.
\section{Conclusion}
\label{sb1_conclusion}
While the \gdr{3} catalogue of single-lined spectroscopic solutions was limited to 
{\tt{SB1}} and {\tt{TrendSB1}} classes, the subsequent Data Release 4 incorporates 
an expanded set of eight new orbital models. 
The {\tt{Pulsation}} model is the new basic model alongside with seven composite models 
{\tt{SB1SB1}}, {\tt{SB1TrendSB1}}, {\tt{SB1ScanAngleK$_{1,12}$}}, {\tt{PulsationSB1}}, 
{\tt{PulsationTrendSB1}}, {\tt{PulsationScanAngleK$_{1,12}$}} and {\tt{Trend\-Scan\-AngleK$_{1,12}$}}.

Following a description of the origin of the RV time series and the implemented sanity checks, 
we outline the computational tools required for the pipeline. A newly introduced periodogram, 
particularly designed for moderate eccentricities, enhanced the identification of genuine 
Keplerian orbits through a more targeted model. 
Furthermore, the combination of the false alarm probability and a jackknife resampling 
procedure reinforces the robustness of the derived orbital periods.

By doubling the number of {\tt{SB1}} solutions and increasing the {\tt{AstroSpectroSB1}} 
solutions eightfold, we have significantly expanded the most homogeneous catalogue of 
single-lined spectroscopic solutions to date. A systematic search for secondary models 
within the residuals enabled the identification of the largest sample of triple-star 
systems, alongside a novel population of pulsating stars in binaries. Stringent filtering 
protocols were essential following the processing of all CU6 bright sources. 
While a negligible fraction of poorly populated RV time series remains prone to 
overfitting, the remainder of the catalogue exhibits no apparent anomalies. 
Additional illustration of a few kinds of notable objects is provided in Appendix\,\ref{sec:notable}.
\begin{acknowledgement}
This work presents results from the European Space Agency (ESA) space mission {\sl{Gaia}}. 
{\sl{Gaia}} data are being processed by the {\sl{Gaia}} Data Processing and Analysis Consortium (DPAC). 
Funding for the DPAC is provided by national institutions, in particular the institutions 
participating in the {\sl{Gaia}} Multilateral Agreement (MLA). The {\sl{Gaia}} mission website is
\url{https://www.cosmos.esa.int/gaia}. The {\sl{Gaia}} archive website is 
\url{https://archives.esac.esa.int/gaia}. 
The detailed list of acknowledgements for the {\sl{Gaia}} mission and 
data processing can be found in \citet{DR4-DPACP-297} and at 
\url{https://gea.esac.esa.int/archive/documentation/GDR4/Miscellaneous/sec_acknowl}. 
Instructions for how to acknowledge the use of {\sl{Gaia}} data are given 
at \url{https://www.cosmos.esa.int/web/gaia-users/credits}.
We are particularly thankful for PRODEX support from Belspo.\\
We thank our colleagues Dr. A.\ Benali, A.\ Boulkaboul and D.\ Aberkane 
for their contributions and assistance in evaluating the performance of the periodogram.
\end{acknowledgement}
\bibliographystyle{aa}
\bibliography{dpac,dr4-papers,dr4_ref_complete_link,DU434SBMULTI}
\begin{appendix}

\onecolumn
\section{The post-processing filters}

\begin{table}[h!]
\centering
\caption{\label{table:cu4nss_du434_sb1_filter_list}The definition of the post-processing filters.}

	\begin{tabular}{|r|l|}
		\hline
		Filter & Definition \\
		\hline  &\\[-0.3cm]
		1 & Not singular covariance matrix\\
		\hline  &\\[-0.3cm]
		2 & \texttt{efficiency} $\in \left[0.1,1.\right]$\\
		\hline  &\\[-0.3cm]
		3 & \texttt{significance} $\geq 3 + \dfrac{3}{P} + \max\left(\texttt{grvs\_mag} - 9 - floor\left(\dfrac{\texttt{rv\_n\_good\_obs\_primary}}{50}\right), 0\right)$\\
		\hline
        4 & $K_2 / \sigma_{K2} \geq 3 + \dfrac{3}{P_2} + \max\left(\texttt{grvs\_mag} - 9 - floor\left(\dfrac{\texttt{rv\_n\_good\_obs\_primary}}{50}\right), 0\right)$\\
        \hline  &\\[-0.3cm]
		5 & \texttt{goodness\_of\_fit} $\leq 10$\\
		\hline  &\\[-0.3cm]
        6 & \texttt{goodness\_of\_fit} $\leq 20$\\
		\hline  &\\[-0.3cm]
		7 & \fieldName{largest_gap_in_phase} $\leq 0.4$\\
		\hline  &\\[-0.3cm]
		8 & \fieldName{bootstrap_probability}$[0] \geq 0.5$\\
		\hline  &\\[-0.3cm]
        9 & \fieldName{bootstrap_probability}$[1] \geq 0.5$\\
		\hline  &\\[-0.3cm]
		10 & \fieldName{rv_n_good_obs_primary} $\geq$ 35, 50 ~ for ~ \fieldName{grvs_mag} = NaN, $\geq$ 50 respectively\\
		\hline  &\\[-0.3cm]
		11 & \texttt{goodness\_of\_fit} $\geq -0.2 \, \times$ \fieldName{rv_n_good_obs_primary}\\
		\hline  &\\[-0.3cm]
		12 & $\mathrm{\gamma \in \left]-600,600\right[}$\kms\\
		\hline  &\\[-0.3cm]
		13 & $K$ < 350~km\,s$^{-1}$\\
		\hline  &\\[-0.3cm]
        14 & $K_2$ < 350~km\,s$^{-1}$\\
		\hline  &\\[-0.3cm]
		15 & $\mathrm{\sigma_{\omega} < 2 \pi}$\\
		\hline  &\\[-0.3cm]
        16 & $\mathrm{\sigma_{\omega_2} < 2 \pi}$\\
		\hline  &\\[-0.3cm]
		17 & $\sigma_{T_0} < P$\\
        \hline  &\\[-0.3cm]
		18 & $\sigma_{T_{02}} < P_2$\\
		\hline  &\\[-0.3cm]
		19 & $\sigma_{P} < P / 2$\\
		\hline  &\\[-0.3cm]
        20 & $\sigma_{P_2} < P_2 / 2$\\
		\hline  &\\[-0.3cm]
        21 & $P_2 > 2~P_1$\\
		\hline  &\\[-0.3cm]
        22 & $P_2 > 10\,\mathrm{d}$\\
		\hline  &\\[-0.3cm]
		23 & ($K$ > 5~km\,s$^{-1}$)~|~(\texttt{rv\_template\_teff} > 5000~K)~|~(\texttt{rv\_template\_logg} > 3~dex)\\
		\hline  &\\[-0.3cm]
        24 & ($K_2$ > 5~km\,s$^{-1}$)~|~(\texttt{rv\_template\_teff} > 5000~K)~|~(\texttt{rv\_template\_logg} > 3~dex)\\
		\hline  &\\[-0.3cm]
		25 & Not in CU6 exclusion list\\
		\hline
	\end{tabular}
\end{table}

\begin{table}[h!]
\centering
\caption{\label{table:cu4nss_du434_sb1_filter}The sequence of filters applied to every type of solution. Filters 1, 2, 10, 12 and 25 are common to all types of solutions.}
    \setlength{\tabcolsep}{2pt}
	\begin{tabular}{|l|c|c|c|c|c|c|c|c|c|c|c|c|c|c|c|c|c|c|c|c|c|c|c|c|c|}
		\hline
        \multirow{2}{*}{Solution type} & \multicolumn{25}{c|}{The sequence of filters} \\
        \cline{2-26}
         &1&2&3&4&5&6&7&8&9&10&11&12&13&14&15&16&17&18&19&20&21&22&23&24&25\\ 
		\hline
		\texttt{SB1}&+&+&+& &+& &+&+& &+&+&+&+& &+& &+& &+& & & &+& &+\\
		\hline
        \texttt{SB1ScanAngleK$_1$}&+&+&+& &+& &+&+& &+&+&+&+& &+& &+& &+& & & &+& &+\\
		\hline
        \texttt{SB1ScanAngleK$_{12}$}&+&+&+& &+& &+&+& &+&+&+&+& &+& &+& &+& & & &+& &+\\
		\hline
        \texttt{TrendSB1}&+&+& & &+& &+& & &+& &+& & & & & & & & & & & & &+\\
		\hline
        \texttt{TrendSB1ScanAngleK$_1$}&+&+& & &+& &+& & &+& &+& & & & & & & & & & & & &+\\
        \hline
        \texttt{TrendSB1ScanAngleK$_{12}$}&+&+& & &+& &+& & &+& &+& & & & & & & & & & & & &+\\
        \hline
        \texttt{Pulsation}&+&+&+& & &+&+& & &+& &+&+& &+& &+& & & & & & & &+\\
		\hline
        \texttt{PulsationScanAngleK$_1$}&+&+&+& & &+&+& & &+& &+&+& &+& &+& & & & & & & &+\\
        \hline
        \texttt{PulsationScanAngleK$_{12}$}&+&+&+& & &+&+& & &+& &+&+& &+& &+& & & & & & & &+\\
        \hline
        \texttt{SB1TrendSB1}&+&+&+& &+& & &+& &+&+&+&+& &+& &+& &+& & & &+& &+\\
        \hline
        \texttt{PulsationTrendSB1}&+&+&+& &+& & & & &+& &+&+& &+& &+& & & & & & & &+\\
        \hline
        \texttt{SB1SB1}&+&+&+&+&+& & &+&+&+& &+&+&+&+&+&+&+&+&+&+&+&+&+&+\\
        \hline
        \texttt{PulsationSB1}&+&+&+&+&+& & & &+&+& &+&+&+&+&+&+&+& &+& & & & &+\\
        \hline	
	\end{tabular}
\end{table}
\clearpage
\section{The tallies within the different classes}
\begin{table}[h!]
\begin{center}
\caption{\label{table:countssolutions}Summary of the tallies along the different NSS-SB1 solution types.}	
\begin{tabular}{|l|l|r|}
\hline
Solution type & Combined into & Counts \\
\hline & & \\[-0.3cm]
{\tt{SB1}} & Not Combined & \num{350915} \\
{\tt{SB1ScanAngleK$_1$}} & Not Combined & \num{5406} \\
{\tt{SB1ScanAngleK$_{12}$}} & Not Combined & \num{248} \\
\hline & &\\[-0.3cm]
{\tt{TrendSB1}} & Not Combined & \num{77586} \\
{\tt{TrendSB1ScanAngleK$_1$}} & Not Combined & \num{1213} \\
{\tt{TrendSB1ScanAngleK$_{12}$}} & Not Combined & \num{28} \\
\hline & &\\[-0.3cm]
{\tt{Pulsation}} & Not Combined & \num{4355} \\
{\tt{PulsationScanAngleK$_1$}} & Not Combined & \num{69} \\
{\tt{PulsationScanAngleK$_{12}$}} & Not Combined & \num{4} \\
\hline & &\\[-0.3cm]
{\tt{SB1SB1}} & Not Combined &  \num{1028} \\
\hline & &\\[-0.3cm]
{\tt{PulsationSB1}} & Not Combined & \num{256} \\
\hline & &\\[-0.3cm]
{\tt{SB1TrendSB1}} & Not Combined &  \num{1260} \\
\hline & &\\[-0.3cm]
{\tt{PulsationTrendSB1}} & Not Combined & \num{21} \\
\hline & &\\[-0.3cm]
{\tt{SB1}} & {\tt{AstroSpectroSB1}} & \num{232881} \\
{\tt{SB1ScanAngleK$_1$}} & {\tt{AstroSpectroSB1}} & \num{5272} \\
{\tt{SB1ScanAngleK$_{12}$}} & {\tt{AstroSpectroSB1}} & \num{288} \\
\hline & &\\[-0.3cm]
{\tt{TrendSB1}} & {\tt{AstroSpectroSB1}} & \num{19555} \\
{\tt{TrendSB1ScanAngleK$_1$}} & {\tt{AstroSpectroSB1}} & \num{454} \\
{\tt{TrendSB1ScanAngleK$_{12}$}} & {\tt{AstroSpectroSB1}} & \num{27} \\
\hline & &\\[-0.3cm]
{\tt{SB1}} & {\tt{EclipsingSpectroSB1}} & \num{5749} \\
\hline
\end{tabular}
\end{center}
\end{table}
\begin{table}[h!]
\begin{center}
\caption{\label{table:countscomb}Summary of the tallies along the combined classes.}	
\begin{tabular}{|l|l|l|r|}
\hline
Solution type & Combined with & Final class & Counts \\
\hline & & & \\[-0.3cm]
{\tt{SB1}} & {\tt{Orbital}} & {\tt{AstroSpectroSB1}} & \num{214333} \\
{\tt{SB1}} & {\tt{OrbitalPoorlyConstrained}} & {\tt{AstroSpectroSB1}} & \num{18548} \\
{\tt{TrendSB1}} & {\tt{Orbital}} & {\tt{AstroSpectroSB1}} & \num{11225} \\
{\tt{TrendSB1}} & {\tt{OrbitalPoorlyConstrained}} & {\tt{AstroSpectroSB1}} & \num{8330} \\
{\tt{StochasticSB1}} & {\tt{Orbital}} & {\tt{AstroSpectroSB1}} & \num{729} \\
{\tt{StochasticSB1}} & {\tt{OrbitalPoorlyConstrained}} & {\tt{AstroSpectroSB1}} & \num{295} \\
{\tt{SB1ScanAngleK$_1$}} & {\tt{Orbital}} & {\tt{AstroSpectroSB1}} & \num{5015} \\
{\tt{SB1ScanAngleK$_1$}} & {\tt{OrbitalPoorlyConstrained}} & {\tt{AstroSpectroSB1}} & \num{257} \\
{\tt{SB1ScanAngleK$_{12}$}} & {\tt{Orbital}} & {\tt{AstroSpectroSB1}} & \num{275} \\
{\tt{SB1ScanAngleK$_{12}$}} & {\tt{OrbitalPoorlyConstrained}} & {\tt{AstroSpectroSB1}} & \num{13}  \\
{\tt{TrendSB1ScanAngleK$_1$}} & {\tt{Orbital}} & {\tt{AstroSpectroSB1}} & \num{267} \\
{\tt{TrendSB1ScanAngleK$_1$}} & {\tt{OrbitalPoorlyConstrained}} & {\tt{AstroSpectroSB1}} & \num{187} \\
{\tt{TrendSB1ScanAngleK$_{12}$}} & {\tt{Orbital}} & {\tt{AstroSpectroSB1}} & \num{17} \\ 
{\tt{TrendSB1ScanAngleK$_{12}$}} & {\tt{OrbitalPoorlyConstrained}} & {\tt{AstroSpectroSB1}} & \num{10}  \\
{\tt{StochasticSB1ScanAngleK$_{1}$}} & {\tt{Orbital}} & {\tt{AstroSpectroSB1}} & \num{2050} \\ 
{\tt{StochasticSB1ScanAngleK$_{1}$}} & {\tt{OrbitalPoorlyConstrained}} & {\tt{AstroSpectroSB1}} & \num{196}  \\
{\tt{StochasticSB1ScanAngleK$_{12}$}} & {\tt{Orbital}} & {\tt{AstroSpectroSB1}} & \num{228} \\ 
{\tt{StochasticSB1ScanAngleK$_{12}$}} & {\tt{OrbitalPoorlyConstrained}} & {\tt{AstroSpectroSB1}} & \num{36}  \\
\hline & & & \\[-0.3cm]
{\tt{SB1}} & {\tt{EclipsingBinary}} & {\tt{EclipsingSpectroSB1}} & \num{5749} \\
\hline
\end{tabular}
\end{center}
\end{table}
\clearpage
\section{Flags}
\begin{table}[h!
]
\begin{center}
\caption{\label{table:flag}Quality flags for the various spectroscopic solutions generated by the NSS-SB1 processing}	
\begin{tabular}{|c|l|}
\hline
\multirow{2}{*}{Flag (bit number)} & Flag LABEL \\
& Short explanation \\
\hline
\multirow{2}{*}{8} & BAD UNCHECKED NUMBER OF TRANSITS \\
& The length of Transit is not sufficient to process the star (before removing bad transits) \\
\hline
\multirow{2}{*}{9} & BAD CHECKED NUMBER OF TRANSITS \\
& The length of Transit is not sufficient to process the star (after removing bad transits) \\
\hline
\multirow{3}{*}{10} & NO SIGNIFICANT PERIODS CAN BE FOUND \\
& No significant period can be derived (no period from photometric variability analysis \\ 
& + periodogram peaks below the significance threshold) \\ 
\hline
\multirow{2}{*}{11} & NO SIGNIFICANT PULSATION PERIOD \\
& The pulsation periods are not significant \\
\hline
\multirow{2}{*}{12} & REFINED SOLUTION DOES NOT CONVERGE \\
& The refined orbital solution does not converge (after 1000 iterations) \\
\hline
\multirow{2}{*}{13} & REFINED SOLUTION NOT DEFINITE POSITIVE COVARIANCE MATRIX \\
& The variance covariance matrix is not definite positive in the refined solution \\
\hline
\multirow{2}{*}{14} & LUCY TEST APPLIED \\
& The Lucy test has been applied \\
\hline
\multirow{2}{*}{15} & CIRCULAR SOLUTION DOES NOT CONVERGE \\
& The Lucy refined orbital solution diverges (after 1000 iterations) \\
\hline
\multirow{2}{*}{16} & CIRCULAR SOLUTION NOT DEFINITE POSITIVE COVARIANCE MATRIX \\
& The variance covariance matrix is not definite positive in the circular solution \\
\hline
\multirow{2}{*}{17} & TREND SOLUTION NOT DEFINITE POSITIVE COVARIANCE MATRIX \\
& The variance covariance matrix is not definite positive in the trend solution \\
\hline
\multirow{2}{*}{18} & REFINED PULSATION DOES NOT CONVERGE \\
& The refined eccentric pulsation solution does not converge (after 1000 iterations) \\
\hline
\multirow{2}{*}{19} & REFINED PULSATION NOT DEFINITE POSITIVE COVARIANCE MATRIX \\
& The variance covariance matrix is not definite positive in the pulsation solution \\
\hline
\multirow{2}{*}{20} & CIRCULAR PULSATION DOES NOT CONVERGE \\
& The circular pulsation solution does not converge (after 1000 iterations) \\
\hline
\multirow{2}{*}{21} & CIRCULAR PULSATION NOT DEFINITE POSITIVE COVARIANCE MATRIX \\
& The circular pulsation solution does not converge (after 1000 iterations) \\
\hline
\multirow{2}{*}{22} & SOLUTION OUTSIDE E LOGP ENVELOP \\
& The orbital solution (SB1 or SB2) is outside the e-log(P) envelop \\
\hline
\multirow{2}{*}{23} & MODEL AND ITS RESIDUAL ARE BOTH TRENDS \\
& Both the model and its residual are trends \\
\hline
\multirow{2}{*}{24} & COMPOSITE SOLUTION DOES NOT CONVERGE \\
& The composite solution does not converge (after 1000 iterations) \\
\hline
\multirow{2}{*}{25} & COMPOSITE SOLUTION NOT DEFINITE POSITIVE COVARIANCE MATRIX \\
& The variance covariance matrix is not definite positive in the composite solution \\
\hline
\multirow{2}{*}{26} & SOME TRANSITS ARE DOUBLE LINED \\
& Some transits are double lined in the single lined mode \\
\hline
\multirow{2}{*}{27} & SCAN ANGLE SOLUTION NOT DEFINITE POSITIVE COVARIANCE MATRIX \\
& The variance covariance matrix is not definite positive in the scan angle solution \\
\hline
\multirow{2}{*}{28} & PERIOD SIGNIFICANT IN PHOTOMETRY ALSO \\
& The derived period is significant when applied to photometric $G$band data \\
\hline
\multirow{2}{*}{29} & CANDIDATE STELLAR OSCILLATIONS \\
& A candidate for stellar oscillations rather than a Keplerian orbit \\
\hline

\end{tabular}
\end{center}
\end{table}
\clearpage
\section{Additional illustration of the various classes}
For all following plots, Galactic coordinates ($l, b$) and parallax ($\varpi$) are sourced from \texttt{all\_source\_astrometry}. The $BP-RP$ colour index is taken from \texttt{all\_source\_photometry}, while the $G_{\mathrm{RVS}}$ magnitude and atmospheric parameters ($T_{\mathrm{eff}}$, $\log g$, and $[\mathrm{Fe}/\mathrm{H}]$) are drawn from \texttt{all\_source\_rvs}.
\begin{figure}[h!]
    \begin{center}
    \includegraphics[width=0.48\linewidth]{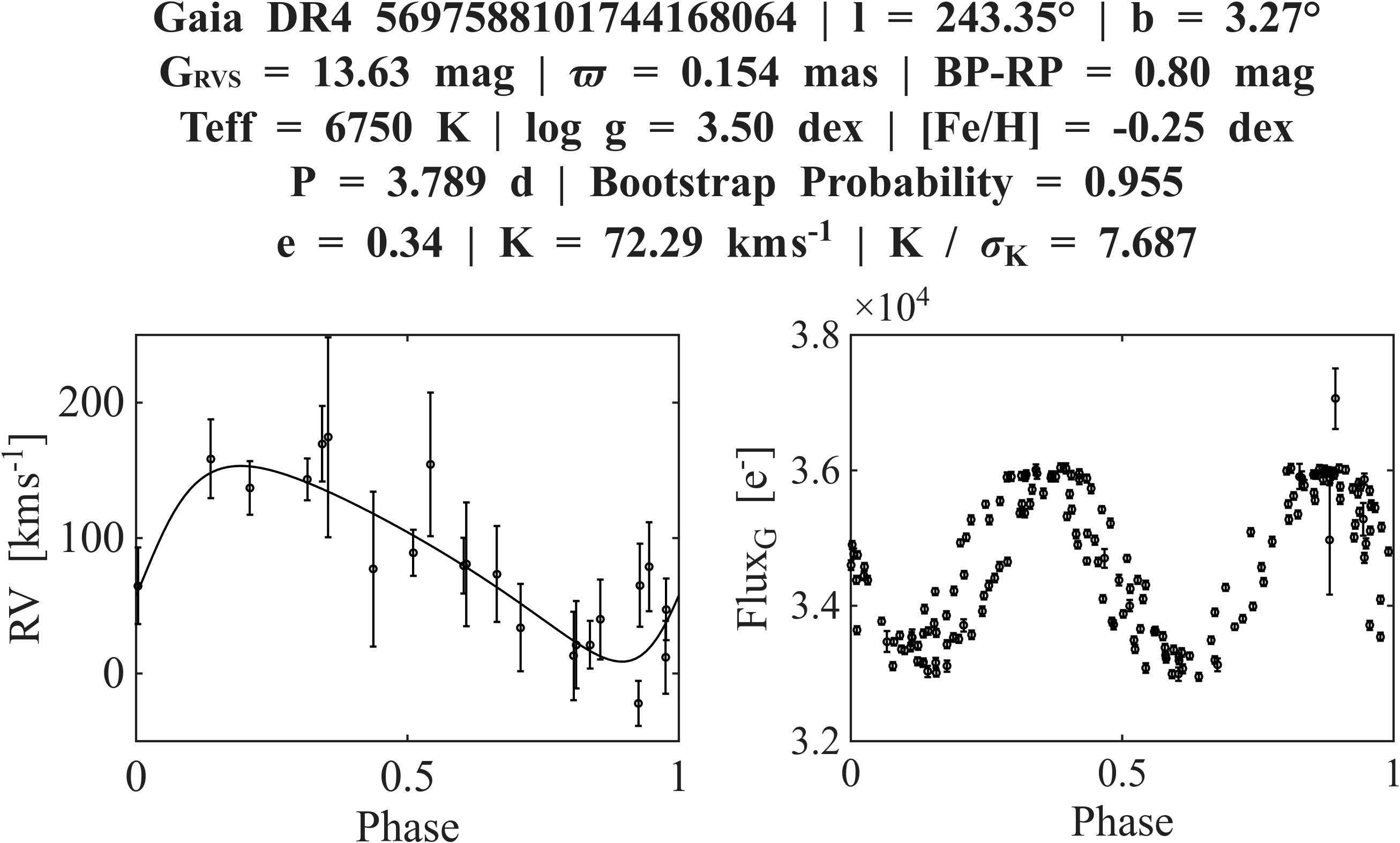} \hspace{0.2cm} \vspace{0.2cm}
    \includegraphics[width=0.48\linewidth]{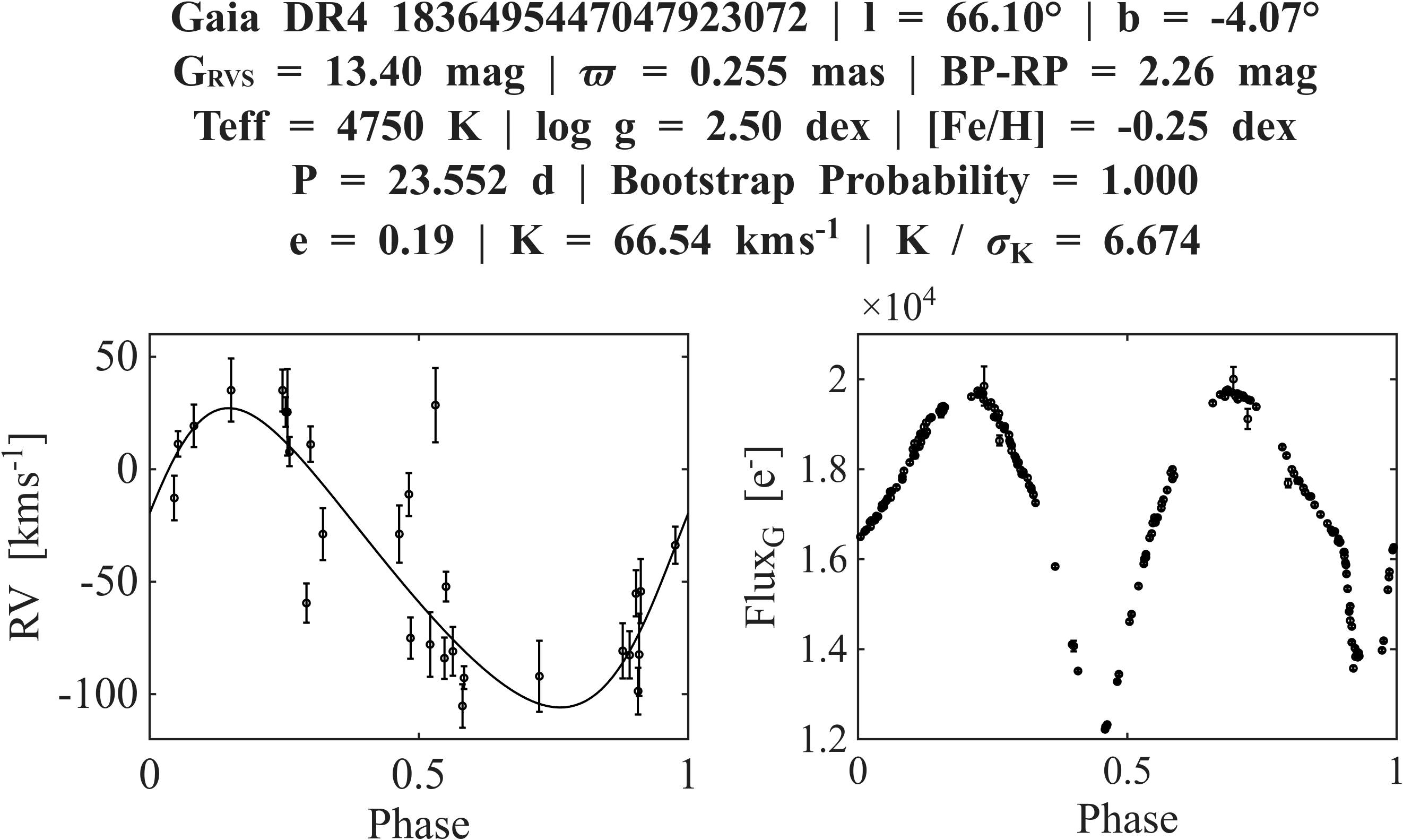} \vspace{0.2cm}    
    \includegraphics[width=0.48\linewidth]{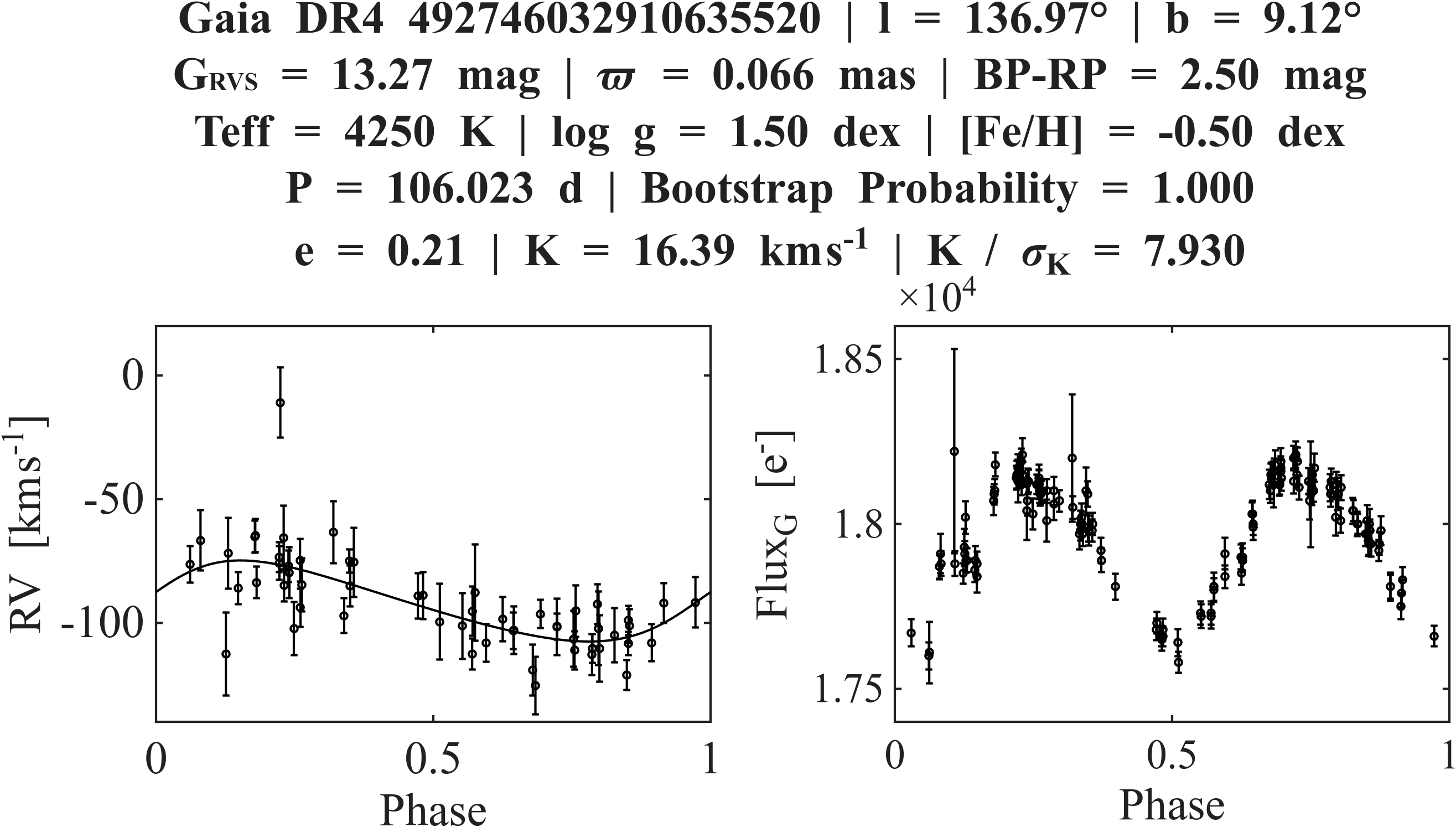}  \hspace{0.2cm}
    \includegraphics[width=0.48\linewidth]{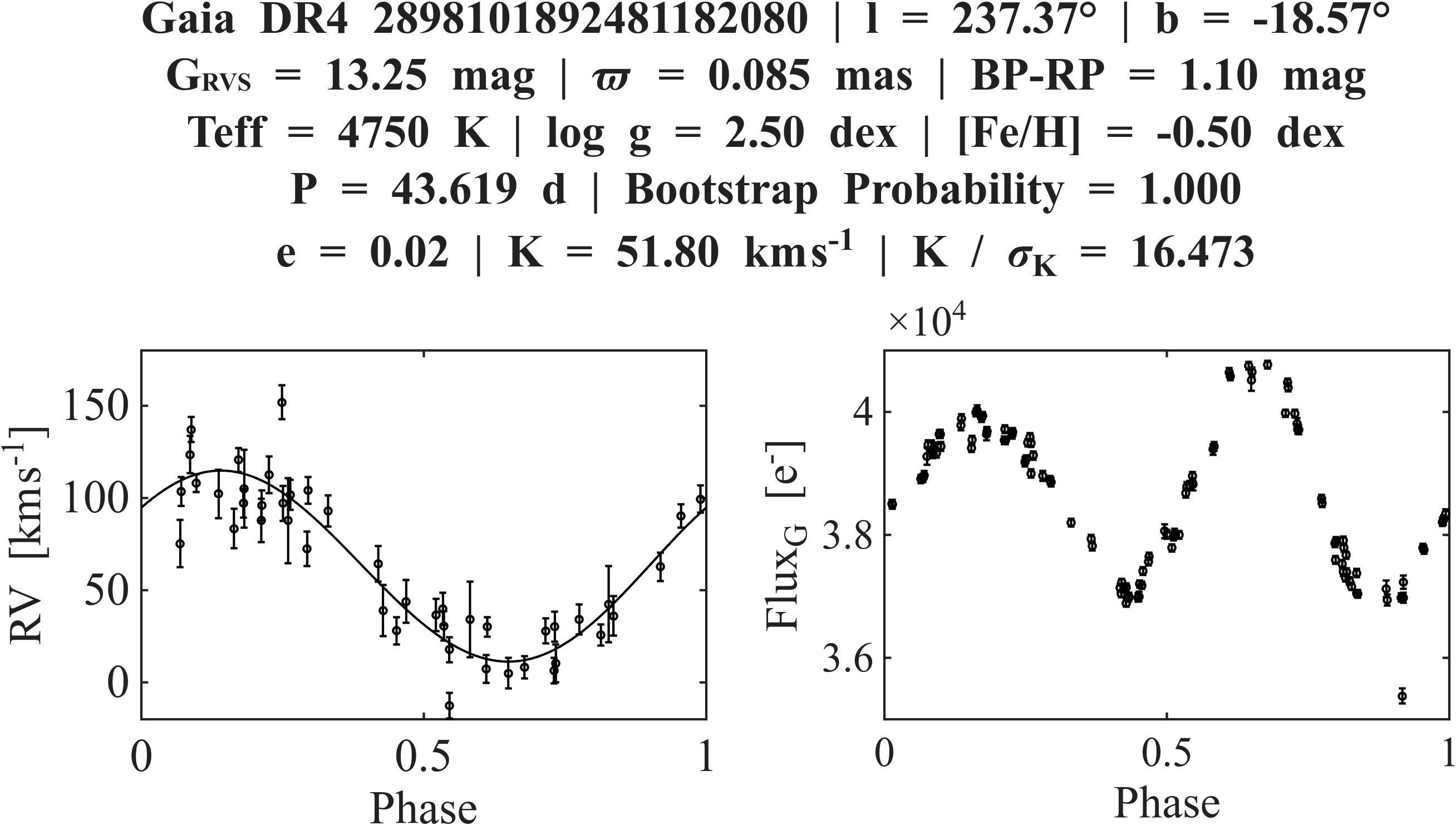}
    \caption{\label{fig:FaintSB1}Faint-end \texttt{SB1} solutions whose orbital periods are confirmed by photometry, resulting in the activation of flag 28 (\tabref{table:flag}). Source 5697588101744168064 lacks a CU7 variability classification, whereas sources 1836495447047923072, 492746032910635520 and 2898101892481182080 are classified by CU7 as an eclipsing binary (\texttt{EclipsingBinary}), a long-period variable (\texttt{LPV}), and an \texttt{RS CVn} variable, respectively.}
    \end{center}
\end{figure}

\begin{figure}[h!]
    \begin{center}
    \includegraphics[width=0.48\linewidth]{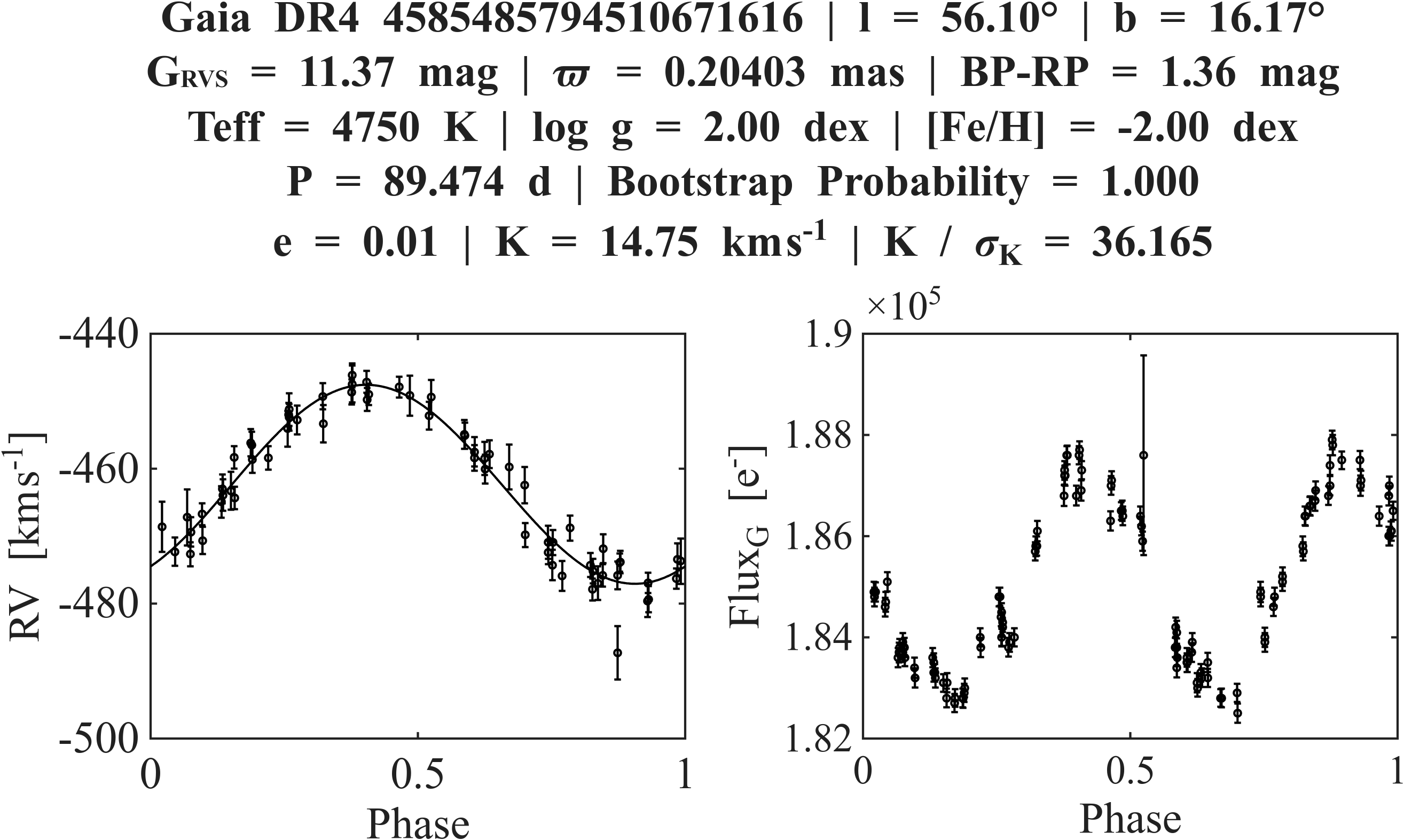} \hspace{0.2cm}
    \includegraphics[width=0.48\linewidth]{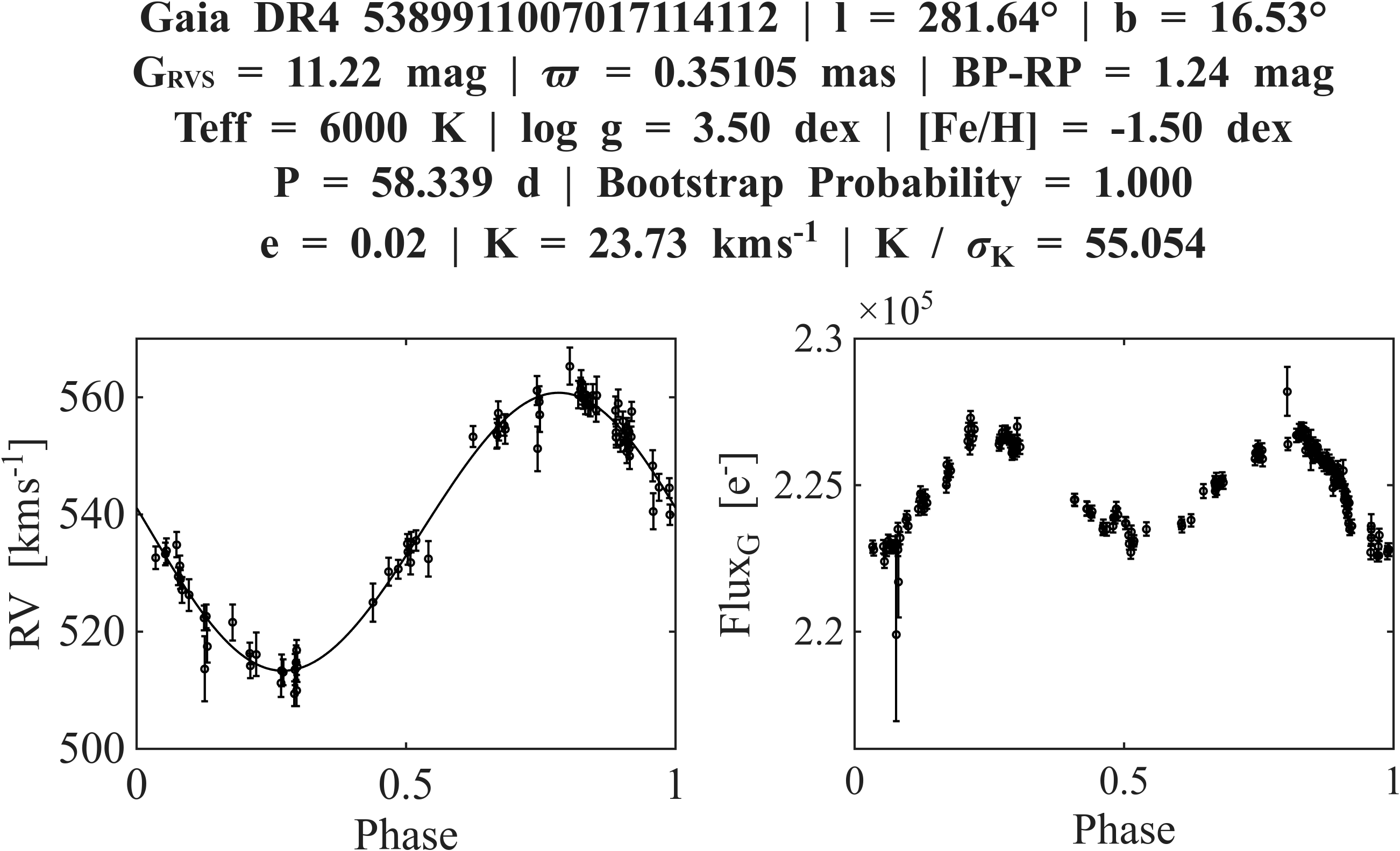}
    \caption{\label{fig:TrendLargeFM}Two high-radial-velocity \texttt{SB1} solutions accompanied by intrinsic photometric variability that activates flag 28 (\tabref{table:flag}); however, neither source possesses an assigned best classification type within CU7.}
    \end{center}
\end{figure}

\clearpage
\begin{figure}[h!]
    \begin{center}
    \includegraphics[width=0.44\linewidth]{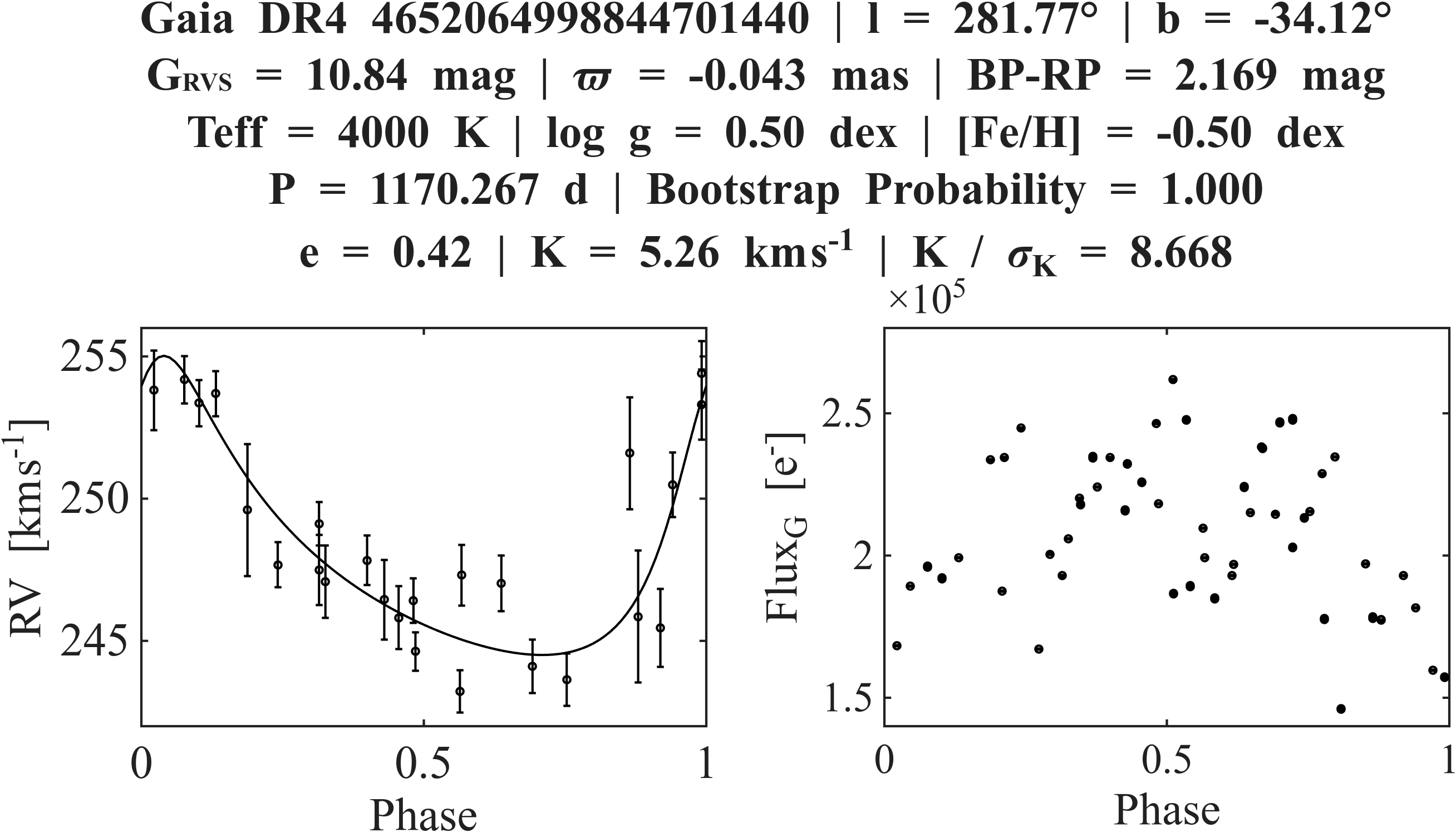} \hspace{0.5cm}  \vspace{0.2cm}
    \includegraphics[width=0.40\linewidth]{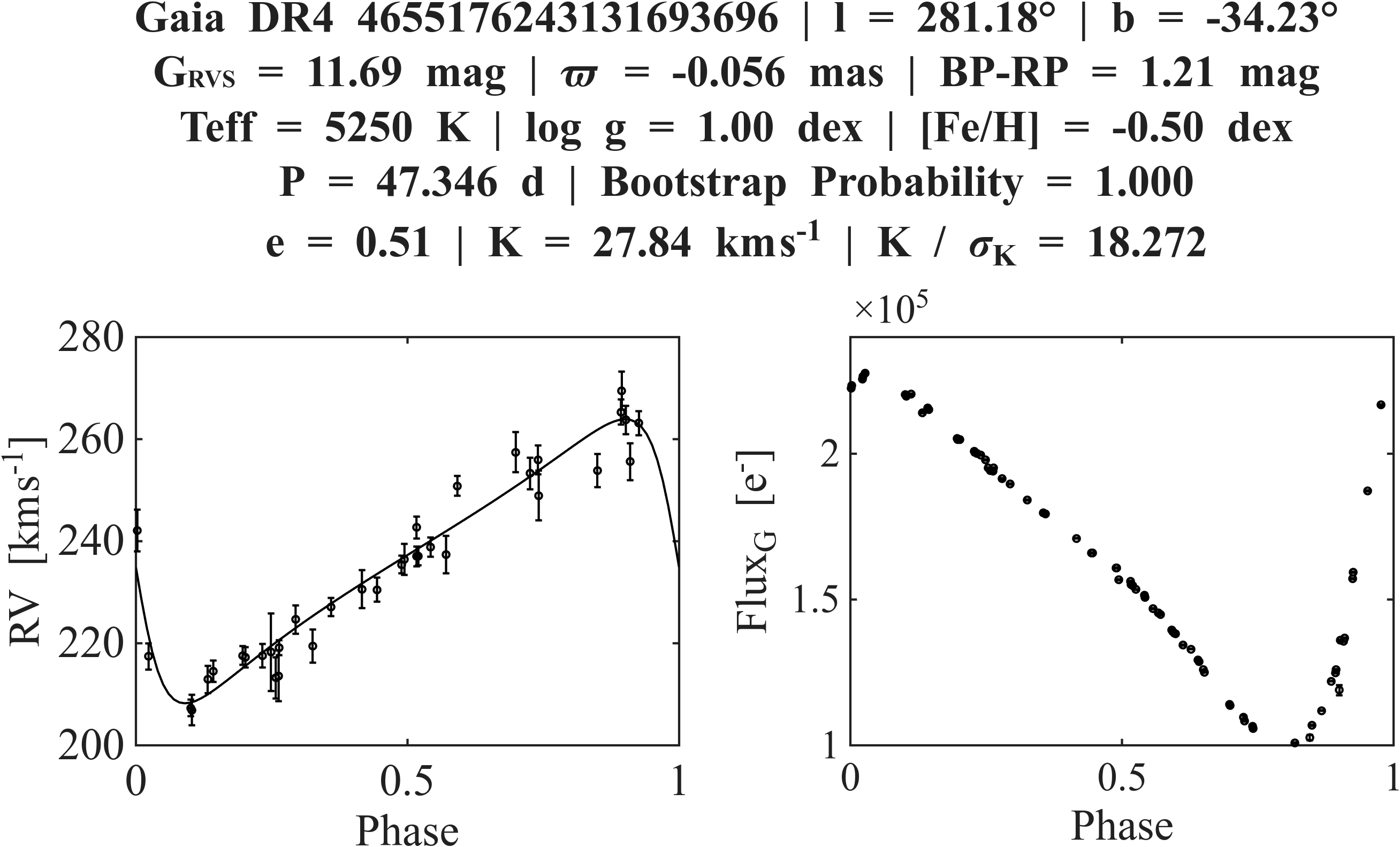}  \vspace{0.2cm}
    \includegraphics[width=0.44\linewidth]{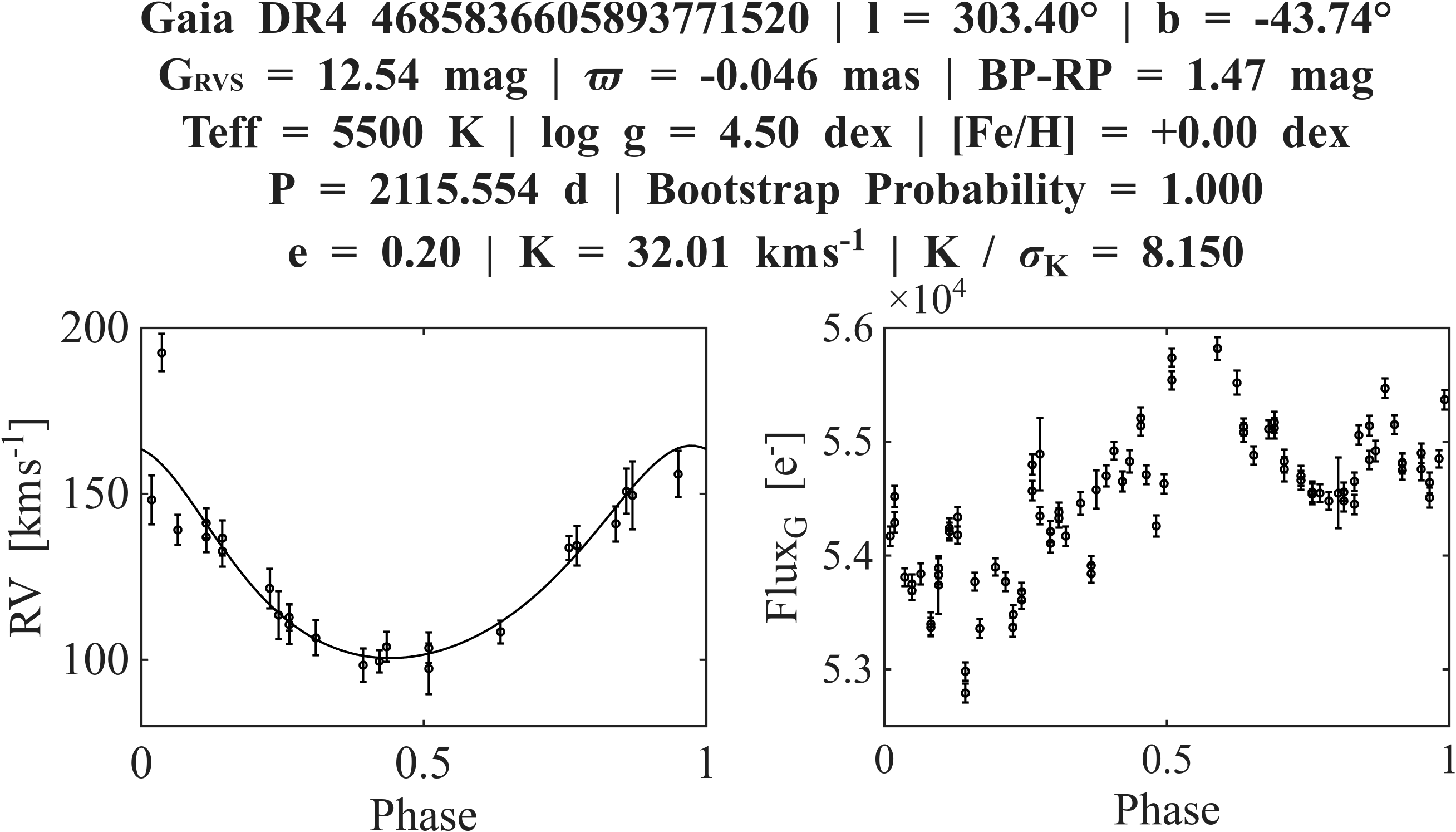}  \hspace{0.5cm}
    \includegraphics[width=0.44\linewidth]{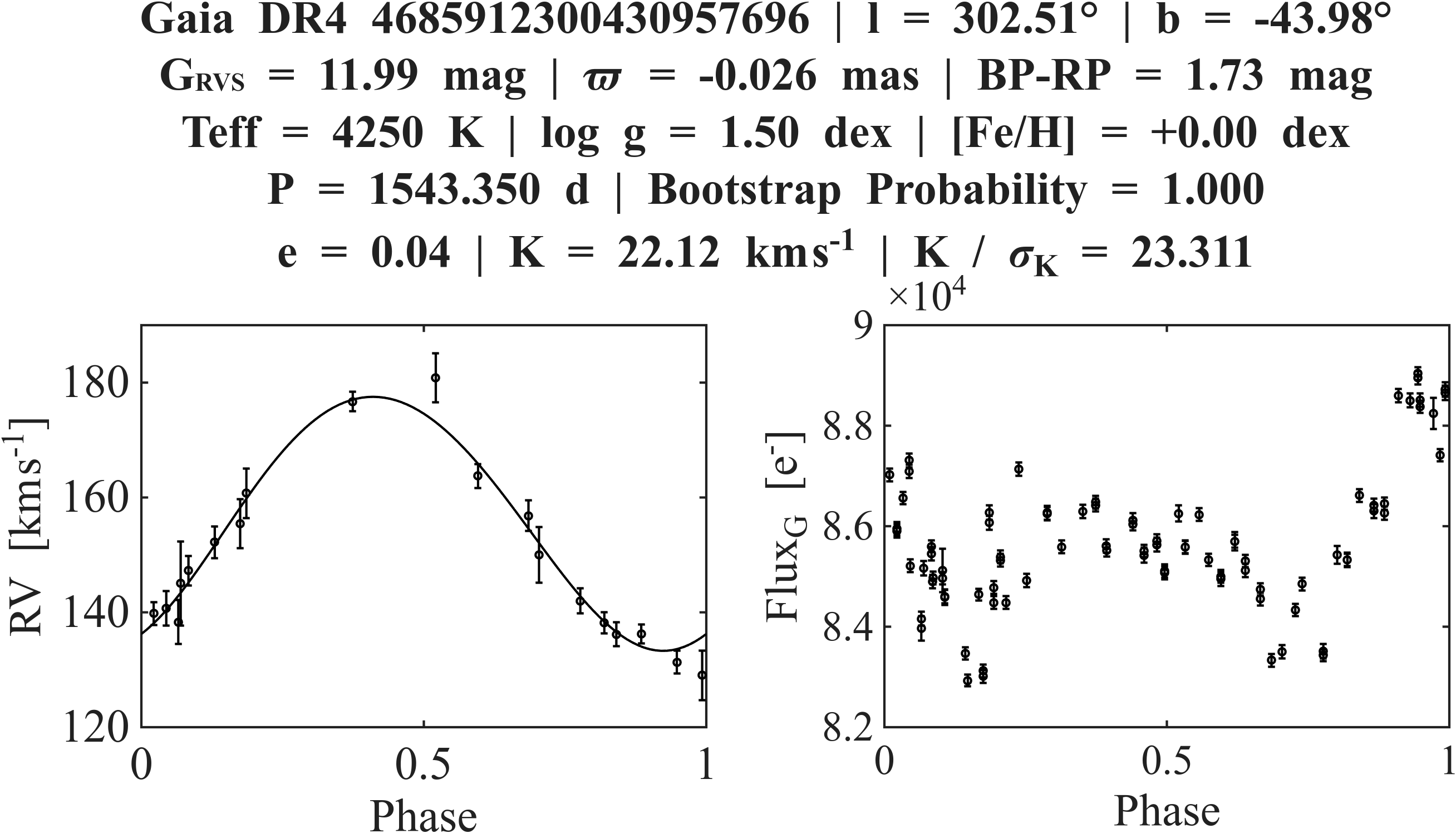}
    \caption{\label{fig:LMCSMCSB1}Top panels, from left to right: Sources \textsl{SP77 40-15} and \textsl{HD 269075} in the LMC. 
    {\bf{
    \textsl{SP77 40-15} is classified by CU7 as a long-period variable (\texttt{LPV}) whereas \textsl{HD 269075} is a classical \texttt{Cepheid} variable, not present in {\tt{vari\_cepheids}} and thus mistaken as an {\tt{SB1}}.}}
    Bottom panels, from left to right: \textsl{LIN 82} and \textsl{ISO-MCMS J005539.0-730850} in the SMC, both exhibiting ellipsoidal variability; among these, \textsl{ISO-MCMS J005539.0-730850} is classified as an \texttt{LPV} by CU7, whereas \textsl{LIN 82} lacks a CU7 classification. All of these sources are assigned flag 28 (\tabref{table:flag}) by our pipeline.}
    \end{center}
\end{figure}
\begin{figure}[h!]
    \begin{center}
    \includegraphics[width=0.43\linewidth]{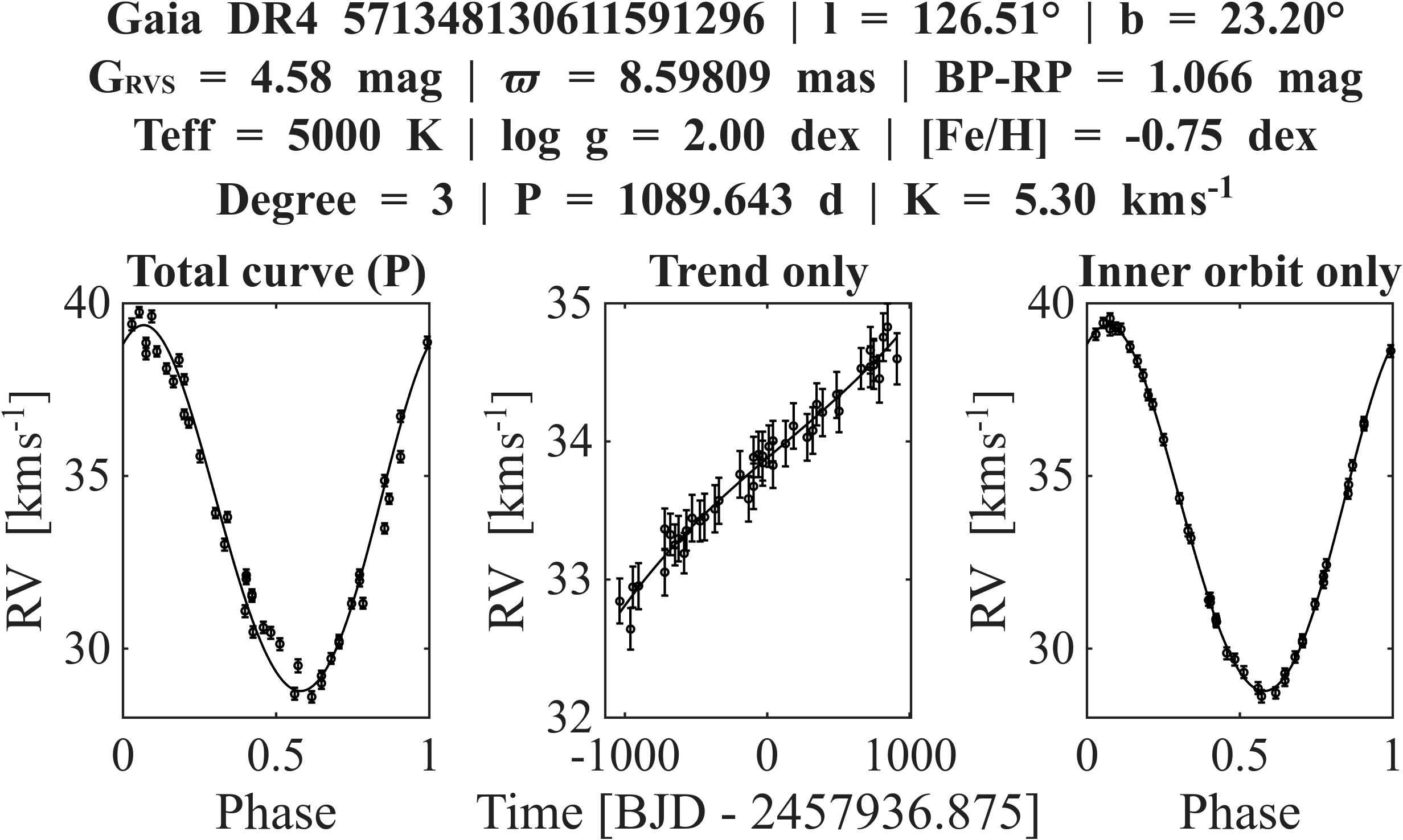} \hspace{0.5cm}  \vspace{0.2cm}
    \includegraphics[width=0.43\linewidth]{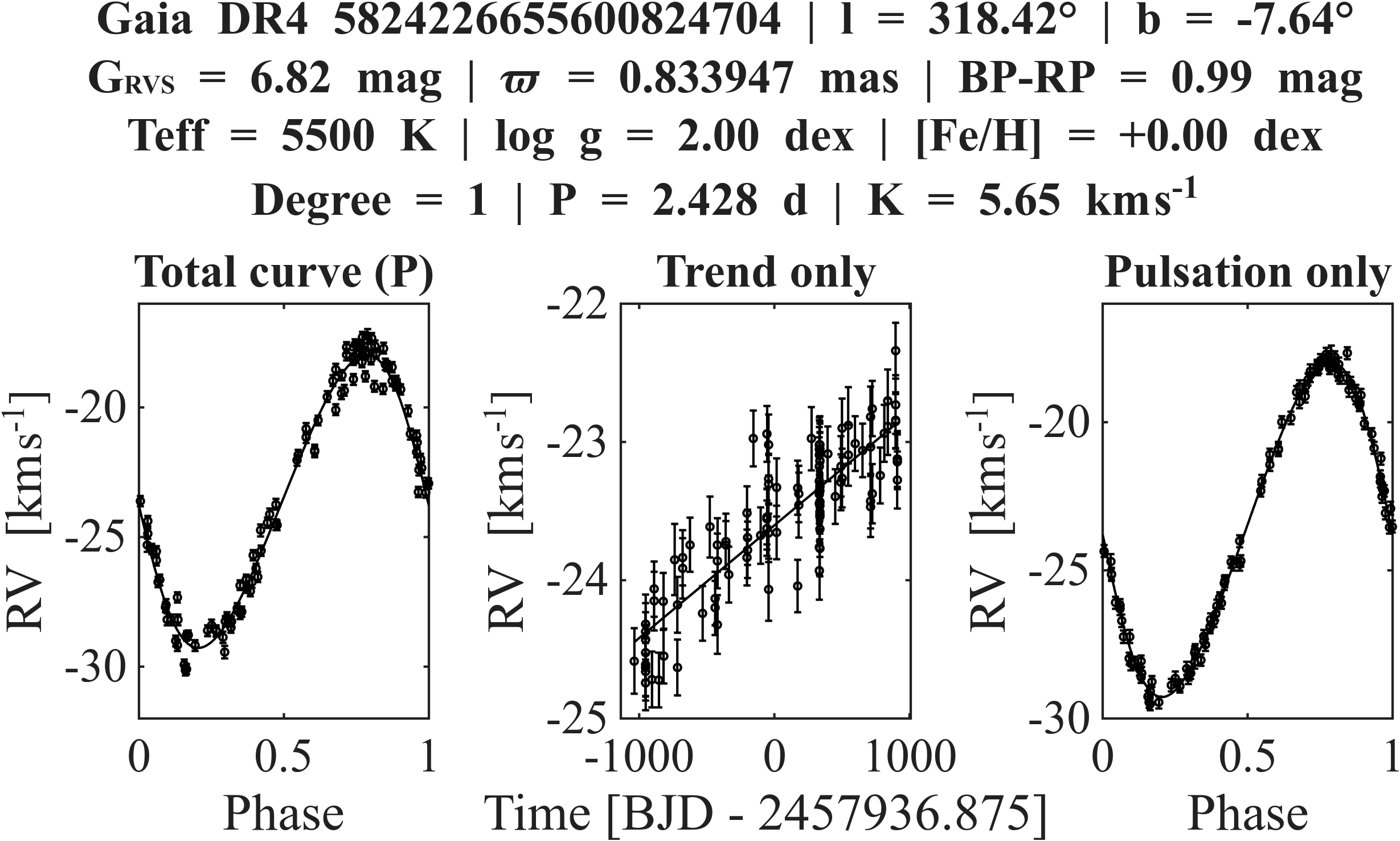}  \vspace{0.2cm}
    \includegraphics[width=0.43\linewidth]{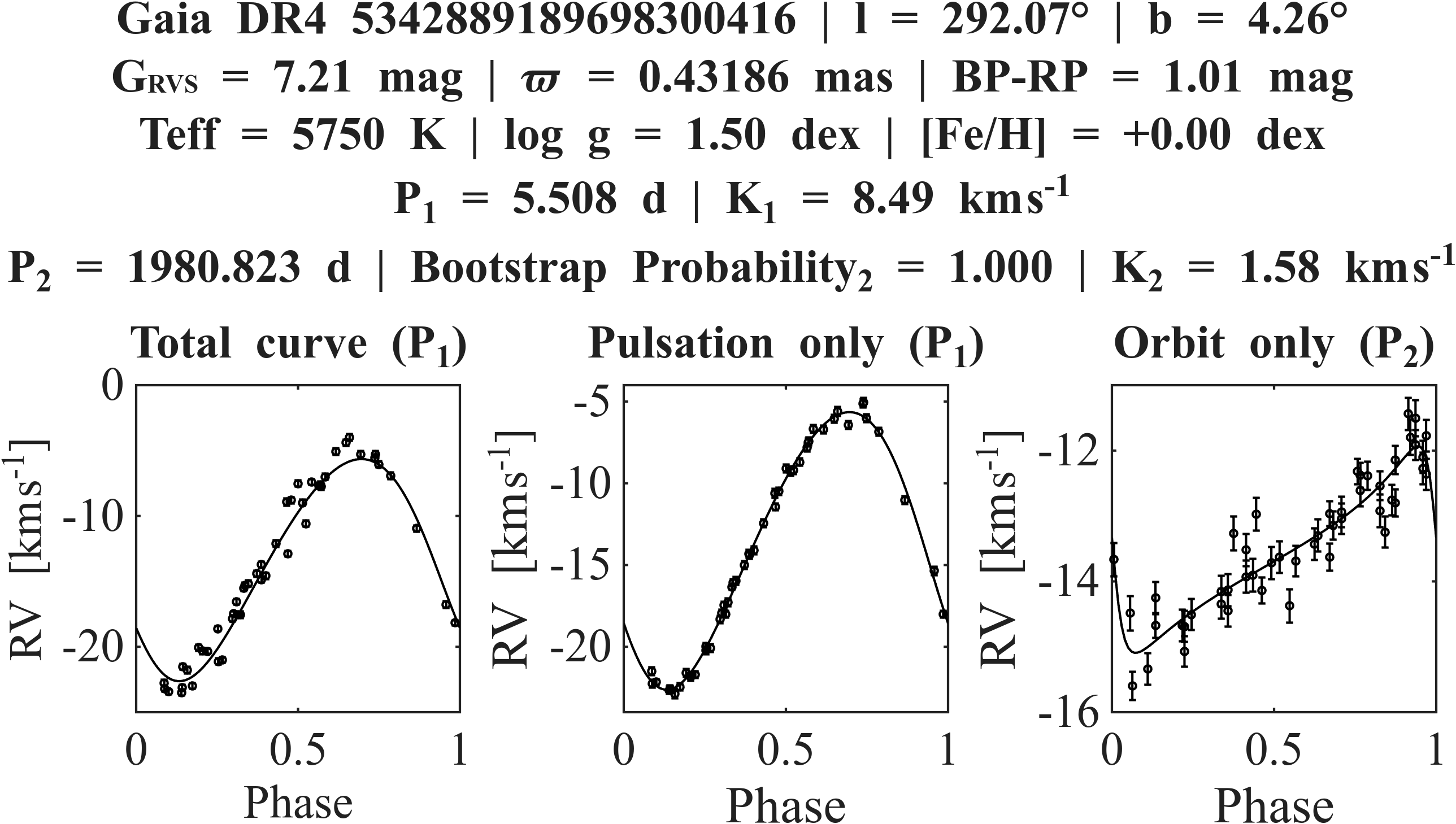} \hspace{0.5cm}
    \includegraphics[width=0.43\linewidth]{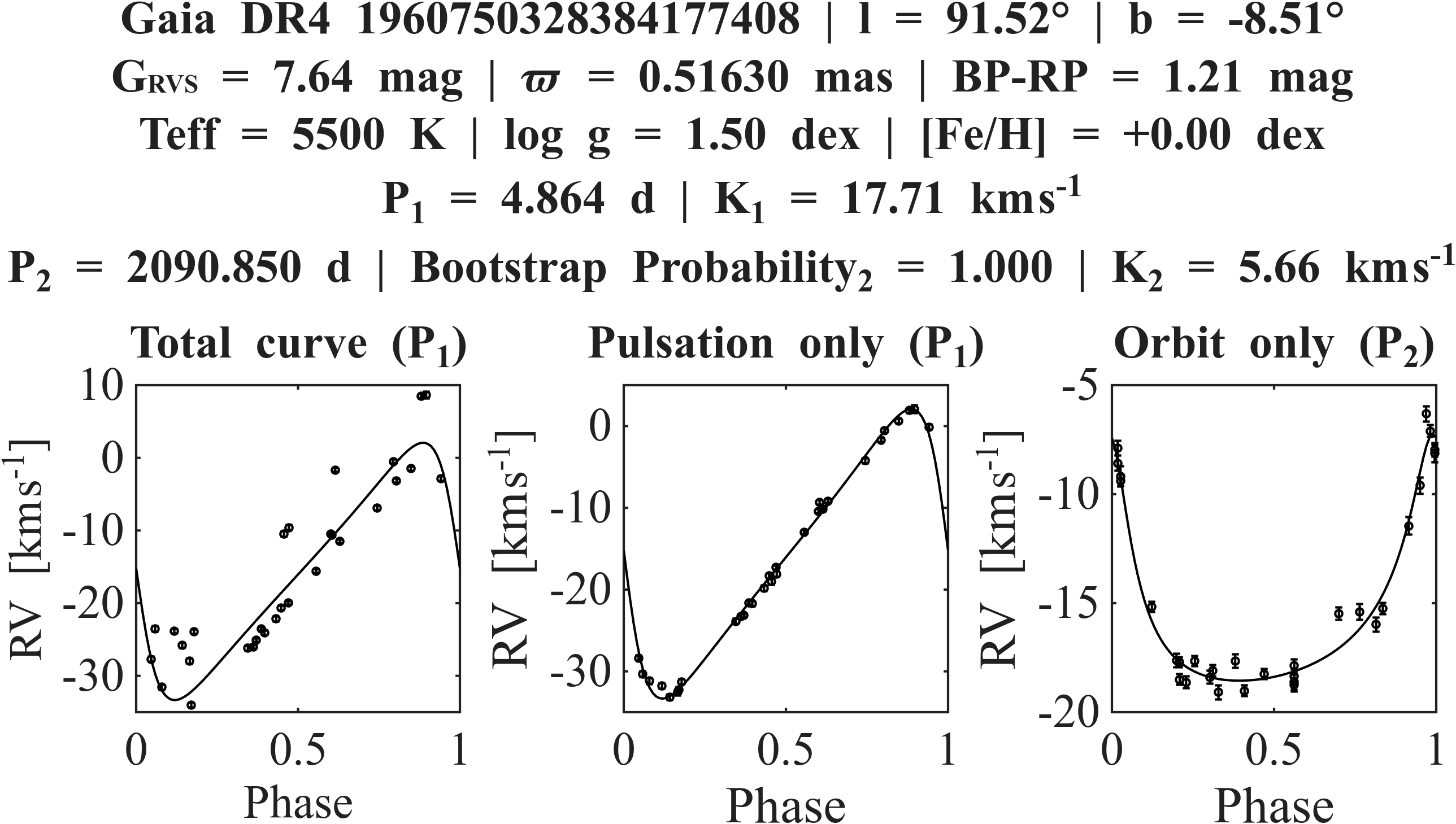}
    \caption{\label{fig:SB1TrendSB1AndPulsationSB1}Top panels, from left to right: \textsl{HD 20084} and \textsl{LR TrA} a \texttt{SB1TrendSB1} and a \texttt{PulsationTrendSB1} solutions respectively. The inner SB1 orbit of \textsl{HD 20084} aligns with the \texttt{Orbital} solution (period = 1102 $\pm$ 2) day. Bottom panels, from left to right: \textsl{V419 Cen} and \textsl{VZ Cyg} two \texttt{PulsationSB1} solutions. \textsl{VZ Cyg} is in good agreement with \citet{2008A&A...488...25G}.}
    \end{center}
\end{figure}


\clearpage

\begin{figure}[h!]
    \begin{center}
    \includegraphics[width=0.48\linewidth]{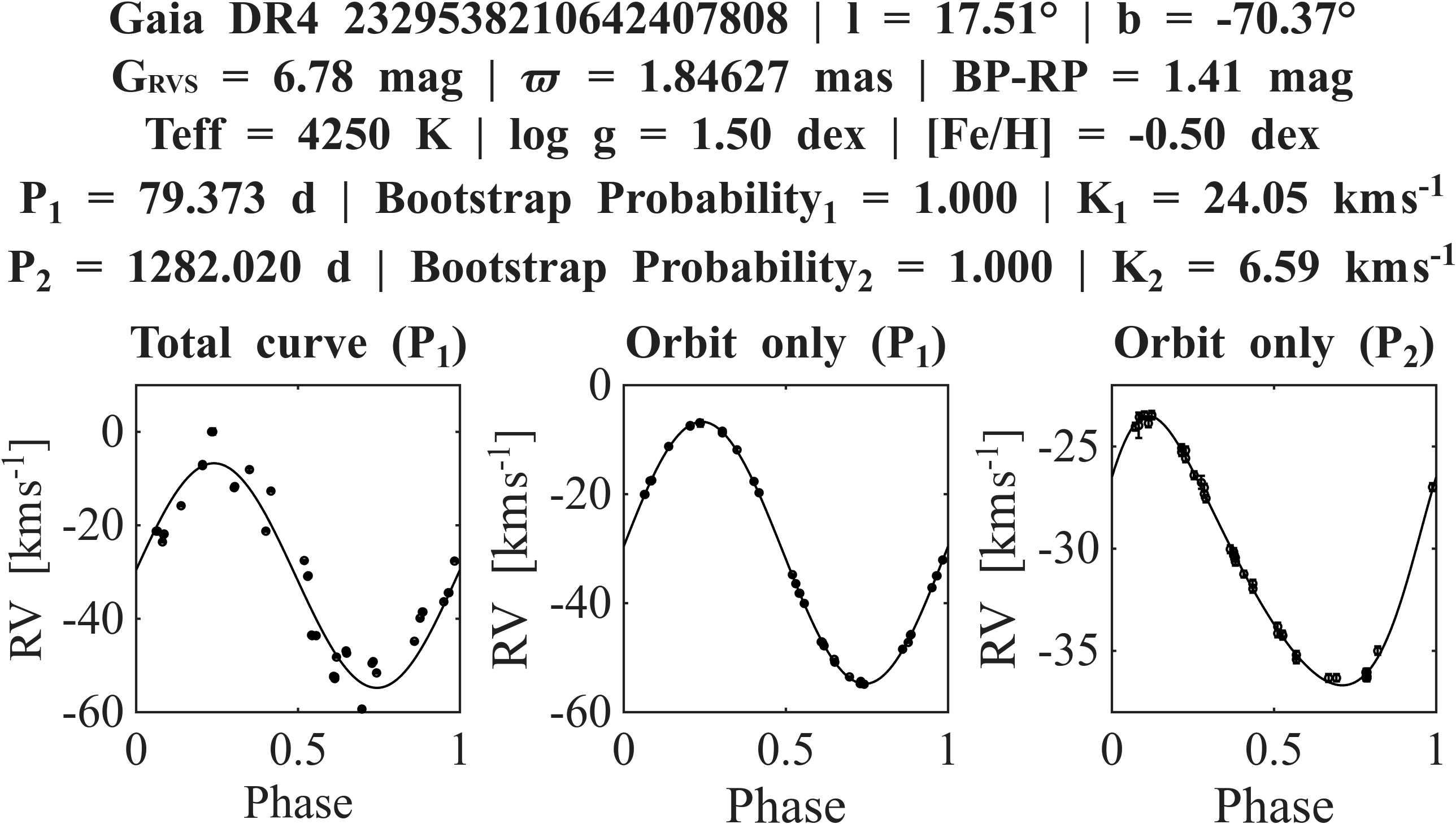} \hspace{0.2cm}  \vspace{0.2cm}
    \includegraphics[width=0.48\linewidth]{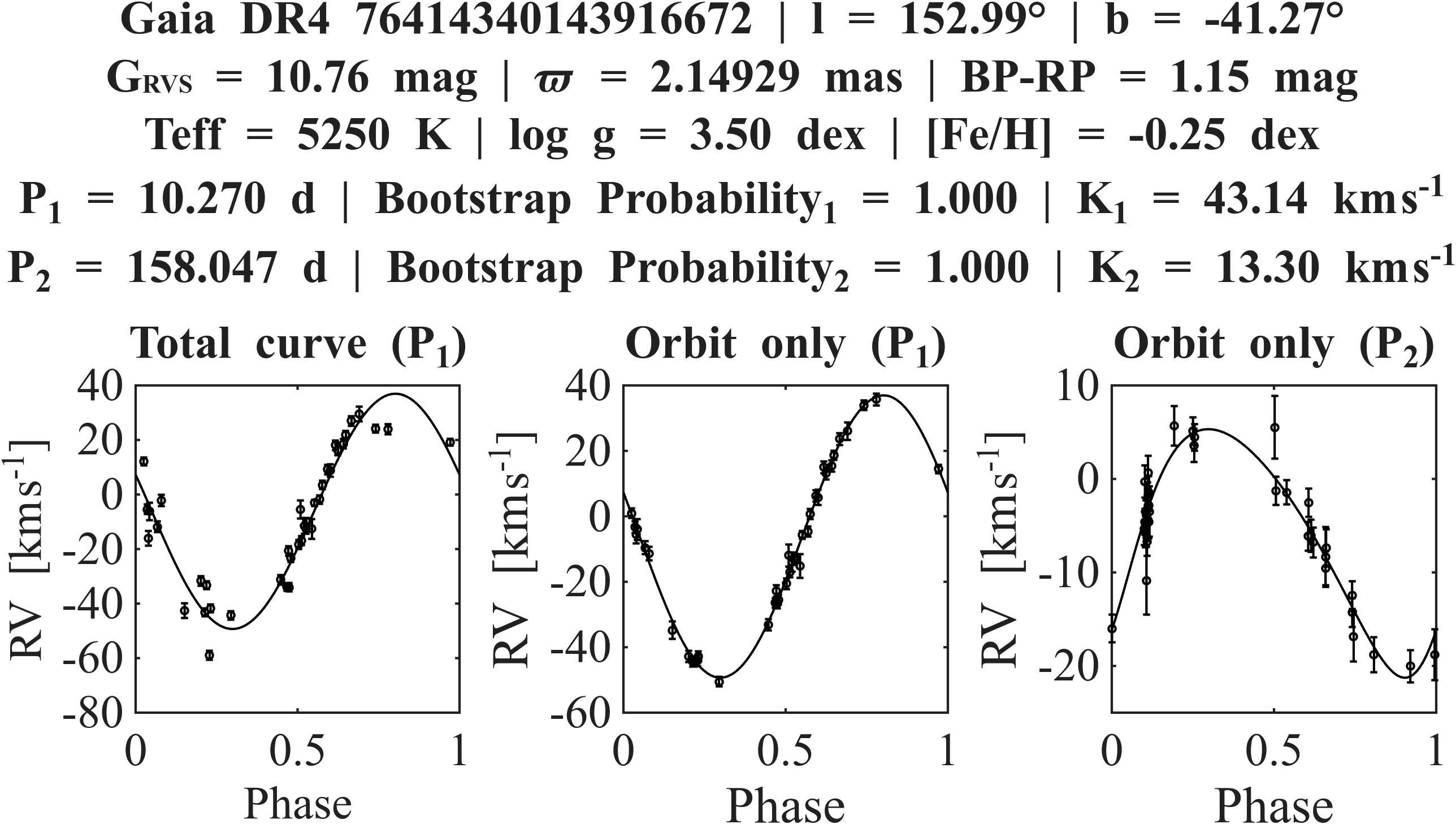}  \vspace{0.2cm}
    \includegraphics[width=0.48\linewidth]{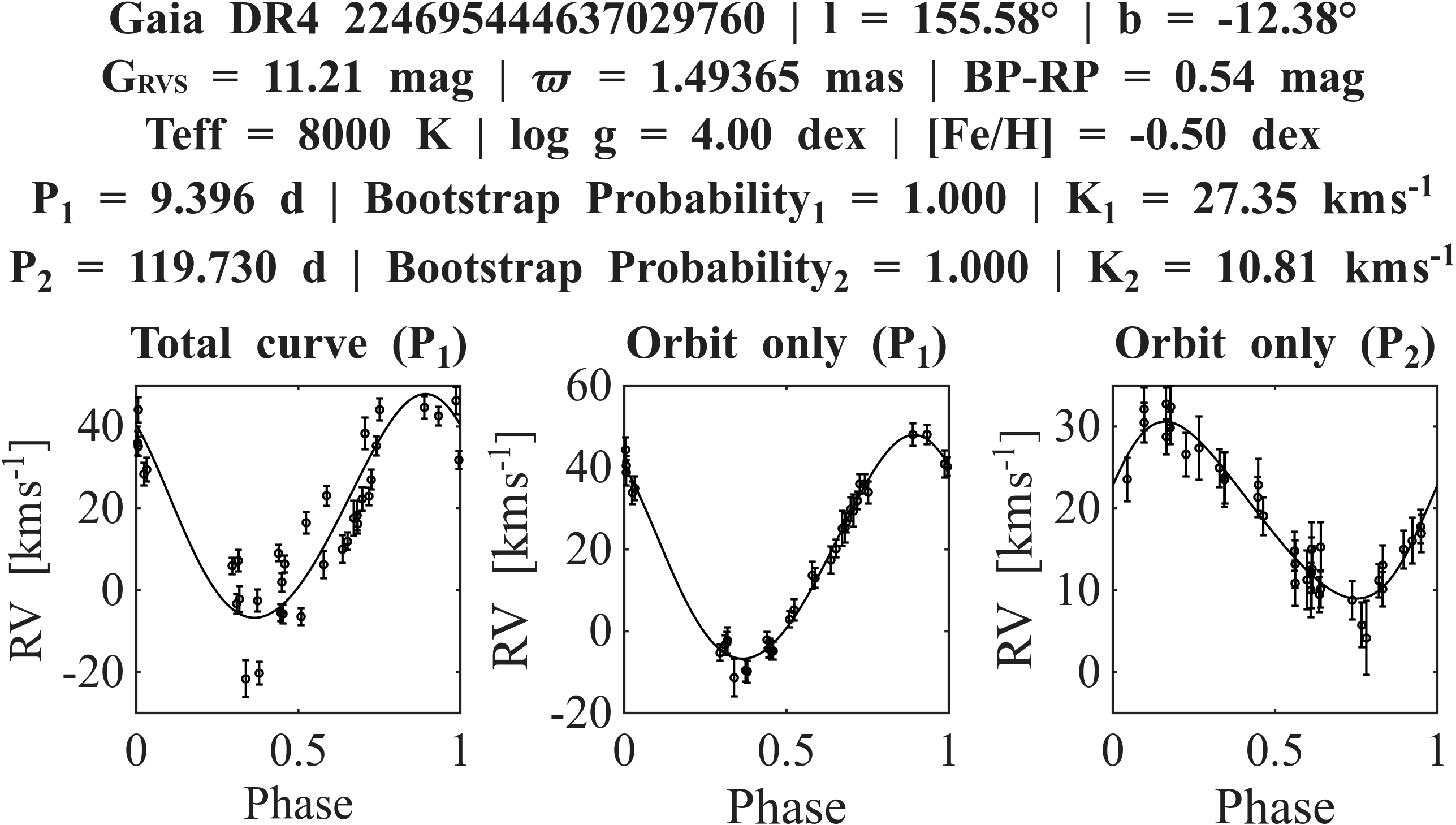} \hspace{0.2cm}  \vspace{0.2cm}
    \includegraphics[width=0.48\linewidth]{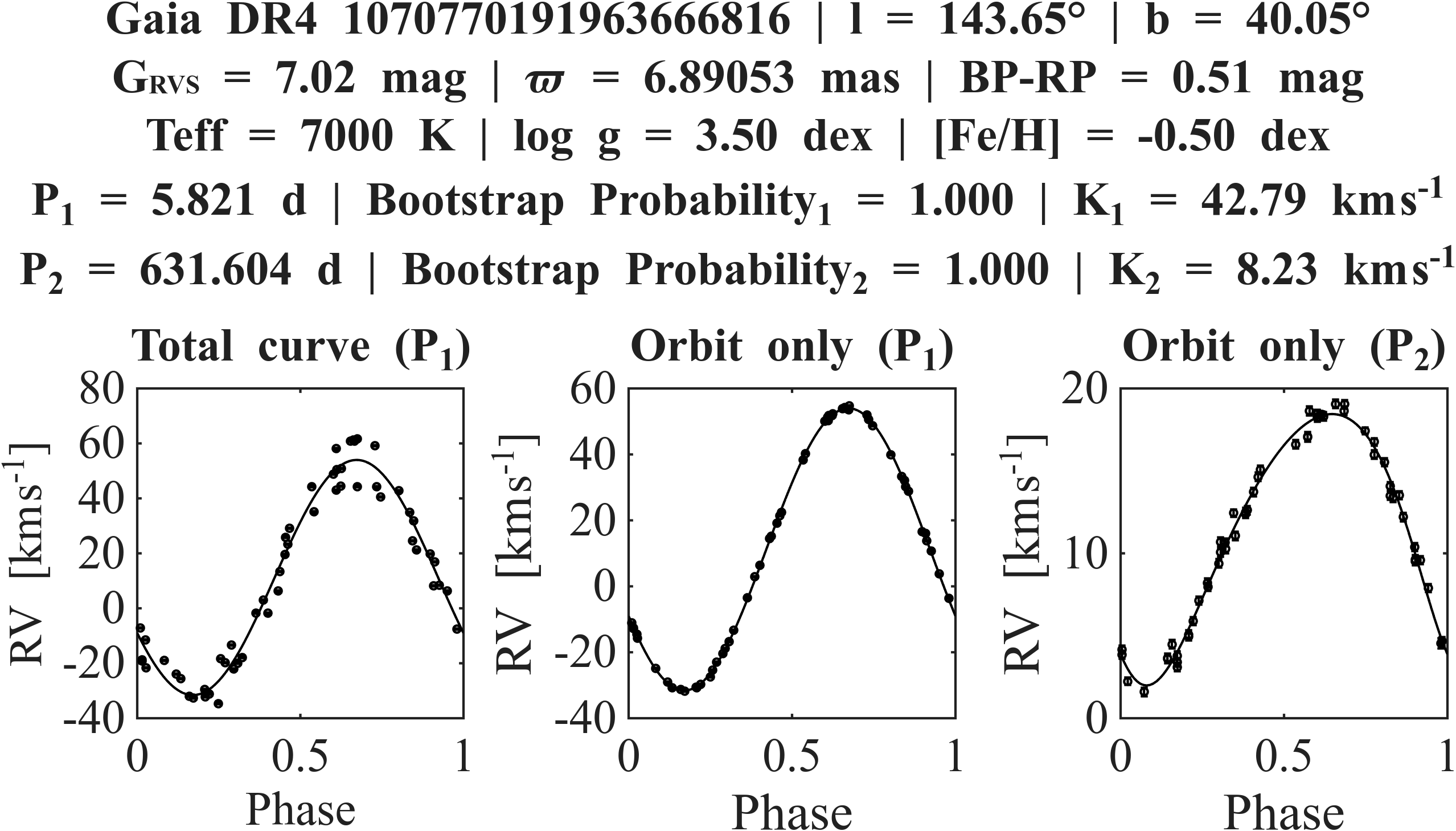}  \vspace{0.2cm}
    \includegraphics[width=0.48\linewidth]{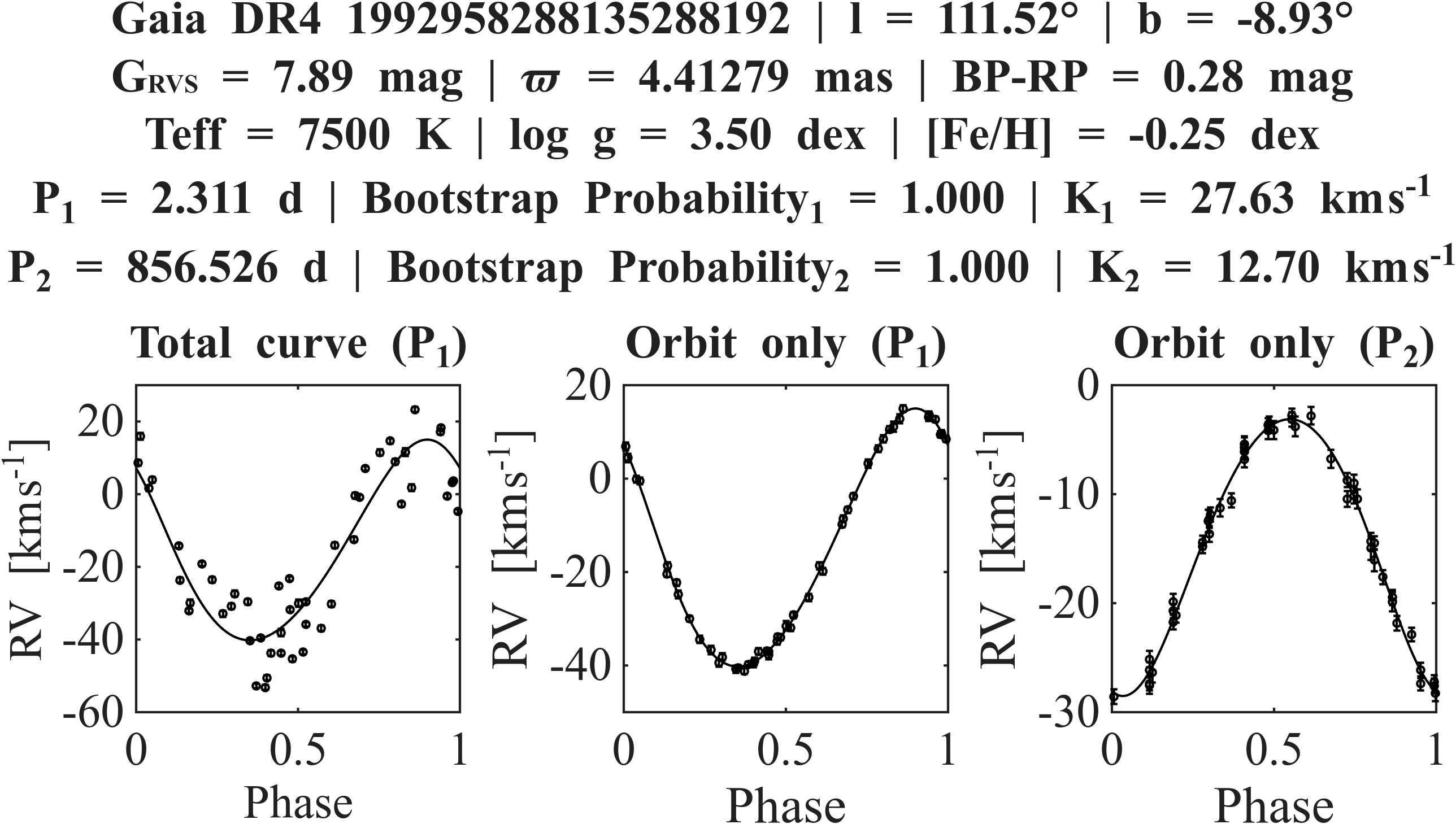} \hspace{0.2cm}  \vspace{0.2cm}
    \includegraphics[width=0.48\linewidth]{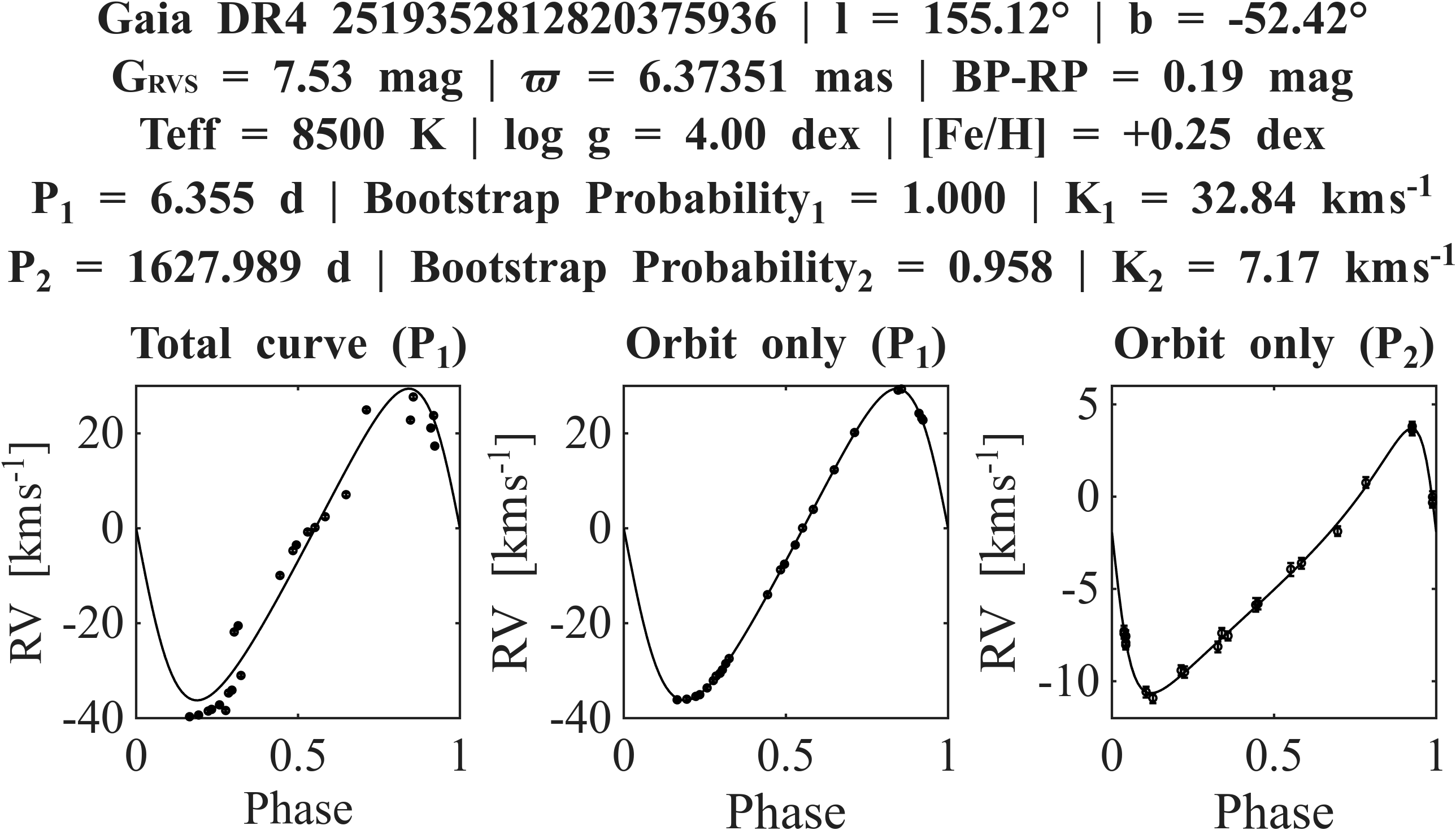}  \vspace{0.2cm}
    \includegraphics[width=0.48\linewidth]{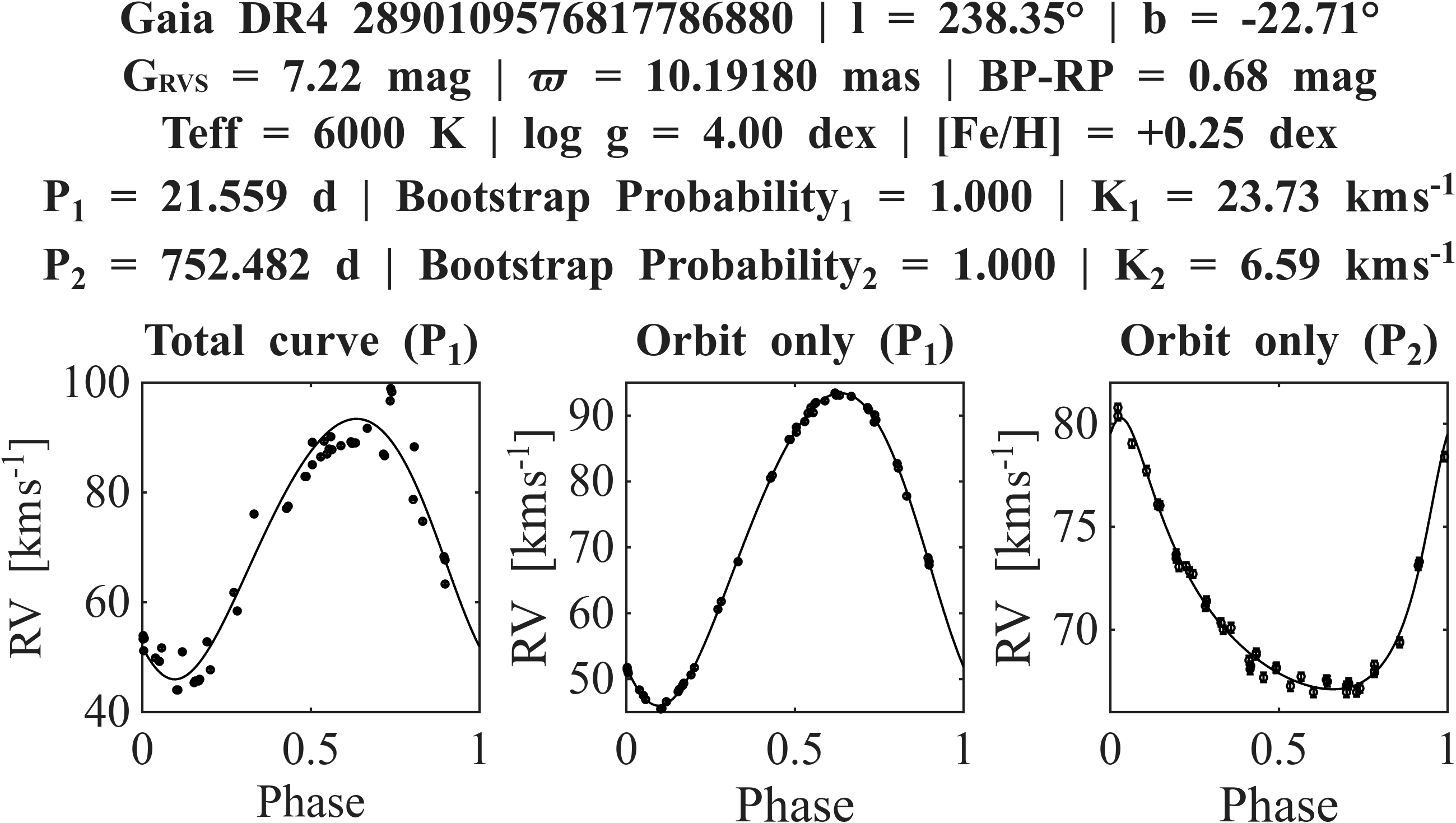} \hspace{0.2cm}
    \includegraphics[width=0.48\linewidth]{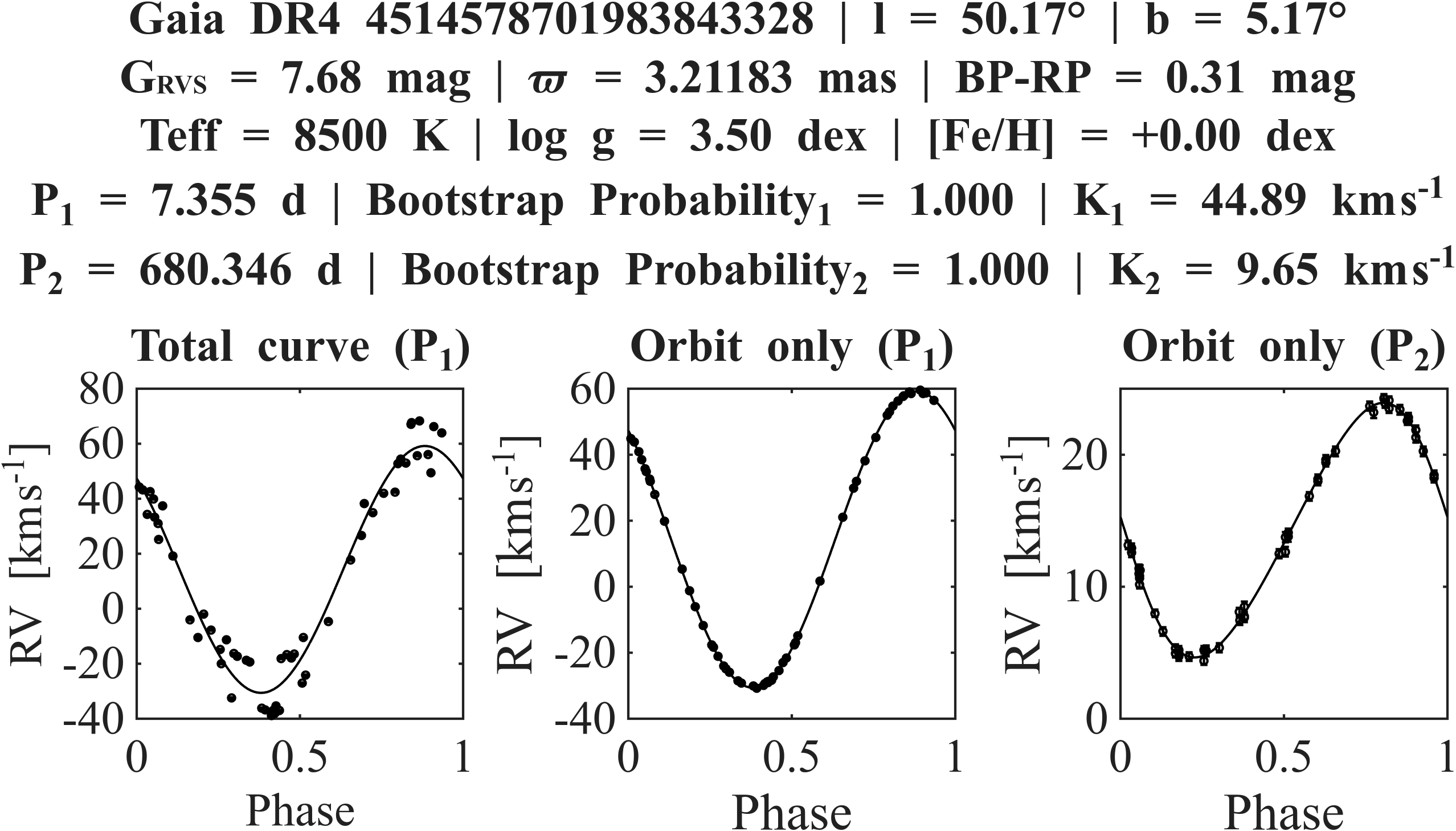} 
    \caption{\label{fig:EGSB1SB1examples}Illustrative examples of single-lined spectroscopic triple systems (\texttt{SB1SB1}). For each source, the left panel displays the initial fit to the original RV time series, with data points centred on their uncertainty bars and the solid line denoting the baseline fit. The middle panel depicts the global fit of the final model to the RV data after correction for the secondary component. The right panel shows the final fit of the secondary model applied to the residuals of the primary fit. The residuals in both the middle and right panels show good consistency with the expected uncertainties.}
    \end{center}
\end{figure}

%
%
%
%
%
%
\clearpage
\twocolumn

\section{Notable objects}
\label{sec:notable}
\subsection{Dormant black-holes (BH) and exoplanet candidates}
In addition to Gaia BH2 (which features an uncombined yet compliant \texttt{SB1} and \texttt{Orbital} solution)
and Gaia BH3 (an \texttt{AstroSpectroSB1} solution, after initially being 
{\bf{in DR3}}
a \texttt{TrendSB1} owing to its long orbital period), the newly \gdr{4} catalogue 
of dormant black holes includes three more \texttt{AstroSpectroSB1} systems and one new short period SB1 solution \citep{DR4-DPACP-225}.

At the low-mass end, the \gdr{4} candidate exoplanet catalogue features 11 previously known systems, comprising 3 AstroSpectroSB1 and 8 SB1 solutions, alongside 4 newly identified AstroSpectroSB1 and 36 SB1 solutions \citep{DR4-DPACP-292}.

\begin{figure}[h!]
    \begin{center}
    \includegraphics[width=0.95\linewidth]{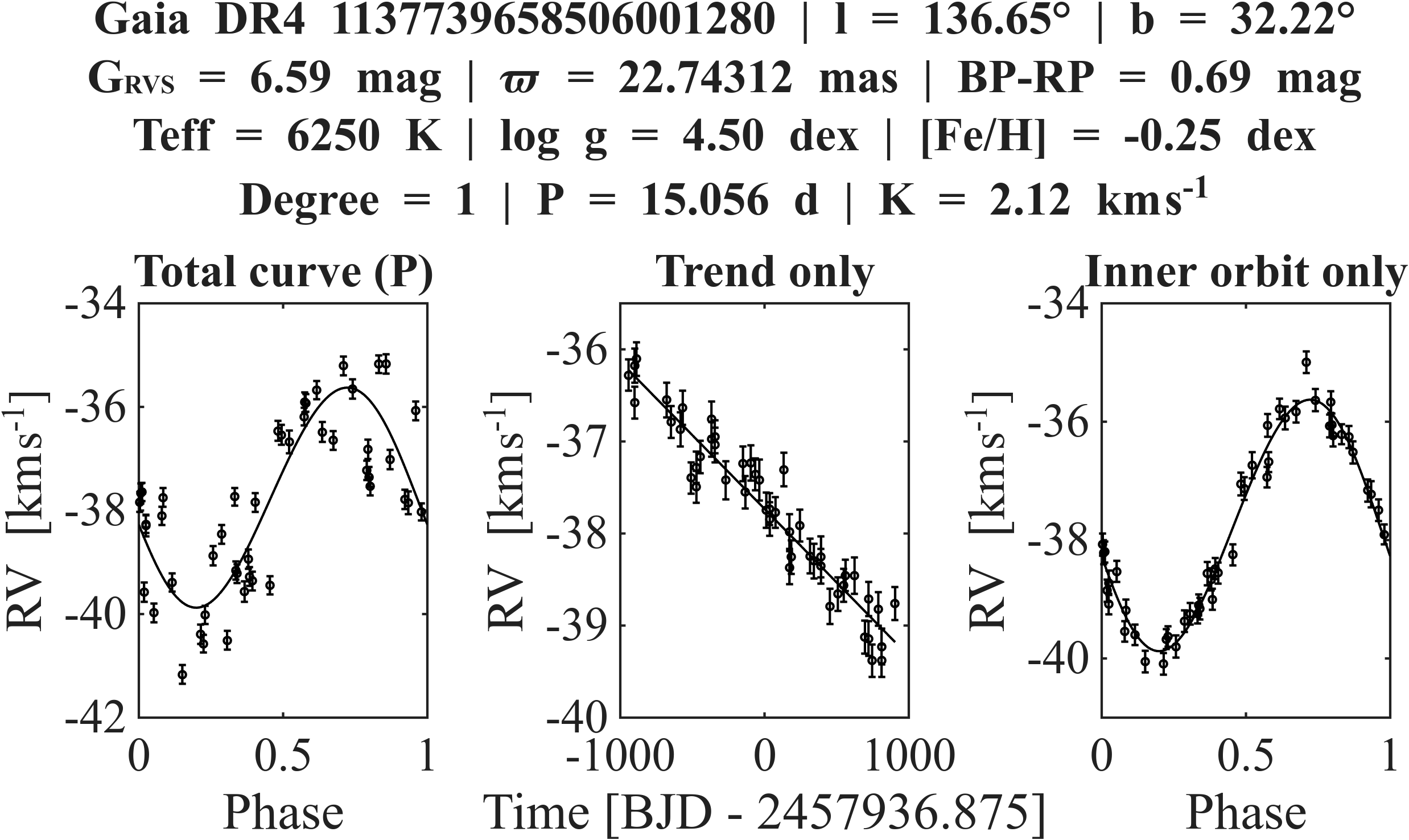}
    \caption{\label{fig:SB1TrendSB1_Planet}The \texttt{SB1TrendSB1} solution of \textsl{HD 71827}. The inner SB1 orbit is compliant with a low mass companion of 28 M$_\mathrm{Jup}$.}
    \end{center}
\end{figure}

\figref{fig:SB1TrendSB1_Planet} displays the \texttt{SB1TrendSB1} solution of \textsl{HD 71827}, revealing an inner SB1 orbit that indicates a substellar companion with a minimum mass of 28 M$_\mathrm{Jup}$. The host star's dereddened colour index ($BP - RP = 0.69$) and absolute magnitude ($M_G = 3.97$), has a primary mass of 1.1 M$_\odot$ in \texttt{nss\_masses} table \citep[][Sect. 11.9.2]{2026gdr4.reptE..11A}. It aligns closely with an F8V spectral type with an expected $M_G$ = 3.90 from \citet{Pecaut2013}, thereby confirming the absence of a hidden bright companion in the system. This solution is omitted from the \gdr{4} candidate exoplanet catalogue owing to a competing \texttt{OrbitalAlternativeJerk} solution yielding a 6.7 day spurious period.

\subsection{Triple systems}
\begin{figure}[h!]
    \begin{center}
    \includegraphics[width=0.95\linewidth]{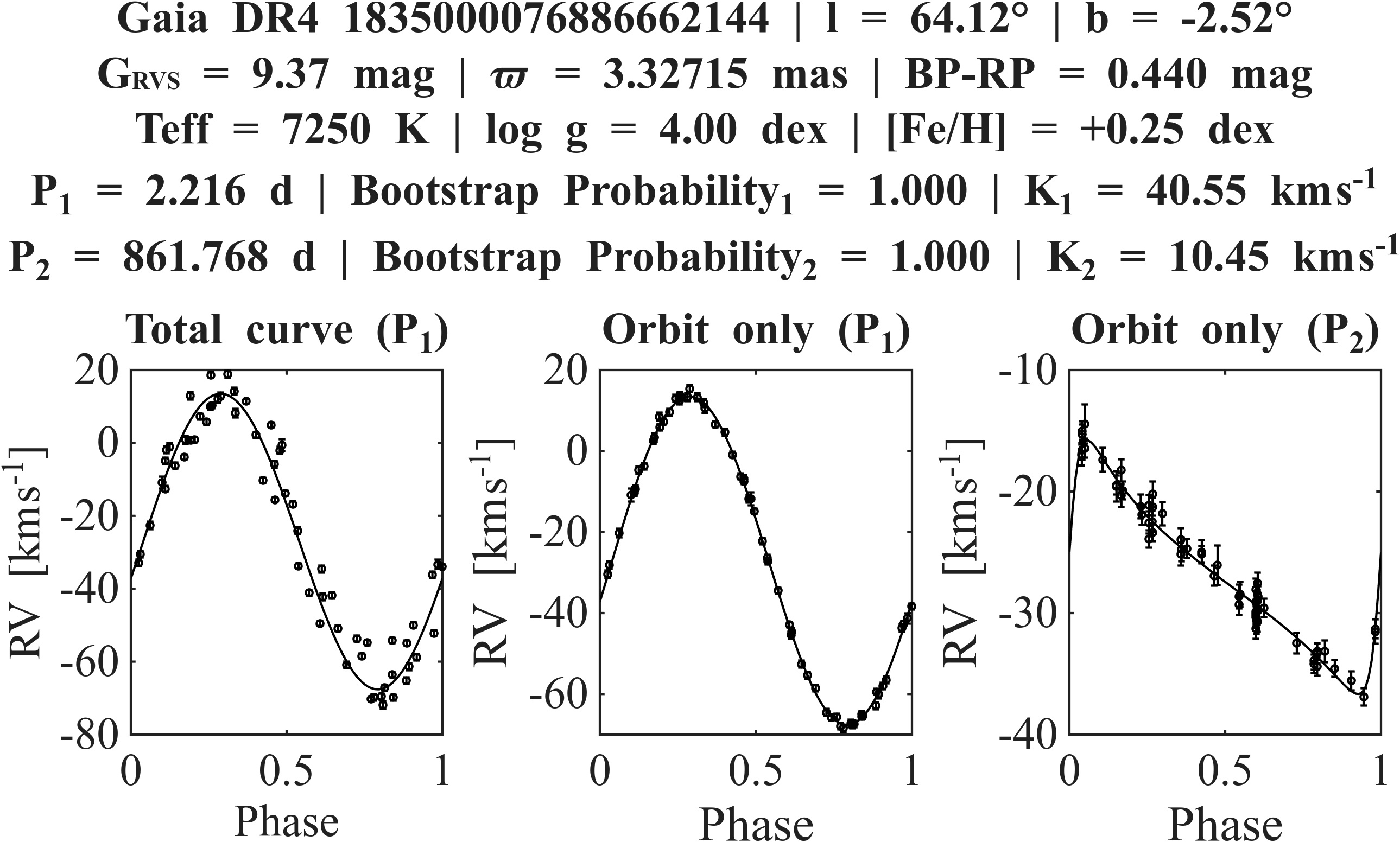}
    \caption{\label{fig:EGSB1SB1good}.The \texttt{SB1SB1} solution of \textsl{HD 339390} with an inner and outer periods of 2.216 and 862 day, respectively.}
    \end{center}
\end{figure}

Unlike DR3, which published solutions exclusively for the {\tt{SB1}} and {\tt{TrendSB1}} classes, 
DR4 incorporates an expanded set of models (see \secref{sec:underlyingmodel}). 
The most notable addition is the {\tt{SB1SB1}} class, 
the content of which is illustrated in this section using the example from \figref{fig:EGSB1SB1good}.

This example begins with an initial {\tt{SB1}} model fit displayed in the left panel, 
where non-random, prominent residuals are clearly visible. 
After subtracting this first model from the time series, a secondary fit is performed on the corrected data. 
In the example presented here, the secondary model is also of the {\tt{SB1}} type. 
Subsequently, a simultaneous global {\tt{SB1SB1}} fit (combining both the primary and secondary models) 
is executed using the method detailed in \secref{ssec:cu4nss_spectro_sb1sb1}.

The right panel of \figref{fig:EGSB1SB1good} displays the final secondary model alongside 
data points corrected for the primary model variations. Conversely, the middle panel shows the final primary 
model fitted to the radial velocities (RVs) after correction for the final secondary model. \\
More examples are illustrated in \figref{fig:EGSB1SB1examples}. These {\tt{SB1SB1}} systems feature a single spectrum exhibiting two distinct periodicities, 
indicating that the majority of these objects are triple-star systems.

\begin{figure}
    \begin{center}
    \includegraphics[width=0.95\linewidth]{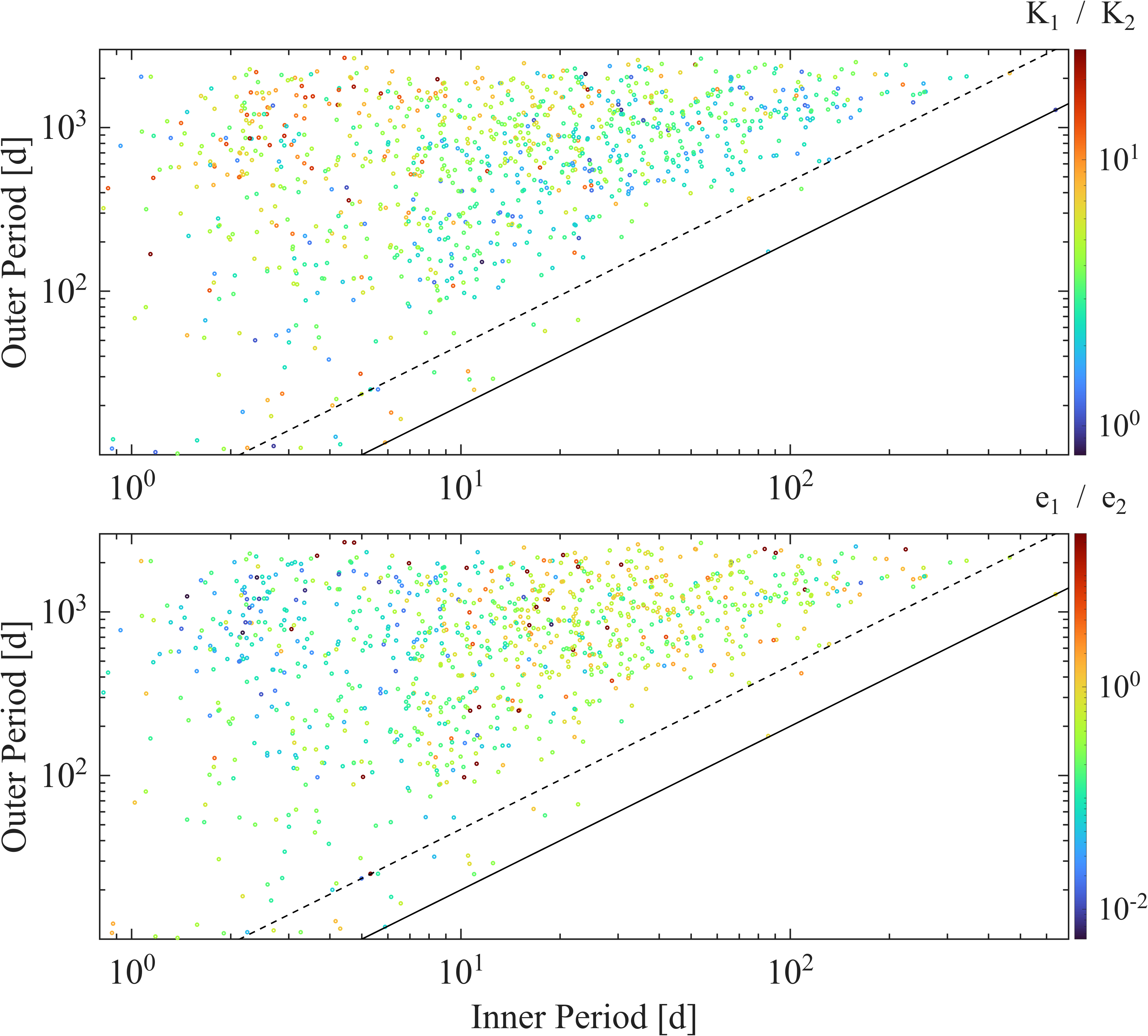}       
    \caption{\label{fig:SB1SB1_Scatter_RatioPeriods}The relation between the inner period and the outer period
    for all the objects part of the {\tt{SB1SB1}} class in DR4. The solutions are colour coded by the ratio 
    of their semi amplitudes $K_1 / K_2$ and eccentricities $e_1 / e_2$ in the top and bottom panel, respectively. The black line represents the
    (1\,:\,2) period ratio resulting from filter 21 in \tabref{table:cu4nss_du434_sb1_filter_list},  while the dotted black line shows the ratio 4.7 supposed to represent the typical stability limit \citep[see Fig.\,7 of][]{2018ApJS..235....6T}.}
    \end{center}
\end{figure}

The triple systems are very important to constrain evolutionary models 
as well as formation scenarii. A very discriminant point is the relation
between the two periods and the related possibility to have a
stable hierarchical triple system. In \figref{fig:SB1SB1_Scatter_RatioPeriods},
we plot the shorter (inner) period as a function of the longer (outer) 
period. In the zone defined by our {\tt{SB1SB1}} DR4 sample, it is 
immediately evident that the amount of objects is larger than the amount 
known before {\sl{Gaia}} (compare for example with Fig.\,7 of
\citet{2018ApJS..235....6T} which was based on the Multiple Star Catalogue
before {\sl{Gaia}}).

%
%
%
%

%

\end{appendix}
\end{document}

%% file: macros.tex
\def\comments{true}

\ifx\comments\undefined
\def\PP#1{}
\def\AJ#1{}
\def\EC#1{}
\def\CB#1{}
\def\TM#1{}
\def\JS#1{}
\def\FA#1{}
\def\LE#1{}
\def\AB#1{}
\def\LE#1{}
\def\UB#1{}
\def\LW#1{}
\def\GS#1{}
\else
\def\PP#1{{\color{blue} \textsl{\small $^{[PP]}[$#1$]$}}}
\def\EC#1{{\color{green} \textsl{\small $^{[EC]}[$#1$]$}}}
\def\AJ#1{{\color{red} \textsl{\small $^{[AJ]}[$#1$]$}}}
\def\CB#1{{\color{orange} \textsl{\small $^{[CB]}[$#1$]$}}}
\def\TM#1{{\color{red} \textsl{\small $^{[TM]}[$#1$]$}}}
\def\JS#1{{\color{brown} \textsl{\small $^{[JS]}[$#1$]$}}}

\def\FA#1{{\color{gray} \textsl{\small $^{[FA]}[$#1$]$}}}
\def\AB#1{{\color{green} \textsl{\small $^{[AB]}[$#1$]$}}}
\def\LE#1{{\color{red} \textsl{\small $^{[LE]}[$#1$]$}}}
\def\UB#1{{\color{orange} \textsl{\small $^{[UB]}[$#1$]$}}}
\def\LW#1{{\color{purple} \textsl{\small $^{[LW]}[$#1$]$}}}
\def\GS#1{{\color{brown} \textsl{\small $^{[GS]}[$#1$]$}}}
\fi

\newcommand{\beforeReferee}[1]{}

\newcommand{\ignoreThis}[1]{ }

\makeatletter
\DeclareRobustCommand*{\fieldName}[1]{%
  \begingroup\@fieldName\scantokens{\texttt{\small {#1}}\noexpand}\endgroup}
\begingroup\lccode`\~=`\_\relax
   \lowercase{\endgroup\def\@fieldName{\catcode`\_=\active \let~\_}}
\makeatother

\newcommand\gaia{\textit{Gaia}\xspace}

\newcommand{\orcit}[1]{\protect\href{https://orcid.org/#1}{\protect\includegraphics[width=8pt]{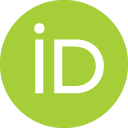}}}

\newcommand\secref[1]{Sect.~\ref{#1}}

\newcommand\figref[1]{Fig.~\ref{#1}}

\newcommand\equref[1]{Eq.~\eqref{#1}}

\newcommand\tabref[1]{Table~\ref{#1}}

\bibpunct{(}{)}{;}{a}{}{,} 

\usepackage{graphicx}
\usepackage{txfonts}
\usepackage{multirow}
\usepackage{hyperref}
\usepackage{booktabs}
\usepackage{longtable}
\usepackage{xcolor}

\def\arxivprefixe{arXiv}
\def\arxivprefixesep{:}

\bibpunct{(}{)}{;}{a}{}{,}

\providecommand{\kms}{\,\ensuremath{\mathrm{km\,s^{-1}}}\xspace}

\newcommand\gdr[1]{\gaia~DR#1}

\newcommand{\hip}{Hipparcos\xspace}

\def\gmag{\ensuremath{G}\xspace}

\def\a0{\ensuremath{A_{\rm 0}}\xspace}

\def\apjl{ApJ}%
\def\apjs{ApJS}%
\def\ao{Appl.~Opt.}%
\def\aap{A\&A}%
\def\ltsim{\ifmmode\stackrel{<}{_{\sim}}\else$\stackrel{<}{_{\sim}}$\fi}
\def\arraybackslash{\let\\\tabularnewline}

\makeatletter
\DeclareRobustCommand*{\fieldName}[1]{%
  \begingroup\@fieldName\scantokens{\texttt{#1}\noexpand}\endgroup}
\begingroup\lccode`\~=`\_\relax
   \lowercase{\endgroup\def\@fieldName{\catcode`\_=\active \let~\_}}
\makeatother

\makeatletter
\newcount\strlen
\def\getstrlen#1{%
	\strlen=0
	\expandafter\count@chars#1\relax
}
\def\count@chars#1{%
	\ifx#1\relax
	\else
	\advance\strlen by 1
	\expandafter\count@chars
	\fi
}

\newcount\charcount
\newcount\groupmod
\newcommand{\num}[1]{%
	\begingroup
	\getstrlen{#1}%
	\groupmod=\strlen
	\divide\groupmod by 3
	\multiply\groupmod by 3
	\advance\groupmod by -\strlen
	\groupmod=-\groupmod
	\ifnum\groupmod=0
	\groupmod=3
	\fi
	\charcount=0
	\def\tempnum{}%
	\def\finalnum{}%
	\expandafter\group@print#1\relax
	\mbox{\finalnum}%
	\endgroup
}

\def\group@print#1{%
	\ifx#1\relax
	\else
	\advance\charcount by 1
	\edef\tempnum{\tempnum#1}%
	\ifnum\charcount=\groupmod
	\edef\finalnum{\finalnum\tempnum\space}%
	\def\tempnum{}%
	\groupmod=3
	\charcount=0
	\fi
	\expandafter\group@print
	\fi
}
\makeatother